%% file: arXiv_1.tex
\documentclass[11pt,a4paper]{article}
\usepackage{ifxetex}
\ifxetex
  \usepackage{xunicode}
\fi
\include{no-revtex}

\include{jm-tex-macros-public}
\usepackage[utf8]{inputenc}
\usepackage{comment}
\usepackage{makecell}
\usepackage{diagbox}
\usepackage{float, xcolor}
\usepackage{physics}
\usepackage{ragged2e}
\usepackage{booktabs}
\usepackage{latexsym}
\usepackage{mathtools}

\usepackage{subcaption}
\usepackage{graphicx}
\usepackage{cleveref}
\usepackage{amsfonts,amsmath,bm}
\usepackage[toc]{appendix}
\ifxetex\usepackage{xunicode}\fi

\numberwithin{equation}{section}
\definecolor{darkgreen}{rgb}{0,0.5,0}
\definecolor{darkblue}{rgb}{0,0,0.6}

\hypersetup{
	citecolor=red,
	colorlinks=true,
	filecolor=red,
	linkcolor=blue,
	linktocpage=true,
	urlcolor=darkgreen
}

\newcount\hour
\newcount\minute
\newtoks\amorpm
\hour=\time\divide\hour by60
\minute=\time{\multiply\hour by60 \global\advance\minute by-\hour}
\edef\standardtime{{\ifnum\hour<12 \global\amorpm={am}%
		\else\global\amorpm={pm}\advance\hour by-12 \fi
		\ifnum\hour=0 \hour=12 \fi
		\number\hour:\ifnum\minute<10 0\fi\number\minute\the\amorpm}}
\edef\militarytime{\number\hour:\ifnum\minute<10 0\fi\number\minute}
\def\draftlabel#1{{\@bsphack\if@filesw {\let\thepage\relax
			\xdef\@gtempa{\write\@auxout{\string
					\newlabel{#1}{{\@currentlabel}{\thepage}}}}}\@gtempa
		\if@nobreak \ifvmode\nobreak\fi\fi\fi\@esphack}
	\gdef\@eqnlabel{#1}}
\def\@eqnlabel{}
\def\@vacuum{}
\def\draftmarginnote#1{\marginpar{\raggedright\scriptsize\tt#1}}

\def\draft{\oddsidemargin -.5truein
		\def\@oddfoot{\sl preliminary draft \hfil
			\rm\thepage\hfil\sl\today\quad\militarytime}
		\let\@evenfoot\@oddfoot \overfullrule 3pt
		\let\label=\draftlabel
		\let\marginnote=\draftmarginnote
		\def\@eqnnum{(\theequation)\rlap{\kern\marginparsep\tt\@eqnlabel}%
			\global\let\@eqnlabel\@vacuum}  }
	
	\def\preprint{\twocolumn\sloppy\flushbottom\parindent 2em
		\leftmargini 2em\leftmarginv .5em\leftmarginvi .5em
		\oddsidemargin -.5in    \evensidemargin -.5in
		\columnsep .4in \footheight 0pt
		\textwidth 10.in        \topmargin  -.4in
		\headheight 12pt \topskip .4in
		\textheight 6.9in \footskip 0pt
		\def\@oddhead{\thepage\hfil\addtocounter{page}{1}\thepage}
		\let\@evenhead\@oddhead \def\@oddfoot{} \def\@evenfoot{} }
	
	\def\numberbysection{\@addtoreset{equation}{section}
		\def\theequation{\thesection.\arabic{equation}}}
	
	\def\underline#1{\relax\ifmmode\@@underline#1\else
		$\@@underline{\hbox{#1}}$\relax\fi}

	\def\titlepage{\@restonecolfalse\if@twocolumn\@restonecoltrue\onecolumn
		\else \newpage \fi \thispagestyle{empty}\c@page\z@
		\def\thefootnote{\fnsymbol{footnote}} }
	
	\def\endtitlepage{\if@restonecol\twocolumn \else \newpage \fi
		\def\thefootnote{\arabic{footnote}}
		\setcounter{footnote}{0}}  %\c@footnote\z@ }

\catcode`@=12
\relax

\def\figcap{\section*{Figure Captions\markboth
		{FIGURECAPTIONS}{FIGURECAPTIONS}}\list
	{Figure \arabic{enumi}:\hfill}{\settowidth\labelwidth{Figure
			999:}
		\leftmargin\labelwidth
		\advance\leftmargin\labelsep\usecounter{enumi}}}
 \relax
\def\tablecap{\section*{Table Captions\markboth
		{TABLECAPTIONS}{TABLECAPTIONS}}\list
	{Table \arabic{enumi}:\hfill}{\settowidth\labelwidth{Table
			999:}
		\leftmargin\labelwidth
		\advance\leftmargin\labelsep\usecounter{enumi}}}
 \relax
\def\creflist{\section*{References\markboth
		{REFLIST}{REFLIST}}\list
	{[\arabic{enumi}]\hfill}{\settowidth\labelwidth{[999]}
		\leftmargin\labelwidth
		\advance\leftmargin\labelsep\usecounter{enumi}}}
 \relax
\makeatletter
\newcounter{pubctr}
\def\publist{\@ifnextchar[{\@publist}{\@@publist}}
\def\@publist[#1]{\list
	{[\arabic{pubctr}]\hfill}{\settowidth\labelwidth{[999]}
		\leftmargin\labelwidth
		\advance\leftmargin\labelsep
		\@nmbrlisttrue\def\@listctr{pubctr}
		\setcounter{pubctr}{#1}\addtocounter{pubctr}{-1}}}
\def\@@publist{\list
	{[\arabic{pubctr}]\hfill}{\settowidth\labelwidth{[999]}
		\leftmargin\labelwidth
		\advance\leftmargin\labelsep
		\@nmbrlisttrue\def\@listctr{pubctr}}}
 \relax
\makeatother
\newskip\humongous \humongous=0pt plus 1000pt minus 1000pt

\newif\ifdtup

\relax

\def\be{\begin{equation}}
	\def\ee{\end{equation}}
\def\ba{\begin{eqnarray}}
	\def\ea{\end{eqnarray}}

\def\IR{\relax{\rm I\kern-.18em R}}

\def\IR{\relax{\rm I\kern-.18em R}}
\def\IL{\relax{\rm I\kern-.18em L}}

\def\inv{^{\raise.15ex\hbox{${\scriptscriptstyle -}$}\kern-.05em 1}}

\def\bea{\begin{eqnarray}}
	\def\eea{\end{eqnarray}}

\definecolor{markcolor2}{rgb}{1,0,0}

\definecolor{markcolor3}{rgb}{0,1,0}

\begin{document}
	
	\thispagestyle{empty}

	\title{\Large\bf\boldmath Multipartite entanglement under relativistic mode decomposition%Probing multipartite entanglement in non-inertial frames}
%  Dynamical Exponent
}

\vspace{5pt}	

\author{
Byoungjoon Ahn${}^{1}$,
Jaydeep Kumar Basak${}^{2}$,
Keun-Young Kim${}^{2,3}$, 
Yeong Han Park${}^{2}$ and
Junggi Yoon${}^{1,4,5}$

}
\address{
{\it ${}^1$
    Department of Physics, College of Science, Kyung Hee University, Seoul 02447, Republic of Korea\\}
{\it ${}^2$
	Department of Physics and Photon Science, Gwangju Institute of Science and Technology, \\
	123 Cheomdan-gwagiro, Gwangju 61005, Republic of Korea\\}
{\it ${}^3$
	Research Center for Photon Science Technology, Gwangju Institute of Science and Technology, \\
    123 Cheomdan-gwagiro, Gwangju 61005, Republic of Korea\\}
{\it ${}^4$
	Research Institute for Basic Sciences, Kyung Hee University, Seoul 02447, Republic of Korea\\}
{\it ${}^5$
	International Research Institute for Quantum Materials, Kyung Hee University, Seoul 02447, Republic of Korea\\}
}

\date{}			

\email{\href{mailto:bjahn123@khu.ac.kr}{bjahn123@khu.ac.kr},
\href{mailto:jkb.hep@gmail.com}{jkb.hep@gmail.com},
\href{mailto:fortoe@gist.ac.kr}{fortoe@gist.ac.kr}\\
\href{mailto:yeonghanp@gm.gist.ac.kr}{yeonghanp@gm.gist.ac.kr},
\href{mailto:junggi.yoon@khu.ac.kr}{junggi.yoon@khu.ac.kr}}

\abstract{We investigate multipartite entanglement distributed among modes of a free Dirac field as seen by multiple relatively accelerated parties. Specifically, we explore three relativistic settings: uniformly accelerated observers in flat spacetime, static observers outside a Schwarzschild black hole, and quantum fields in an expanding universe. Using several multipartite entanglement probes, including concurrence fill, entropic fill, Markov gap, and L-entropy, we study the relativistic evolution of initially bipartite, tripartite, and quadripartite entangled states. Across the systems considered, the different quantities display qualitatively consistent behavior, while the detailed entanglement profiles depend sensitively on the underlying spacetime and the associated non-inertial parameters. The three scenarios exhibit distinct monotonicity properties together with characteristic patterns of entanglement enhancement and degradation. We further find that relativistic mode decomposition can partially distinguish quadripartite states that are degenerate with respect to the L-entropy in the inertial frame, thereby providing a finer characterization of their multipartite entanglement structure. Finally, using quantum teleportation as an operational probe, we analyze the corresponding success probabilities and show that they vary consistently with the relevant non-inertial parameters. These results illustrate how relativistic effects modify multipartite entanglement in which otherwise indistinguishable entanglement structures can be differentiated.

}

\newpage
\tableofcontents

\newpage
%\vfill\eject

\section{Introduction}\label{sec_intro}
Genuine multipartite entanglement (GME) lies at the heart of quantum many-body physics and quantum information science, with far-reaching applications ranging from condensed matter physics to high-energy physics through the AdS/CFT correspondence \cite{Ma:2023ecg,Horodecki:2024bgc,Choi:2022lge,Hillery:1998yq,Cleve:1999qg,Shi:2025gyu,RevModPhys.81.865,Nielsen:2012yss,briegel2009measurement,Wong:2022mnv,kmpl-mdbx,Basak:2024uwc,Ahn:2025bdm,Susskind:2014yaa,Akers:2019gcv,Hayden:2021gno,Gadde:2022cqi}. An $n$-partite quantum pure state is said to exhibit GME if it is inseparable across every possible bipartition, a definition that naturally reduces to the familiar notion of bipartite entanglement for two-party systems \cite{Plenio:2007zz,Ma:2023ecg}. Owing to its inherently nonclassical nature, GME serves as a fundamental resource for a wide variety of quantum information processing tasks, including quantum batteries, quantum teleportation, quantum communication, and quantum secret sharing \cite{Ma:2023ecg,Horodecki:2024bgc,Shi:2025gyu,Choi:2022lge,Hillery:1998yq,Cleve:1999qg,briegel2009measurement,Wong:2022mnv}. Consequently, the characterization and quantification of GME have become subjects of sustained interest from both theoretical and experimental perspectives.

Despite its broad importance, the construction of reliable GME measures remains a long-standing challenge.
A proper GME measure is generally expected to satisfy three fundamental requirements \cite{Plenio:2007zz,Ma:2023ecg,PhysRevLett.127.040403}: ($a$) it should vanish for all biseparable states while remaining strictly positive for genuinely multipartite entangled states; ($b$) it must be invariant under local unitary transformations; and ($c$) it should be non-increasing, on average, under local operations and classical communication (LOCC). While condition ($b$) ensures that the quantification of entanglement is independent of local changes of basis, condition ($c$) embodies the fundamental physical principle that entanglement cannot be generated through local operations assisted by classical communication. In addition to these axioms, a weaker but widely accepted criterion requires a GME measure to assign a larger value to the three-qubit Greenberger-Horne-Zeilinger (GHZ) state than to the three-qubit W state, reflecting the greater performance of the former in quantum-information protocols such as quantum teleportation \cite{PhysRevLett.127.040403}. We refer to a quantity satisfying the above requirements as a \textit{proper} GME measure.

Among these requirements, the LOCC monotonicity condition is by far the most restrictive and is frequently violated by quantities that otherwise capture essential aspects of multipartite quantum correlations. Consequently, many physically motivated quantities fail to qualify as valid entanglement measures despite satisfying conditions ($a$) and ($b$). 
Such quantities nevertheless provide valuable information about multipartite entanglement structures and are commonly referred to as \textit{multipartite entanglement signals}. This terminology is particularly common in holographic quantum information, where LOCC monotonicity is not always regarded as an essential requirement.
Throughout this article, we consider both proper GME measures and multipartite entanglement signals and, for convenience, collectively refer to them as \textit{GME measures} unless otherwise specified.

Motivated by both the importance of GME and the inherent difficulty of its quantification, a wide variety of multipartite entanglement measures have been developed
\cite{Coffman:1999jd,Sabin:2008naa,PhysRevA.80.032330,Ma:2011yon,PhysRevA.81.012308,PhysRevLett.113.110501,PhysRevLett.127.040403}. 
These quantities can be broadly classified according to two complementary criteria:
($i$) the number of parties for which they are defined and ($ii$) the dimensionality of the constituent Hilbert spaces. Most existing proposals are restricted by one or both of these aspects, limiting their applicability to specific classes of quantum systems.
Consequently, no single existing measure is universally applicable across different multipartite quantum systems.

Among the measures developed under these constraints, one of the earliest examples is the \emph{concurrence fill} \cite{PhysRevLett.127.040403}, originally introduced as a GME quantifier for tripartite quantum systems with finite-dimensional Hilbert spaces. It was subsequently shown in \cite{Ge:2022sqp} that the original construction proposed in \cite{PhysRevLett.127.040403} fails to satisfy the LOCC monotonicity condition, thereby disqualifying it as a proper GME measure. 
This limitation motivated the development of a modified concurrence fill \cite{Ge:2022sqp}, which satisfies all the necessary requirements of a proper GME measure.

Subsequently, a four-party analogue, known as the \emph{entropic fill} \cite{Xie:2023dzw}, was introduced as a proper GME measure applicable to quantum systems with both finite- and infinite-dimensional Hilbert spaces. Despite their distinct domains of applicability, both concurrence fill and entropic fill remain intrinsically restricted to fixed numbers of parties. More generally, quantities such as the genuine multipartite concurrence \cite{Ma:2011yon} and the generalized geometric measure \cite{PhysRevA.81.012308} were developed for arbitrary $n$-party pure states, although their applicability is limited to finite-dimensional Hilbert spaces.
Taken together, these examples demonstrate that no existing multipartite measure is universally applicable across different multipartite quantum systems.

A different perspective emerged from the study of reflected entropy, where its lower and upper bounds led to the introduction of the \emph{Markov gap} \cite{Akers:2019gcv,Hayden:2021gno,PhysRevD.108.125009} and the \emph{Latent entropy (L-entropy)} \cite{kmpl-mdbx,Basak:2024uwc,Ahn:2025bdm}, respectively. The Markov gap was shown to constitute a multipartite entanglement signal \cite{Balasubramanian:2024ysu}, because of its failure to capture the entanglement present in the GHZ state and to satisfy LOCC monotonicity. Subsequently, L-entropy successfully captures GHZ-type entanglement but fails to show LOCC monotonicity, which makes it a multipartite entanglement signal. Unlike the previously proposed quantities, L-entropy and Markov gap are applicable to multipartite systems with an arbitrary number of parties whose constituent subsystems may possess either finite- or infinite-dimensional Hilbert spaces. 
This broad applicability makes them particularly suitable for investigating multipartite entanglement across diverse physical settings.
This exceptional generality establishes L-entropy and Markov gap as particularly versatile tools for investigating genuine multipartite entanglement across quantum information theory, quantum many-body physics, and the AdS/CFT correspondence \cite{kmpl-mdbx,Basak:2024uwc,Ahn:2025bdm,Hayden:2021gno,Akers:2019gcv,Siva:2021cgo}. Their ability to accommodate both arbitrary multipartite systems and diverse Hilbert-space structures makes them particularly well suited to the relativistic scenarios considered in this work.

Despite the remarkable progress in the characterization and quantification of genuine multipartite entanglement, most existing studies have been confined to non-relativistic quantum systems, where entanglement is treated as an observer-independent resource. However, in realistic implementations, quantum systems are inevitably influenced by their surrounding environment, leading to decoherence and degradation of entanglement, thus limiting the performance of quantum information processing tasks \cite{PhysRevA.55.72,RevModPhys.76.93,Alsing:2003es,PhysRevA.69.032113}. Understanding the mechanisms responsible for this degradation is therefore crucial for both the fundamental theory of quantum correlations and the development of robust quantum technologies.

Among the various environmental effects, relativistic phenomena provide a particularly intriguing arena in which the very notion of quantum entanglement acquires an observer-dependent character. Indeed, it has been extensively demonstrated that relativistic motion and curved spacetime backgrounds can substantially alter the entanglement shared by quantum systems as perceived by different observers \cite{P_C_W_Davies_1975,PhysRevD.14.870,Fuentes-Schuller:2004iaz,Alsing:2006cj,Ball_2006,Fuentes:2010dt}. Consequently, investigating the behavior of genuine multipartite entanglement in relativistic settings constitutes a natural and important extension of the existing theoretical framework. In this work, we focus on three representative scenarios in which such relativistic effects manifest themselves:

\begin{enumerate}

\item We first consider multipartite entanglement shared by Dirac field modes when one of the constituent parties undergoes uniform acceleration in Minkowski spacetime, while the remaining parties remain inertial \cite{Alsing:2006cj}. This provides the simplest setting for investigating the behavior of genuine multipartite entanglement from the perspective of a non-inertial observer. Although one may allow several parties to accelerate simultaneously, such a generalization does not qualitatively modify the conclusions, and we therefore restrict our attention to the case of a single accelerated observer.

The quantum state perceived by the accelerated observer is most naturally described in terms of Rindler coordinates, which are related to the inertial Minkowski description through a Bogoliubov transformation. Under this transformation, the Minkowski vacuum of each field mode is mapped to a two-mode squeezed state involving modes localized in the two causally disconnected Rindler wedges. Since a uniformly accelerated observer has access to only one of these wedges, the inaccessible degrees of freedom give rise to a thermal mixed state as a manifestation of the Unruh effect. Consequently, the entanglement accessible to the accelerated observer is degraded, mimicking the effects of environmental decoherence, while the description of the quantum state remains unchanged from the viewpoint of inertial observers. Throughout this work, we shall refer to this non-inertial configuration as \textit{Scenario I}.

\item We next consider multipartite entanglement shared by Dirac field modes in the background of an asymptotically flat Schwarzschild black hole \cite{Wang:2009zt,Liu:2024eso,WU2024138334}. Similar to Scenario I, one of the constituent parties is taken to remain static at a fixed radial position outside the event horizon, while the remaining parties stay in the asymptotically flat region. Although the entanglement structure remains unchanged from the perspective of the asymptotic inertial observers, the static observer near the black hole perceives a degradation of entanglement as a consequence of Hawking radiation.

The quantum state is most conveniently described by expressing the vacuum state of each field mode as a two-mode squeezed state involving modes localized outside and inside the event horizon. Since the interior mode is causally inaccessible to an observer outside the black hole, the corresponding degrees of freedom must be traced out, resulting in a thermal mixed state through the Hawking effect. Consequently, the entanglement accessible to the static observer is reduced, whereas the description of the quantum state remains unchanged for observers situated in the asymptotically flat region. Throughout this work, we shall refer to this configuration as \textit{Scenario II}.

\item Our third relativistic setting concerns the multipartite entanglement of Dirac field modes in an expanding universe \cite{Fuentes:2010dt}. Specifically, we consider a two-dimensional Robertson-Walker spacetime that is asymptotically flat in both the remote past and the far future. Although our analysis is carried out within this two-dimensional model, the underlying framework admits a straightforward generalization to higher-dimensional Robertson-Walker spacetimes.

In contrast to the previous two scenarios, the dynamics of quantum fields in a time-dependent curved background is governed by cosmological particle creation induced by the expansion of the universe. Owing to the complexity of quantum field theory in curved spacetime, determining the exact quantum state at arbitrary times is, in general, analytically intractable. Nevertheless, following the formalism developed in \cite{Fuentes:2010dt}, one can explicitly determine the asymptotic ``out" state corresponding to an initial vacuum ``in" state through the Bogoliubov transformation that relates the two asymptotic regions. Remarkably, bosonic and fermionic quantum fields exhibit qualitatively distinct entanglement structures under cosmological expansion. While the generation of entanglement for bosonic fields is dominated by low-frequency modes, fermionic fields exhibit a characteristic frequency at which the entanglement becomes maximal. These distinctive features have proved valuable for extracting thermodynamic properties of the underlying spacetime, discriminating between different cosmological backgrounds, and probing spacetime fluctuations. Throughout this work, we shall refer to this relativistic configuration as \textit{Scenario III}.

\end{enumerate}

The analytic control available in the relativistic settings described above, together with the existence of several refined quantifiers of genuine multipartite entanglement, including concurrence fill \cite{PhysRevLett.127.040403,Ge:2022sqp}, entropic fill \cite{Xie:2023dzw}, L-entropy \cite{kmpl-mdbx,Basak:2024uwc,Ahn:2025bdm}, and the Markov gap \cite{Akers:2019gcv,Hayden:2021gno}, provides a unique opportunity to investigate the fate of multipartite entanglement under relativistic environmental decoherence. In this work, we consider multipartite systems composed of the observers \textit{Aalap} (A), \textit{Behag} (B), \textit{Charukeshi} (C), and \textit{Durga} (D), who initially share entangled fermionic modes. Subsequently, one of the parties is subjected to the effects of uniform acceleration, the presence of a black hole horizon, or cosmological expansion, corresponding to Scenarios I-III, respectively. We systematically investigate the dynamics of GME for a variety of initial bipartite, tripartite, and quadripartite states, which effectively evolve into tripartite, quadripartite, and pentapartite configurations in the corresponding non-inertial descriptions.

To characterize the resulting multipartite entanglement structure, we employ concurrence fill \cite{PhysRevLett.127.040403,Ge:2022sqp} and entropic fill \cite{Xie:2023dzw} whenever their domains of applicability permit, namely for the effective tripartite and quadripartite systems, respectively. In addition, we utilize L-entropy \cite{kmpl-mdbx,Basak:2024uwc,Ahn:2025bdm} for all the scenarios owing to its applicability to arbitrary multipartite systems with both finite- and infinite-dimensional Hilbert spaces. This allows us not only to probe the dynamics of GME in relativistic settings but also to directly compare the behavior of L-entropy with that of several established multipartite entanglement quantifiers.

Beyond the characterization of multipartite entanglement through the measures discussed above, we also investigate the usefulness of these states in performing a quantum-information task. In the present work, we take quantum teleportation as the representative operational probe. This is particularly relevant in the context of GME, since a desirable feature of a \textit{proper} GME measure is its ability to establish a hierarchy among quantum states that is consistent with their performance in operational tasks such as teleportation. We therefore evaluate the success probabilities associated with teleportation using the evolved quantum states considered in the different relativistic scenarios. In particular, we analyze how the non-inertial parameters affect the teleportation success probability and investigate the corresponding relations between these parameters and the properties of the underlying quantum states.

Our analysis reveals that, despite their distinct constructions, the various GME quantifiers considered in this work exhibit qualitatively consistent behavior for all initial bipartite, tripartite, and quadripartite states, indicating a remarkable degree of compatibility among these measures within the relativistic settings under consideration. At the same time, the dynamics of genuine multipartite entanglement is found to be highly sensitive to the underlying non-inertial framework. In Scenario I, both L-entropy and concurrence fill display monotonic behavior with increasing acceleration of the accelerated observer. Furthermore, for generalized Bell states parameterized by the degree of initial entanglement, L-entropy exhibits a continuous but non-smooth functional dependence, whereas the remaining measures remain smooth, although all of them display an initial increase followed by a subsequent decrease. In Scenario II, the L-entropy and entropic fill exhibit monotonic behavior with increasing Hawking temperature and fermionic mode frequency. In sharp contrast, Scenario III displays intrinsically non-monotonic behavior of L-entropy and entropic fill, characterized by a rapid initial growth followed by a gradual decrease as the spatial momentum and the fermionic mass are increased. 

We also examine how relativistic mode decomposition affects degeneracies in the four-party entanglement measures \cite{Ahn:2025bdm}. The cluster states $\text{C}_{1,2,3}$ and the YC state are related by local unitaries and permutations and therefore have
the same four-party L-entropy. A nonzero decomposition to qubit $D$ in a fixed occupation basis yields
different five-party L-entropies for these two states, while the corresponding values remain the same within other pairs.

Finally, we investigate quantum teleportation using the tripartite states arising in Scenarios I and II. In Scenario I, the teleportation success probability increases monotonically with the acceleration, whereas in Scenario II it decreases with increasing ratio of mode frequency to temperature. Remarkably, the maximal success probability is attained precisely when the corresponding effective state carries the largest multipartite entanglement, which occurs when the state reduces to a W state. We further derive a relation between the parameters characterizing the initial state and the non-inertial parameters that must be satisfied for successful quantum teleportation.

This article is organized as follows. In \cref{section2}, we review the three relativistic settings considered in this work, corresponding to Scenarios I-III, and introduce the GME quantifiers employed throughout our analysis, namely L-entropy, concurrence fill, and entropic fill. In \cref{section3}, we investigate the dynamics of genuine multipartite entanglement in these relativistic settings for initial bipartite, tripartite, and quadripartite states. We systematically analyze the behavior of the different GME quantifiers under variations of the relevant physical parameters and compare their predictions across the three scenarios. In particular, we examine the parameter dependence and state orderings among different GME quantifiers, characterize their distinct responses to the underlying relativistic effects, and investigate the ability of relativistic dynamics to resolve degeneracies between multipartite states with identical L-entropy. Moreover, in \cref{section4}, by utilizing the three-qubit teleportation protocol, we calculate the success probabilities for the evolved three-qubit state and maximize them by tuning the state parameters. Finally, in \cref{section5}, we summarize our main findings and discuss possible directions for future work.

\section{Non-inertial frames and multipartite entanglement probes}\label{section2}
\subsection{Non-inertial frames}
In this section, we establish the common framework underlying the three relativistic settings considered in this work. Although the physical origins of the Rindler, Schwarzschild, and expanding-spacetime scenarios are different, they share the same essential structure at the level of a single fermionic mode. 
In each case, a Bogoliubov transformation maps a single-mode state into a two-mode squeezed state involving the original mode and an additional partner mode. 
Consequently, when this transformation acts on one subsystem of an initial $n$-partite state, the state is effectively represented as an $\left(n+1\right)$-partite configuration.
In the Rindler and Schwarzschild settings, the partner mode is causally inaccessible to the observer, whereas in the expanding spacetime it arises through cosmological particle production.
The role of the spacetime geometry is then encoded in the corresponding Bogoliubov coefficients, which determine the strength of the mode decomposition. We first review how this universal mode decomposition is realized in the three relativistic settings and then introduce the multipartite entanglement measures used to characterize the resulting states. Throughout the paper, we set $G=c=\hbar=k_{B}=1$.

\subsubsection{Scenario I: Rindler spacetime}

Our first scenario considers a uniformly accelerated observer in flat spacetime. We assume that the observers initially share a pure multipartite state, with each observer carrying a detector sensitive to a fixed fermionic mode. All observers are inertial at the preparation stage, after which one observer, denoted by $B$, undergoes uniform acceleration while the remaining parties stay inertial. The accelerated observer therefore describes the corresponding field mode in the Rindler basis rather than the Minkowski basis.

\begin{figure}
    \centering
    \begin{minipage}{0.35\textwidth}
        \centering
        \includegraphics[width=\textwidth]{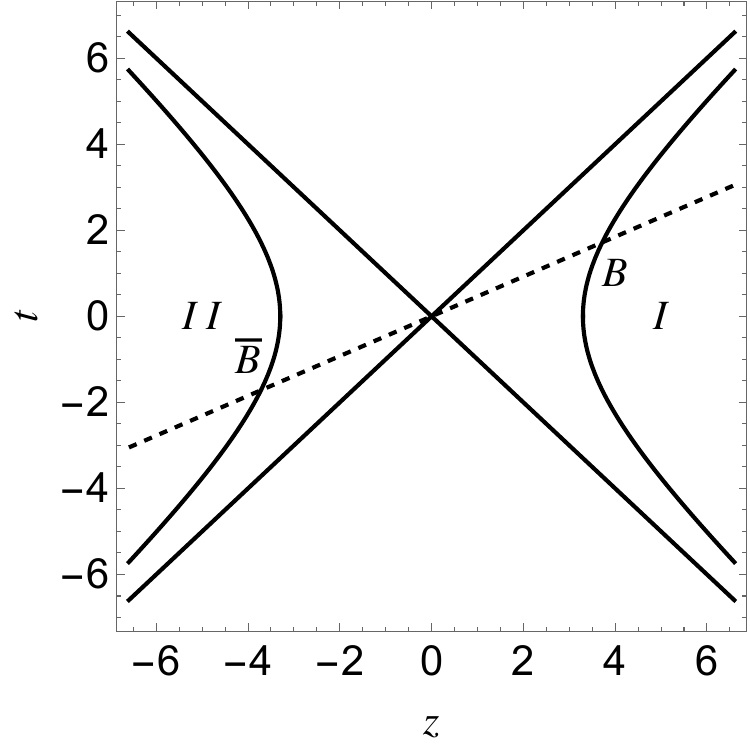}
    \end{minipage}
    \caption{Rindler spacetime. Lines of $\tau=1$ (dashed), $\pm\infty$ (solid, straight) and $\zeta=1$ (solid, hyperbola) are plotted with $a=1/2$. Points $B$ and $\bar{B}$ in regions $I$ and $II$ are symmetric with respect to the origin. The lines are constrained on each of causally disconnected left and right Rindler regions, which admit a pair of accessible and inaccessible observers $B$ and $\bar{B}$.}
    \label{f00}
\end{figure}

To describe this, we consider Rindler coordinates in two-dimensional Minkowski spacetime, where the Rindler metric with acceleration $a$ is given by \cite{Carroll:2004st,Fuentes-Schuller:2004iaz}
\begin{align}
ds^{2}=dt^{2}-dz^{2}=e^{2a\zeta}\left(d\tau^{2}-d\zeta^{2}\right),
\end{align}
where $\left(\tau,\zeta\right)$ are the time and position of the Rindler coordinates. As in \cref{f00}, in the $\left(t,z\right)$ plane, the lines of constant $\tau$ and $\zeta$ are given by
\begin{align}
t=\tanh\left(a\tau\right)z, \quad z^{2}-t^{2}=\frac{e^{2a\zeta}}{a^{2}}.
\end{align}
The Dirac equation can be solved in both Minkowski and Rindler coordinates, where each observer defines its own complete set of mode solutions and a corresponding vacuum state. This allows one to expand one basis in terms of the other, giving the Bogoliubov transformation between the creation and annihilation operators, leading to the Unruh effect. Following the single-mode approximation \cite{Alsing:2006cj}, which restricts the field description to a single mode, neglecting the multi-mode mixing, the Bogoliubov transformation takes the form
\begin{align}
\label{tf}
a_{k}=\left(\cos{r}\right)a_{k}^{R}-\left(\sin{r}\right)a_{-k}^{L\dagger}, \quad a_{k}^{\dagger}=\left(\cos{r}\right)a_{k}^{R\dagger}-\left(\sin{r}\right)a_{-k}^{L},
\end{align}
where the two equations are Hermitian conjugates of each other and $R$ and $L$ denote the causally disconnected right and left Rindler wedges, respectively, and the corresponding operators act on the Hilbert spaces associated with observers $B$ and $\bar{B}$. The acceleration parameter $r$, with $0\le r\le\pi/4$, increases with proper acceleration $0\le a<\infty$ of $B$ with $r=\tan^{-1}{e^{-\pi\omega/a}}$, where $\omega=\sqrt{m^{2}+k^{2}}$ is the frequency of the accelerating mode $B$ with spatial momentum $k$. Note that \cref{tf} corresponds to the positive-$k$ mode particle sector of the full transformation \cite{Alsing:2006cj}, 
\begin{align}\label{transform}
\begin{pmatrix}
a_{k}\\
b_{-k}^{\dagger}
\end{pmatrix}
=
\begin{pmatrix}
\cos{r} & -e^{-i\phi}\sin{r}\\
e^{i\phi}\sin{r} & \cos{r}
\end{pmatrix}
\begin{pmatrix}
c_{k}^{I}\\
d_{-k}^{II\dagger}
\end{pmatrix}, \quad
\begin{pmatrix}
b_{k}\\
a_{-k}^{\dagger}
\end{pmatrix}
=
\begin{pmatrix}
\cos{r} & e^{-i\phi}\sin{r}\\
-e^{i\phi}\sin{r} & \cos{r}
\end{pmatrix}
\begin{pmatrix}
d_{k}^{I}\\
c_{-k}^{II\dagger}
\end{pmatrix},
\end{align}
where we denote $\left(c_{k}^{I},d_{k}^{I}\right)$ as the annihilation operators for particles and antiparticles in the right Rindler region $\left(I\right)$ and $\left(c_{k}^{II},d_{k}^{II}\right)$ as those in the left Rindler region $\left(II\right)$ with an irrelevant phase $\phi$. This shows that the annihilation operator of a particle of momentum $k$ in Minkowski spacetime can be expressed as a combination of the annihilation operator of a particle in the right Rindler region of momentum $k$ and the creation operator of an antiparticle in the left Rindler region of momentum $-k$. In such a background, the vacuum and first excited states of a given mode in a Minkowski space are related to the two-mode squeezing in two Rindler regions by\footnote{For a short derivation of \cref{con0}, see \cref{appendix}. For other non-inertial frames, similar derivations can be obtained.}\cite{Alsing:2006cj,Patterson:2026tnm}
\begin{align}
\label{con0}
\left|0_{k}\right\rangle=\cos{r}\left|0_{k}\right\rangle_{B}\left|0_{-k}\right\rangle_{\bar{B}}+\sin{r}\left|1_{k}\right\rangle_{B}\left|1_{-k}\right\rangle_{\bar{B}}, \quad \left|1_{k}\right\rangle=\left|1_{k}\right\rangle_{B}\left|0_{-k}\right\rangle_{\bar{B}}.
\end{align}
As acceleration increases, starting from $r=0$, the coefficients $\left(\cos{r},\sin{r}\right)$ are redistributed, and the decomposition into the left and right Rindler modes increases monotonically, reaching its maximum at $\cos{r}=\sin{r}=1/\sqrt{2}$, corresponding to $r=\pi/4$, the infinite-acceleration limit. The acceleration parameter $r$ therefore controls the strength of the mode decomposition into the accessible and inaccessible Rindler modes. This mechanism serves as the prototype for the other scenarios considered in this work.

\subsubsection{Scenario II: Schwarzschild black hole}
For Scenario II, we consider a Schwarzschild black hole as a second non-inertial frame, with metric
\begin{align}
ds^{2}=-\left(1-\frac{2M}{r}\right)dt^{2}+\left(1-\frac{2M}{r}\right)^{-1}dr^{2}+r^{2}\left(d\theta^{2}+\sin^{2}{\theta}d\phi^{2}\right),
\end{align}
where $M$ is the mass of the black hole. The Dirac equation in this background is solved in both Kruskal and Schwarzschild coordinates, where each defines a complete set of mode solutions and a corresponding vacuum state. Similarly, this allows for the expansion between two complete bases, which gives the Bogoliubov transformations. Thus, by quantizing the Dirac field on this background, the operators in Kruskal and Schwarzschild coordinates are related by \cite{Birrell:1982ix,Wang:2009zt,Liu:2024eso,Li:2024pwo,Chhieb:2026glb,Teng:2026dyr,Li:2026hzg,WU2024138334}
\begin{align}
a_{k}^{K}=\frac{a_{k}^{out}}{\sqrt{e^{-\omega_{k}/T}+1}}-\frac{b_{-k}^{in\dagger}}{\sqrt{e^{\omega_{k}/T}+1}}, \quad a_{k}^{K\dagger}=\frac{a_{k}^{out\dagger}}{\sqrt{e^{-\omega_{k}/T}+1}}-\frac{b_{-k}^{in}}{\sqrt{e^{\omega_{k}/T}+1}},
\end{align}
where $\omega_{k}$ is the mode-$k$ frequency of the massless Dirac particle, $T=1/\left(8\pi M\right)$ is the Hawking temperature, $out$ and $in$ denote the regions outside and inside the event horizon in Schwarzschild coordinates. By a simple calculation, we obtain for single-mode states the relations with $\omega_{k}$ and $T$ as\footnote{After this section, we omit the mode parameter $\pm k$ for simplicity given that our analysis is for a fixed $k$.}
\begin{align}
\label{blackhole}
\left|0_{k}\right\rangle_{K}=\sqrt{\frac{1}{1+e^{-\omega_{k}/T}}}\left|0_{k}\right\rangle_{out}\left|0_{-k}\right\rangle_{in}+\sqrt{\frac{1}{1+e^{\omega_{k}/T}}}\left|1_{k}\right\rangle_{out}\left|1_{-k}\right\rangle_{in}, \quad \left|1_{k}\right\rangle_{K}=\left|1_{k}\right\rangle_{out}\left|0_{-k}\right\rangle_{in}.
\end{align}
A single-mode Kruskal state is represented as a two-mode squeezed state in the Schwarzschild basis, with the two modes supported outside and inside the horizon. Notice that the dimensionless quantity $\omega_{k}/T$ controls the strength of mode decomposition, where the limit $\omega_{k}/T\rightarrow\infty$ degrades the entanglement, saturating the coefficients to give a separable state, and the limit $\omega_{k}/T\rightarrow0$ maximally entangles the interior and exterior modes, saturating the coefficients with equal weights.

Although the physical origin is now Hawking radiation rather than uniform acceleration, the Bogoliubov transformation in \cref{blackhole} exhibits the same mode-decomposition mechanism as the Rindler transformation in \cref{con0}, where a single mode is mapped to two modes separated by the event horizon.

\subsubsection{Scenario III: Expanding spacetime}
For Scenario III, we consider a two-dimensional spatially flat Robertson-Walker metric \cite{PhysRevD.17.964,Fuentes:2010dt} as a third non-inertial frame, denoted by
\begin{align}
ds^{2}=C\left(\eta\right)\left(-d\eta^{2}+dx^{2}\right),
\end{align}
where $C\left(\eta\right)=\left(1+\epsilon\left(1+\tanh\left(\rho\eta\right)\right)\right)^{2}$ is the conformal factor for the expanding spacetime as a function of the conformal time $\eta$ and the expansion-controlling parameters, the total volume $\epsilon$ and rapidity $\rho$. The Dirac equation is solved in this time-dependent spacetime, where in the asymptotic past and future, two different sets of mode solutions are obtained with $in$ and $out$ bases, which are therefore the Bogoliubov transformations. By quantizing the Dirac field on these two backgrounds, the operators in the far past $\eta\rightarrow-\infty$ and the far future $\eta\rightarrow+\infty$ are related by
\begin{align}
b_{in}\left(k\right)=\alpha_{k}^{-*}b_{out}\left(k\right)+\beta_{k}^{-*}\chi\left(k\right)a_{out}^{\dagger}\left(-k\right), \quad b_{in}^{\dagger}\left(k\right)=\alpha_{k}^{-}b_{out}^{\dagger}\left(k\right)+\beta_{k}^{-}\chi^{*}\left(k\right)a_{out}\left(-k\right),
\end{align}
where $in$ and $out$ denote the far past and far future for the conformal time in the Robertson-Walker metric. We suppose that a single-mode state of one particle with spatial momentum $k$ in the far past is related to a two-mode state of the particle and antiparticle with $k$ and $-k$ in the far future following the derivation in \cref{appendix} and obtain for single-mode states the nontrivial Bogoliubov coefficients depending on parameters $k$, $\rho$ (rapidity), $\epsilon$ (volume), and $m$ (mass of the Dirac field) as\footnote{Specifically, the factors are \cite{Fuentes:2010dt}
\begin{align}
\gamma^{-}\left(k\right)=\sqrt{\frac{\left(\omega_{-}+m\epsilon\right)\left(\omega_{+}+m\epsilon\right)}{\left(\omega_{-}-m\epsilon\right)\left(\omega_{+}-m\epsilon\right)}\frac{\sinh\left(\frac{\pi}{\rho}\left(\omega_{-}-m\epsilon\right)\right)\sinh\left(\frac{\pi}{\rho}\left(\omega_{-}+m\epsilon\right)\right)}{\sinh\left(\frac{\pi}{\rho}\left(\omega_{+}+m\epsilon\right)\right)\sinh\left(\frac{\pi}{\rho}\left(\omega_{+}-m\epsilon\right)\right)}}, \quad \chi\left(k\right)=\frac{\mu_{out}}{\left|k\right|}\left(1-\frac{\omega_{out}}{\mu_{out}}\right),\nonumber
\end{align}
where throughout the calculation in the present article, we set $\rho=100$, $\epsilon=1$, and
\begin{align}
\omega_{\pm}=\frac{\omega_{out}\pm\omega_{in}}{2}, \quad \omega_{in}=\sqrt{k^{2}+\mu_{in}^{2}}, \quad \omega_{out}=\sqrt{k^{2}+\mu_{out}^{2}}, \quad \mu_{in}=m\sqrt{C\left(-\infty\right)}, \quad \mu_{out}=m\sqrt{C\left(+\infty\right)}.\nonumber
\end{align}}
\begin{align}\label{expandsq}
\left|0_{k}\right\rangle_{in}=\frac{\left|0_{k}\right\rangle_{out}\left|0_{-k}\right\rangle_{out}}{\sqrt{1+\left|\gamma^{-}\left(k\right)\chi\left(k\right)\right|^{2}}}-\frac{\gamma^{-*}\left(k\right)\chi\left(k\right)}{\sqrt{1+\left|\gamma^{-}\left(k\right)\chi\left(k\right)\right|^{2}}}\left|1_{k}\right\rangle_{out}\left|1_{-k}\right\rangle_{out}, \quad \left|1_{k}\right\rangle_{in}=\left|1_{k}\right\rangle_{out}\left|0_{-k}\right\rangle_{out},
\end{align}
which applies to the scenario where one observer is described in the asymptotic future while the remaining observers stay in the asymptotic past. The Bogoliubov coefficients depend nontrivially on the parameters $m$, $k$, $\rho$, and $\epsilon$, which characterize the strength of cosmological particle production.

Although the physical origin is now cosmological particle creation rather than horizon-induced mode decomposition, the Bogoliubov transformation exhibits the same mode-expansion mechanism as in the previous two scenarios: a single fermionic mode in the asymptotic past is mapped to a particle-antiparticle pair in the asymptotic future. The parameters $(m,k,\rho,\epsilon)$ determine the corresponding Bogoliubov coefficients and thereby specify how strongly the two modes are mixed.

\subsection{Multipartite entanglement quantifiers}\label{section3}
In this section, we briefly review the multipartite entanglement quantifiers employed throughout this work. For convenience, we collectively refer to these quantities as \textit{GME measures}, although some of them are more appropriately classified as multipartite entanglement signals, depending on their construction and the quantum systems under consideration. Their precise classification will be discussed in the corresponding subsections and will be listed in \cref{class} at the end of this section. 

\subsubsection{Markov gap and L-entropy}\label{subseclatmg}
Markov gap \cite{Akers:2019gcv,Hayden:2021gno} and L-entropy \cite{kmpl-mdbx,Basak:2024uwc,Ahn:2025bdm} utilize another mixed state measure, reflected entropy \cite{Dutta:2019gen}. Although the reflected entropy cannot even capture the correlation in a quantum system \cite{Hayden:2023yij,PhysRevD.108.125009}, interestingly, it can be utilized in constructing quantities with much more significance in quantifying multipartite entanglement. Consider a canonical purification of a bipartite quantum system $A_iA_j$ and mixed state $\rho_{A_{i}A_{j}}$ as
\begin{equation} \rho_{A_{i}A_{j}A_{i}^{*}A_{j}^{*}}=\left|\sqrt{\rho_{A_{i}A_{j}}}\right\rangle\left\langle\sqrt{\rho_{A_{i}A_{j}}}\right|_{A_{i}A_{j}A_{i}^{*}A_{j}^{*}}, 
\end{equation}
where $A_{i}^{*}$ and $A_{j}^{*}$ are conjugate copies of $A_{i}$ and $A_{j}$, respectively. The reflected entropy is defined as the von Neumann entropy of $A_{i}A_{i}^{*}$ (or $A_{j}A_{j}^{*}$):
\begin{equation}
    S_{R}\left(A_{i}:A_{j}\right)=S_{A_{i}A_{i}^{*}}=-\text{Tr}\left(\rho_{A_{i}A_{i}^{*}}\log_{2}\rho_{A_{i}A_{i}^{*}}\right).
\end{equation}
Using the positivity of mutual information and strong subadditivity, it is straightforward to derive the upper and lower bounds of the reflected entropy as
\begin{align}\label{bound}
    \text{min}\left(2S_{A_{i}},2S_{A_{j}}\right) \ge S_{R}\left(A_{i}:A_{j}\right) \ge I\left(A_{i}:A_{j}\right),
\end{align}
where $I\left(A_{i}:A_{j}\right)$ is the mutual information defined as $I\left(A_{i}:A_{j}\right)=S_{A_{i}}+S_{A_{j}}-S_{A_{i}A_{j}}$. The bipartite Markov gap is defined as the difference between the reflected entropy and its lower bound
\begin{align}
h_{A_{i}A_{j}}=S_{R}\left(A_{i}:A_{j}\right)-I\left(A_{i}:A_{j}\right).
\end{align}
However, $h_{A_{i}A_{j}}$ involves only two parties, which immediately loses information about multipartite entanglement in an $n$-party system. Fixing this issue, the authors in \cite{kmpl-mdbx,Basak:2024uwc,Ahn:2025bdm} constructed a generalized $n$-partite version of Markov gap as
\begin{align}
\label{markov}
h=h_{A_{1}\cdots A_{n}}=\left(\prod_{1\le i<j\le n}h_{A_{i}A_{j}}\right)^{2/\left(n\left(n-1\right)\right)},
\end{align}
where the inclusion of all possible bipartitions ensures the representation of all the parties in multipartite entanglement. Despite extensive studies of the Markov gap in quantum many-body systems \cite{Siva:2021cgo} and holographic settings \cite{Hayden:2021gno}, it is generally regarded as an entanglement signal rather than a proper GME measure \cite{Balasubramanian:2024ysu}. This classification stems from its failure to satisfy LOCC monotonicity and from the fact that it vanishes for the GHZ state, despite the latter exhibiting genuine multipartite entanglement.

\begin{figure}[http]
    \centering
    \begin{subfigure}{0.24\textwidth}
        \centering
        \includegraphics[width=\textwidth]{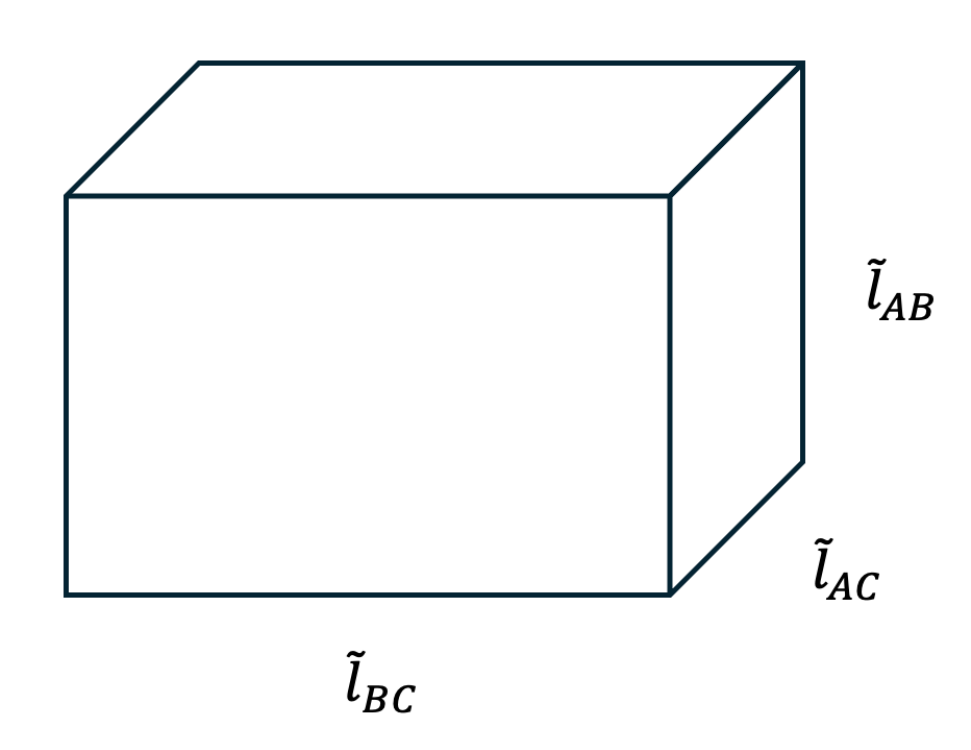}
        \caption{Rectangular cuboid}
        \label{cube}
    \end{subfigure}
    \begin{subfigure}{0.34\textwidth}
        \centering
        \includegraphics[width=\textwidth]{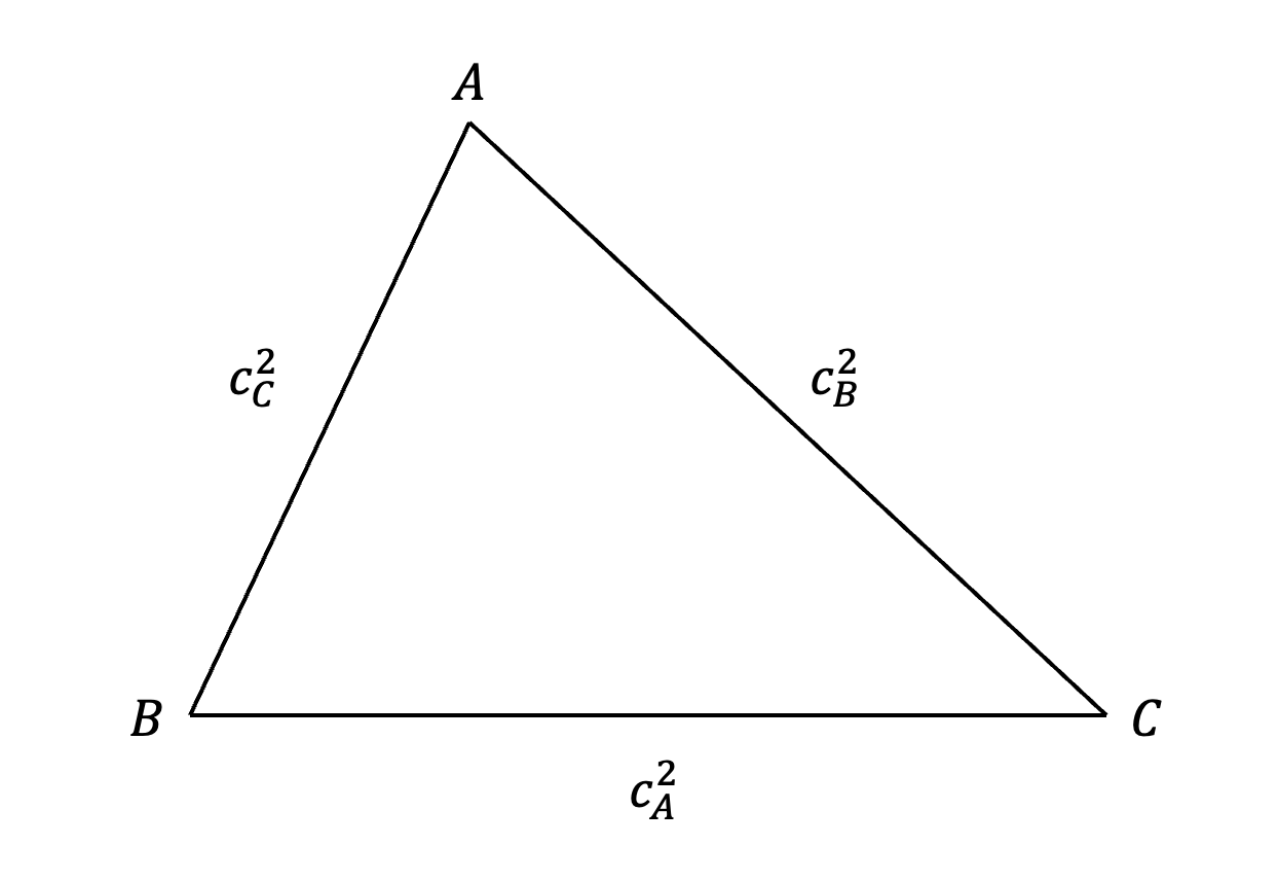}
        \caption{Concurrence triangle.}
        \label{triangle}
    \end{subfigure}
    \begin{subfigure}{0.32\textwidth}
        \centering
        \includegraphics[width=\textwidth]{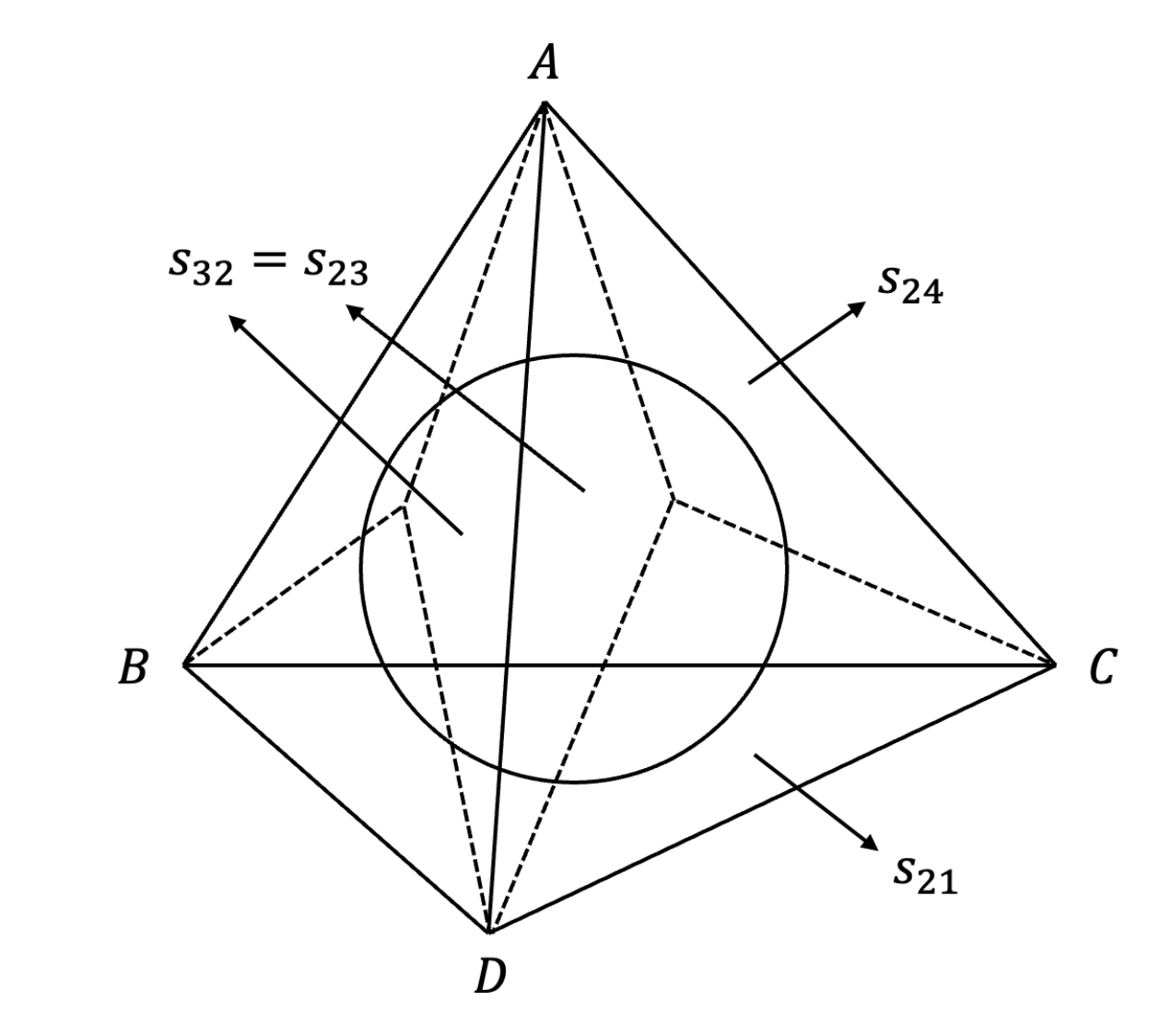}
        \caption{Tetrahedron with an inscribed sphere.}
        \label{tetra}
    \end{subfigure}
    \caption{The geometry of multipartite entanglement measures. (a) The generalized tripartite L-entropy is expressed as the weighted volume of the rectangular cuboid with edges $\tilde{l}_{AB}$, $\tilde{l}_{BC}$ and $\tilde{l}_{AC}$. A similar construction can be adapted to propose a geometric multipartite Markov gap. (b) The concurrence fill is defined as the weighted area of the concurrence triangle where the edges are the squares of the bipartite concurrences $c_A^2$, $c_B^2$ and $c_C^2$. (c) The entropic fill is defined by the normalized and weighted volume of an entropic tetrahedron with areas of four faces given by the entanglement entropies of reduced density matrices.}
\end{figure}

L-entropy is constructed by exploiting the upper bound of the reflected entropy. The bipartite L-entropy for subsystems $A_{i}$ and $A_{j}$ is defined as
\begin{align}\label{bil}
l_{A_{i}A_{j}}=\text{min}\left(2S_{A_{i}},2S_{A_{j}}\right)-S_R\left(A_{i}:A_{j}\right).
\end{align}
The bipartite L-entropy $l_{A_iA_j}$ is bounded from above \cite{Basak:2024uwc,kmpl-mdbx} by 
\begin{align}
l_{A_iA_j}^{\max}=\min\left(2\log_{2} d_{A_i},2\log_{2} d_{A_j},\log_{2} d_{\overline{A_iA_j}}\right),
\end{align}
where $d_{\overline{A_{i}A_{j}}}$ is the dimension of the complement to $A_{i}A_{j}$. Following \cite{Basak:2024uwc,kmpl-mdbx}, we define the normalized bipartite L-entropy as \begin{align}
\tilde{l}_{A_iA_j}=l_{A_iA_j}/l_{A_iA_j}^{\max}.
\end{align}
Finally, the L-entropy is defined for an $n$-party system as
\begin{align}\label{genlat}
l=l_{A_{1}\cdots A_{n}}=\left(\prod_{1\le i<j\le n}\tilde{l}_{A_{i}A_{j}}\right)^{2/\left(n\left(n-1\right)\right)}.
\end{align}
Note that the construction of the L-entropy in \cref{genlat} is applicable only for $3\leq n\leq 5$, which is the range considered in the present work.\footnote{For a construction applicable to a larger number of parties, see \cite{kmpl-mdbx,Ahn:2025bdm}.} In contrast to the Markov gap, the L-entropy captures the multipartite entanglement present in GHZ state. However, it fails to satisfy LOCC monotonicity \cite{kmpl-mdbx,Basak:2024uwc,Ahn:2025bdm} and is therefore classified as a \textit{multipartite entanglement signal}\footnote{Note that, we will call these quantities (L-entropy and Markov gap) as measures for convenience.}.
Note that the $n$-partite generalized L-entropy is the geometric mean of $n\left(n-1\right)/2$ distinct normalized bipartite L-entropies. This allows us to propose a geometric construction where the $n$-party generalized L-entropy is expressed as the weighted volume of the $n\left(n-1\right)/2$-orthotope with the edges equal to the normalized bipartite L-entropy. In \cref{cube}, the geometric structure of a tripartite L-entropy is considered as the weighted volume of a rectangular cuboid.

\subsubsection{Concurrence fill}
In this subsection, we consider a specific tripartite entanglement measure named concurrence fill \cite{PhysRevLett.127.040403} which is constructed by utilizing bipartite concurrence \cite{PhysRevLett.78.5022,PhysRevLett.80.2245}. For a tripartite quantum system $ABC$, a stronger version of entanglement polygon inequality holds \cite{PhysRevA.92.062345}
\begin{align}
c_{A}^{2} \le c_{B}^{2}+c_{C}^{2}, \quad c_{B}^{2} \le c_{C}^{2}+c_{A}^{2}, \quad c_{C}^{2} \le c_{A}^{2}+c_{B}^{2},
\end{align}
where $c_{i}$ is the bipartite concurrence $c_{i:jk}$ with three parties $i$, $j$, and $k$. These inequalities allow the construction of a triangle with sides $c_A^2$, $c_B^2$ and $c_C^2$ (\cref{triangle}). Subsequently, the concurrence fill is defined as the square root of the area of this triangle\footnote{For a normalized and positive GME measure, its positive power ($0<p\le1$) remains as a GME measure, and we follow \cite{PhysRevLett.127.040403}.} 
\begin{align}\label{cfill}
F_{ABC}=\left(\frac{16}{3}q\left(q-c_{A}^{2}\right)\left(q-c_{B}^{2}\right)\left(q-c_{C}^{2}\right)\right)^{1/4},
\end{align}
where $16/3$ is the normalization factor that ensures $0\leq F_{ABC}\leq 1$. The half-perimeter $q$ and the bipartite concurrences $c_i$ are defined as
\begin{align}
q&=\frac{1}{2}\left(c_{A}^{2}+c_{B}^{2}+c_{C}^{2}\right), \nonumber \\ 
c_{A}&=\sqrt{2\left(1-\text{Tr}\left(\rho_{A}^{2}\right)\right)}, \nonumber \\
c_{B}&=\sqrt{2\left(1-\text{Tr}\left(\rho_{B}^{2}\right)\right)}, \nonumber \\
c_{C}&=\sqrt{2\left(1-\text{Tr}\left(\rho_{C}^{2}\right)\right)}.
\end{align}
Despite the geometric novelty, \cite{Ge:2022sqp} showed that the concurrence fill fails to obey LOCC monotonicity. In the same article a modified version of concurrence fill was proposed which shows LOCC monotonicity along with other properties of a GME measure. Like tripartite L-entropy, the modified concurrence fill $V_{ABC}$ is defined by the weighted volume of a rectangular cuboid with edges given by $c_{A}^{2}$, $c_{B}^{2}$ and $c_{C}^{2}$ as
\begin{align}\label{volume}
V_{ABC}=\sqrt{c_{A}c_{B}c_{C}}.
\end{align}
In the present article, we will utilize both $F_{ABC}$ and $V_{ABC}$ to analyze multipartite entanglement present in a tripartite pure state.

\subsubsection{Entropic fill}
For a quadripartite system, we will utilize the entropic fill proposed in \cite{Xie:2023dzw}. Similar to the construction of concurrence fill, the authors considered an entanglement polygon inequality involving entanglement entropies for any given quadripartite system, as in \cite{Qian_2018}
\begin{align}\label{ineq}
S_{A}\le S_{B}+S_{C}+S_{D}, \quad S_{B}\le S_{C}+S_{D}+S_{A}, \quad S_{C}\le S_{D}+S_{A}+S_{B}, \quad S_{D}\le S_{A}+S_{B}+S_{C}.
\end{align}
These inequalities imply the existence of a quadrilateral whose edge lengths are given by the entanglement entropies of the individual parties. However, fixing these entropies and hence the corresponding edge lengths does not uniquely determine the area of the quadrilateral. Consequently, the area does not provide a definitive characterization of multipartite entanglement for a given quantum state. In \cite{Xie:2023dzw}, the authors instead considered a tetrahedron whose four face areas are identified with $S_A$, $S_B$, $S_C$, and $S_D$, satisfying the inequality in \cref{ineq}. A direct attempt to use the volume of this tetrahedron as a GME measure, however, is insufficient. The reason is that a tetrahedron has six independent degrees of freedom, whereas the four entanglement entropies appearing in \cref{ineq} provide only four constraints.

The missing information can be supplied by considering the sphere inscribed within the tetrahedron and tangent to all four faces (\cref{tetra}). The point of tangency on each face partitions it into three triangular regions, resulting in twelve such triangles in total. However, only six of their areas are independent, since the pair of triangles associated with any given edge of the tetrahedron have equal areas. These six independent triangular areas therefore provide the six degrees of freedom required to fully specify the tetrahedron. The volume of the tetrahedron can consequently be expressed uniquely in terms of these six triangular areas $\left(s_{ij}\right)$ as
\begin{align}
    V=\frac{\sqrt{2}}{3}\texttt{S}^{1/2}\left(A_0A_1A_2A_3\right)^{1/4},
\end{align}
where
\begin{align} \texttt{S}&=2\left(s_{AB}+s_{AC}+s_{AD}+s_{BC}+s_{BD}+s_{CD}\right),\nonumber\\
A_0&=+\sqrt{s_{AB}s_{CD}}+\sqrt{s_{AC}s_{BD}}+\sqrt{s_{AD}s_{BC}},\nonumber\\
 A_1&=-\sqrt{s_{AB}s_{CD}}+\sqrt{s_{AC}s_{BD}}+\sqrt{s_{AD}s_{BC}},\nonumber\\
 A_2&=+\sqrt{s_{AB}s_{CD}}-\sqrt{s_{AC}s_{BD}}+\sqrt{s_{AD}s_{BC}},\nonumber\\
 A_3&=+\sqrt{s_{AB}s_{CD}}+\sqrt{s_{AC}s_{BD}}-\sqrt{s_{AD}s_{BC}}.
\end{align}
The six parameters $s_{ij}$ can be uniquely determined by a set of equations as
\begin{align}
    s_{ij}+s_{ik}+s_{il}&=S_i,\label{firsteq}\\
-\sqrt{s_{ij}s_{kl}}+\sqrt{s_{ik}s_{jl}}+\sqrt{s_{il}s_{jk}}&=\lambda S_{ij},\label{secondeq}
\end{align}
involving four index permutations. Note that the parameter $\lambda$ can be eliminated by considering pairwise ratios of the quantities $S_{ij}$ appearing in \cref{secondeq}. The resulting genuine quadripartite entanglement measure, referred to as the \textit{entropic fill}, is then defined as a suitably normalized and weighted volume of the tetrahedron
\begin{align}\label{etetra}
F_{4}=\frac{3^{7/6}}{2}V^{2/3},
\end{align}
where the normalization ensures the bound on $F_4$ as $0\leq F_4\leq 1$. Note that in addition to satisfying all the requirements of a proper GME measure, this quantity also possesses the property of additivity.

\begin{table}[http]
\begin{center}
\begin{tabular}{ |c|c|c|c| }
\hline
Quantities & Tripartite state & Quadripartite state & $n\ge5$-party states \\
\hline
L-entropy  & signal & signal & signal \\
\hline
Markov gap  & signal & signal & signal \\
\hline
concurrence fill  & signal & not applicable & not applicable \\
\hline
modified concurrence fill  & proper measure & not applicable & not applicable \\
\hline
entropic fill  & not applicable & measure & not applicable \\
\hline
\end{tabular}
\caption{Classification of quantities according to the number of parties for which they are applicable. The L-entropy and Markov gap are defined for arbitrary multipartite systems, whereas the concurrence-based and entropy-based quantities considered here apply to tripartite and quadripartite states, respectively. The quantities are further categorized as either entanglement signals or entanglement measures.}
\label{class}
\end{center}
\end{table}

\section{GME in non-inertial frames}\label{section3}
In this section, we present the main results of this work, focusing on the dynamics of multipartite entanglement in the three relativistic settings introduced in the preceding sections. Beginning with a generalized analysis of GME measures, we focus on three cases according to the number of subsystems involved, considering initial bipartite, tripartite, and quadripartite states.

In the above, we use the fermionic Bogoliubov transformation to fix the form and the coefficients of the map in \cref{con0,blackhole,expandsq}. From this point on, each mode is treated as a distinguishable qubit, where states are combined with the ordinary tensor product, reduced states are obtained with the ordinary partial trace, and the parity superselection rule is not imposed. A fully fermionic treatment would restrict the admissible states to those of definite fermion parity and would replace the partial trace by its fermionic counterpart \cite{PhysRevA.83.062323,PhysRevA.87.022338}, which changes the entanglement assigned to some multi-mode states. Our results are therefore properties of this qubit model. They carry over to the field modes themselves only where the two treatments coincide.

\subsection{Bipartite system}\label{biparite}
We begin by considering bipartite entangled fermionic field modes described by a generalized Bell state with a parameter $\alpha$ controlling the degree of entanglement present in the system, as \cite{PhysRevD.108.125009}
\begin{align}\label{gen_bell}
\left|Bell\right\rangle_{AB}=\alpha\left|00\right\rangle+\sqrt{1-\alpha^{2}}\left|11\right\rangle, \quad \alpha\in\left[0,1\right],
\end{align}
where the state is separable and maximally entangled for $\alpha=0, 1$ and $\alpha=1/\sqrt{2}$, respectively. Here, two qubits in \cref{gen_bell} represent the subsystems $A$ and $B$. For simplicity, we denote $\left|l\right\rangle_{A}\left|m\right\rangle_{B}$ as $\left|lm\right\rangle$ and $\left\langle l\right|_{A}\left\langle m\right|_{B}$ as $\left\langle lm\right|$. The density matrices corresponding to $\left|Bell\right\rangle_{AB}$ are
\begin{align}
\rho_{AB}&=\alpha^{2}\left|00\right\rangle\left\langle00\right|+\alpha\sqrt{1-\alpha^{2}}\left(\left|00\right\rangle\left\langle11\right|+\left|11\right\rangle\left\langle00\right|\right)+\left(1-\alpha^{2}\right)\left|11\right\rangle\left\langle11\right|,\nonumber\\
\rho_{A}&=\alpha^{2}\left|0\right\rangle\left\langle0\right|+\left(1-\alpha^{2}\right)\left|1\right\rangle\left\langle1\right|, \quad \rho_{B}=\alpha^{2}\left|0\right\rangle\left\langle0\right|+\left(1-\alpha^{2}\right)\left|1\right\rangle\left\langle1\right|.
\end{align}
The entanglement entropy can be computed as
\begin{align}\label{entbi}
S_{A}=S_{B}=-\text{Tr}\left(\rho_{A}\log_{2}{\rho_{A}}\right)=\frac{-2\alpha^{2}\log{\alpha}+\left(\alpha^{2}-1\right)\log{\left(1-\alpha^{2}\right)}}{\log{2}},
\end{align}
which reaches its maximum at $\alpha=1/\sqrt{2}$. The bipartite concurrence, which also reaches its maximum $c_{max}=1$ at $\alpha=1/\sqrt{2}$, is expressed as
\begin{align}\label{conbi}
c_{A}=c_{B}=\sqrt{2\left(1-\text{Tr}\left(\rho_{A}^{2}\right)\right)}=2\alpha\sqrt{1-\alpha^{2}}.
\end{align}
Subsequently, following \cref{subseclatmg}, a simple computation of the reflected entropy and its upper and lower bounds yields the expressions of the bipartite L-entropy and the Markov gap as
\begin{align}
l_{AB}&=\text{min}\left(2S_{A},2S_{B}\right)-S_{R}\left(A:B\right)=0,\\
h_{AB}&=S_{R}\left(A:B\right)-I\left(A:B\right)=0.
\end{align}
The nonzero values in \cref{entbi,conbi} demonstrate that the bipartite concurrence and entanglement entropy successfully capture bipartite entanglement. In contrast, the Markov gap and L-entropy are designed to quantify genuine multipartite entanglement and therefore vanish for the generalized Bell state for all values of $\alpha$, as this state contains only bipartite entanglement.

\subsubsection{A generic analysis}\label{gendis}
In this section, following the general structure of the Bogoliubov transformations discussed in \cref{con0,blackhole,expandsq}, we adopt a unified framework in which the Bogoliubov coefficients $f_{00}$ and $f_{01}$ are treated as generic non-negative parameters, without restricting ourselves to any particular non-inertial setting. The corresponding transformations of the vacuum and single-particle states take the form
\begin{align}
\left|0\right\rangle=f_{00}\left|00\right\rangle+f_{01}\left|11\right\rangle, \quad \left|1\right\rangle=\left|10\right\rangle,
\end{align}
where the normalization condition implies $f_{00}=\sqrt{1-f_{01}^{2}}$. We consider two distinct configurations: one in which only subsystem $B$ undergoes the Bogoliubov transformation, and the other in which both subsystems $A$ and $B$ undergo such transformations. For the latter, we restrict ourselves to the symmetric configuration characterized by identical Bogoliubov coefficients for both subsystems. The resulting generalized Bell states in the respective configurations are given by
\begin{align}
\label{bell34}
\left|Bell\right\rangle_{AB\bar{B}}&=\alpha f_{00}\left|000\right\rangle+\alpha f_{01}\left|011\right\rangle+\sqrt{1-\alpha^{2}}\left|110\right\rangle,\nonumber\\
\left|Bell\right\rangle_{A\bar{A}B\bar{B}}&=\alpha f_{00}^{2}\left|0000\right\rangle+\alpha f_{01}f_{00}\left(\left|1100\right\rangle+\left|0011\right\rangle\right)+\alpha f_{01}^{2}\left|1111\right\rangle+\sqrt{1-\alpha^{2}}\left|1010\right\rangle,
\end{align}
which are separable at $\alpha=0,1$ or $f_{01}=0,1$ and therefore give vanishing multipartite entanglement. The various physical scenarios investigated in the subsequent sections correspond to specific functional forms of the Bogoliubov coefficients in terms of the physical parameters characterizing the respective non-inertial settings. Since the dependence of these coefficients on the relevant physical parameters has already 
been established in the preceding section, it suffices to characterize the behavior of the entanglement measures as functions of $f_{01}$, which represents the probability amplitude associated with particle creation in the transformed mode basis. This parameterization allows us to disentangle the dependence of the 
entanglement measures on the Bogoliubov coefficients from the scenario-specific dependence of these coefficients on the underlying physical parameters. Consequently, the interplay between these two functional dependences provides a systematic understanding of the entanglement properties across the different non-inertial settings considered in the subsequent sections.

We first investigate the genuine tripartite entanglement structure of the state $\left|Bell\right\rangle_{AB\bar{B}}$ introduced in \cref{bell34}. To this end, we obtain the two- and single-party reduced density matrices by tracing out the respective complementary subsystems, which, in the computational basis, are given by\footnote{The basis is represented by $\left|0\right\rangle=\left(1,0\right)^{T}$ and $\left|1\right\rangle=\left(0,1\right)^{T}$.}
\begin{align}
\rho_{AB}&=
\begin{pmatrix}
\alpha^{2}\left(1-f_{01}^{2}\right) & 0 & 0 & \alpha\sqrt{\left(f_{01}^{2}-1\right)\left(\alpha^{2}-1\right)}\\
0 & f_{01}^{2}\alpha^{2} & 0 & 0\\
0 & 0 & 0 & 0\\
\alpha\sqrt{\left(f_{01}^{2}-1\right)\left(\alpha^{2}-1\right)} & 0 & 0 & 1-\alpha^{2}
\end{pmatrix},\nonumber\\
\rho_{A\bar{B}}&=
\begin{pmatrix}
\alpha^{2}\left(1-f_{01}^{2}\right) & 0 & 0 & 0\\
0 & f_{01}^{2}\alpha^{2} & f_{01}\alpha\sqrt{1-\alpha^{2}} & 0\\
0 & f_{01}\alpha\sqrt{1-\alpha^{2}} & 1-\alpha^{2} & 0\\
0 & 0 & 0 & 0
\end{pmatrix},\nonumber\\ 
\rho_{B\bar{B}}&=
\begin{pmatrix}
\alpha^{2}\left(1-f_{01}^{2}\right) & 0 & 0 & f_{01}\sqrt{1-f_{01}^{2}}\alpha^{2}\\
0 & 0 & 0 & 0\\
0 & 0 & 1-\alpha^{2} & 0\\
f_{01}\sqrt{1-f_{01}^{2}}\alpha^{2} & 0 & 0 & f_{01}^{2}\alpha^{2}
\end{pmatrix},\nonumber
\end{align}
\begin{align}
\rho_{A}=
\begin{pmatrix}
\alpha^{2} & 0\\
0 & 1-\alpha^{2}
\end{pmatrix}, \quad 
\rho_{B}=
\begin{pmatrix}
\alpha^{2}\left(1-f_{01}^{2}\right) & 0\\
0 & 1+\alpha^{2}\left(f_{01}^{2}-1\right)
\end{pmatrix}, \quad 
\rho_{\bar{B}}=
\begin{pmatrix}
1-f_{01}^{2}\alpha^{2} & 0\\
0 & f_{01}^{2}\alpha^{2}
\end{pmatrix}.
\end{align}
The entanglement entropies associated with the three inequivalent bipartitions $A|B\bar{B}$, $B|A\bar{B}$, and $\bar{B}|AB$ are subsequently obtained as
\begin{align}
S_{A}&=\frac{-2\alpha^{2}\log{\alpha}+\left(-1+\alpha^{2}\right)\log{\left(1-\alpha^{2}\right)}}{\log{2}},\nonumber\\
S_{B}&=-\frac{2\left(-1+f_{01}^{2}\right)\alpha^{2}\text{arctanh}{\left(1+2\left(-1+f_{01}^{2}\right)\alpha^{2}\right)}+\log{\left(1+\left(-1+f_{01}^{2}\right)\alpha^{2}\right)}}{\log{2}},\nonumber\\
S_{\bar{B}}&=\frac{-2f_{01}^{2}\alpha^{2}\log{\left(f_{01}\alpha\right)}+\left(-1+f_{01}^{2}\alpha^{2}\right)\log{\left(1-f_{01}^{2}\alpha^{2}\right)}}{\log{2}}.
\end{align}
Furthermore, the concurrences associated with the respective bipartitions are given by
\begin{align}
c_{A}=2\alpha\sqrt{1-\alpha^{2}}, \quad c_{B}=2\alpha\sqrt{\left(1-f_{01}^{2}\right)\left(1+\left(f_{01}^{2}-1\right)\alpha^{2}\right)}, \quad c_{\bar{B}}=2f_{01}\alpha\sqrt{1-f_{01}^{2}\alpha^{2}}.
\end{align}

An immediate observation from the above expressions is that both the entanglement entropy and the concurrence associated with the bipartition $A|B\bar{B}$ are independent of the Bogoliubov coefficients and, consequently, of the physical parameters characterizing the underlying non-inertial setting. This is a direct consequence of the fact that the Bogoliubov transformation acts exclusively on subsystem $B$, leaving the reduced density matrix $\rho_A$ invariant. In contrast, the entanglement across the remaining two bipartitions exhibits an explicit dependence on $f_{01}$, reflecting the redistribution of quantum correlations among the constituent subsystems induced by the Bogoliubov transformation.

\begin{figure}[http]
    \centering
    \begin{subfigure}{0.42\textwidth}
        \centering
        \includegraphics[width=\textwidth]{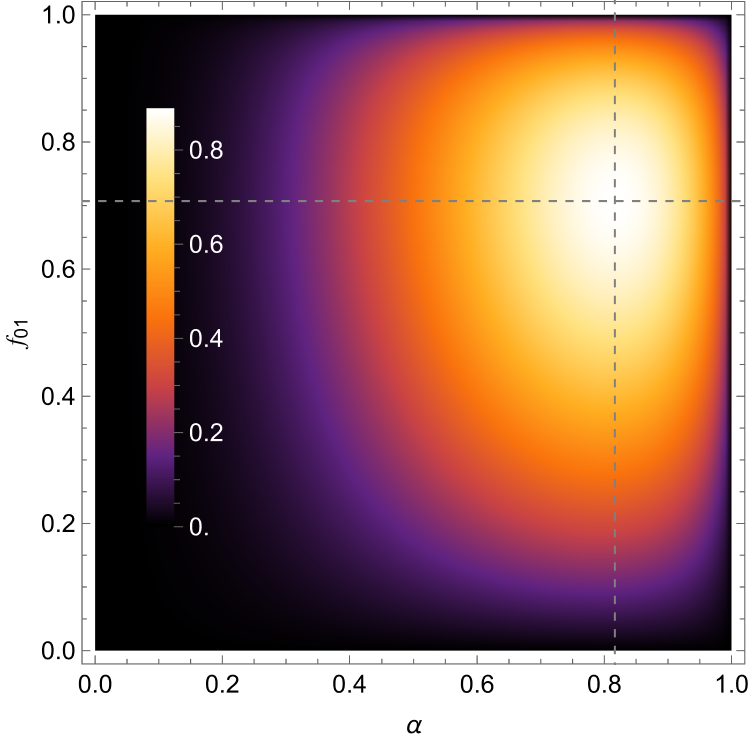}
        \caption{$F_{AB\bar{B}}$ versus $\alpha$ and $f_{01}$.}
        \label{f40}
    \end{subfigure}\hspace{0.32cm}
    \begin{subfigure}{0.42\textwidth}
        \centering
        \includegraphics[width=\textwidth]{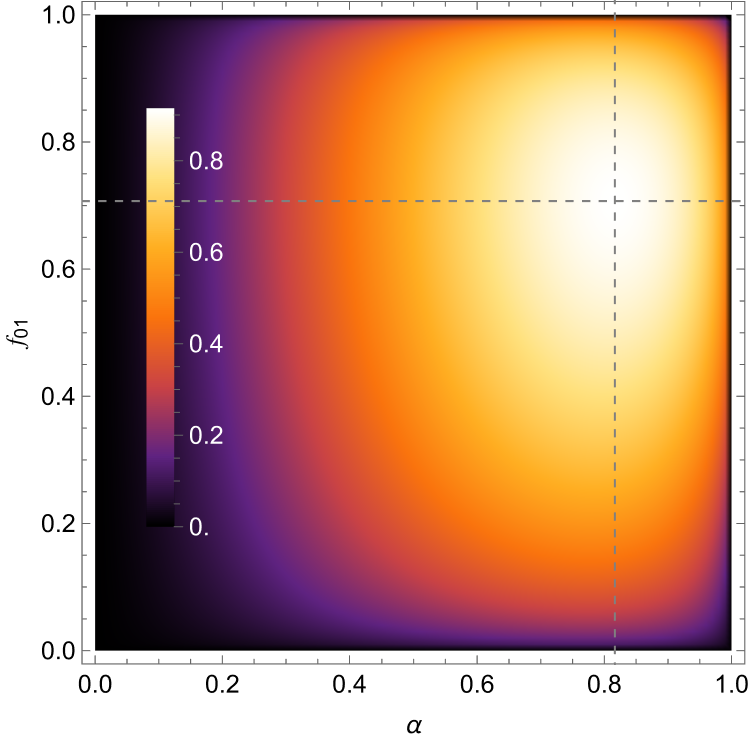}
        \caption{$V_{AB\bar{B}}$ versus $\alpha$ and $f_{01}$.}
        \label{f41}
    \end{subfigure}\vspace{0.5cm}
        \begin{subfigure}{0.42\textwidth}
        \centering
        \includegraphics[width=\textwidth]{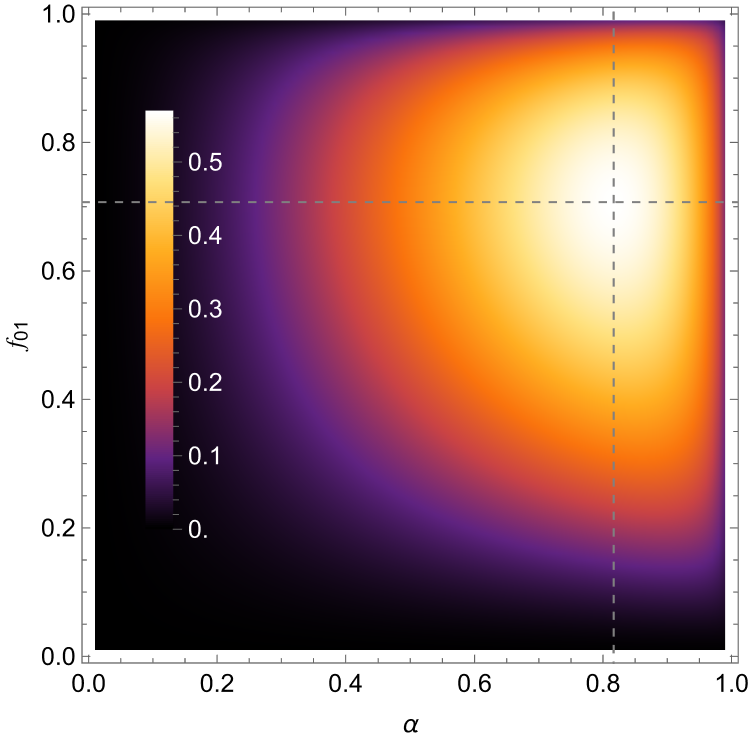}
        \caption{$h$ versus $\alpha$ and $f_{01}$.}
        \label{f42}
    \end{subfigure}\hspace{0.32cm}
        \begin{subfigure}{0.42\textwidth}
        \centering
        \includegraphics[width=\textwidth]{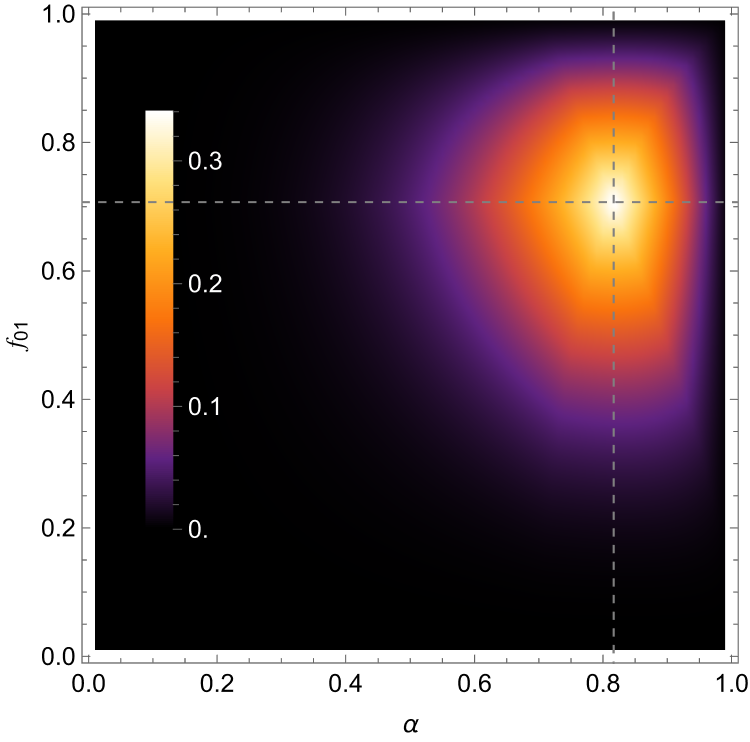}
        \caption{$l$ versus $\alpha$ and $f_{01}$.}
        \label{f43}
    \end{subfigure}
    \caption{The density plots for tripartite measures for state $\left|Bell\right\rangle_{AB\bar{B}}$. The global maxima of all four measures agree on $\alpha=\sqrt{2/3}$ and $f_{01}=1/\sqrt{2}$, indicated by dashed, cross lines in each plot. $f_{01}=1/\sqrt{2}$ is the critical line that always gives a local maximum for a given $\alpha$, whereas $\alpha=\sqrt{2/3}$ does not. The L-entropy varies sharply around its peak, where it is not differentiable. All four vanish at the boundaries $\alpha=0,1$ or $f_{01}=0,1$ where the state becomes separable. For the scenarios considered, $f_{01}$ varies between $0$ and $1/\sqrt{2}$.}
    \label{threes}
\end{figure}

The invariance of bipartite entanglement across $A|B\bar{B}$, however, does not preclude a nontrivial modification of the genuine tripartite entanglement structure of the state. In particular, the Bogoliubov transformation introduces correlations 
involving the additional mode $\bar{B}$, giving rise to genuine tripartite entanglement among $A$, $B$, and $\bar{B}$ for generic values of $\alpha$ and $f_{01}$. Utilizing the reduced density matrices and the corresponding bipartite entanglement measures obtained above, we arrive at the following analytic expressions 
for the tripartite entanglement measures $F$ and $V$:\footnote{The analytic expressions for the measures $h$ and $l$ are relegated to \cref{app_eq}.}
\begin{align}
F_{AB\bar{B}}&=\frac{8\left(-f_{01}^{4}\left(-1+f_{01}^{2}\right)^{2}\alpha^{10}\left(-1+\alpha^{2}\right)^{2}\left(-1+\left(1-f_{01}^{2}+f_{01}^{4}\right)\alpha^{2}\right)\right)^{1/4}}{3^{1/4}},\nonumber\\
V_{AB\bar{B}}&=2\sqrt{2}\left(-f_{01}^{2}\left(-1+f_{01}^{2}\right)\alpha^{6}\left(-1+\alpha^{2}\right)\left(-1+\alpha^{2}+f_{01}^{2}\left(-1+f_{01}^{2}\right)\alpha^{4}\right)\right)^{1/4}.
\end{align}
The dependence of the various genuine tripartite entanglement measures on the Bogoliubov coefficient $f_{01}$ and the initial-state parameter $\alpha$ is depicted in \cref{f40,f41,f42,f43}.

\begin{figure}[http]
    \centering
    \begin{subfigure}{0.32\textwidth}
        \centering
        \includegraphics[width=\textwidth]{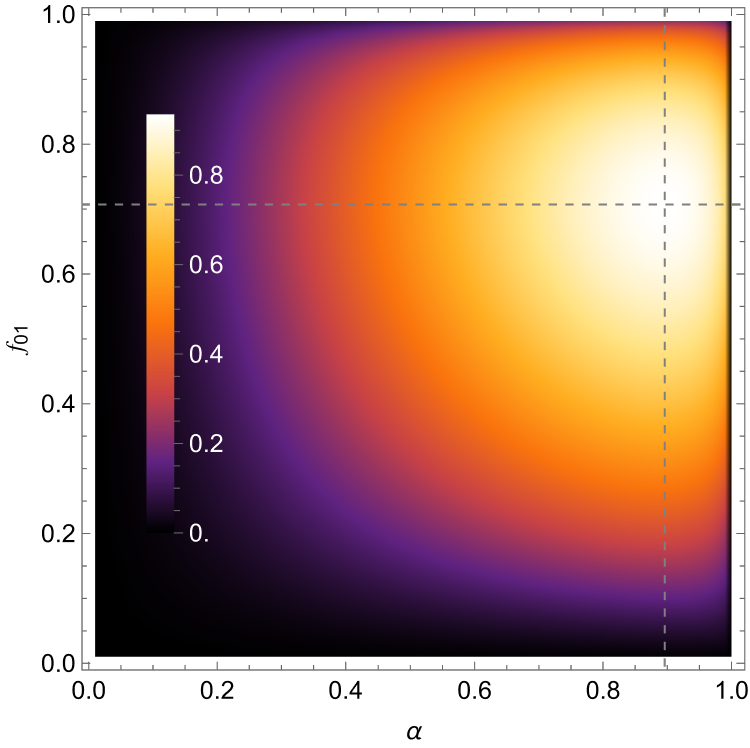}
        \caption{$F_{4}$ versus $\alpha$ and $f_{01}$.}
        \label{f44}
    \end{subfigure}
    \begin{subfigure}{0.32\textwidth}
        \centering
        \includegraphics[width=\textwidth]{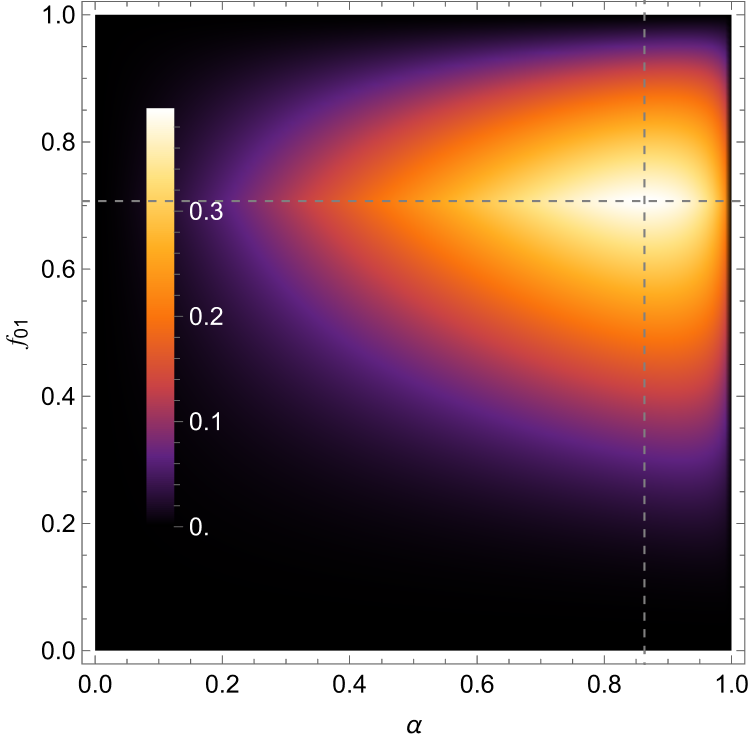}
        \caption{$l$ versus $\alpha$ and $f_{01}$.}
        \label{f45}
    \end{subfigure}
        \begin{subfigure}{0.32\textwidth}
        \centering
        \includegraphics[width=\textwidth]{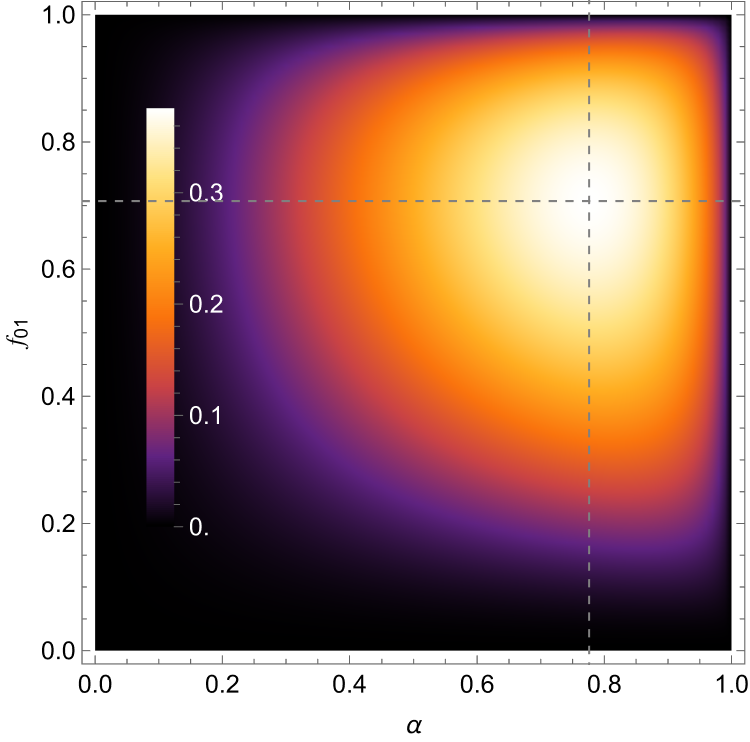}
        \caption{$h$ versus $\alpha$ and $f_{01}$.}
        \label{f46}
    \end{subfigure}
    \caption{The density plots for quadripartite measures for state $\left|Bell\right\rangle_{A\bar{A}B\bar{B}}$. The global maxima of all three agree on $f_{01}=1/\sqrt{2}$ and $\alpha=0.896,0.863,0.776$ for (a), (b), (c), indicated by dashed, cross lines in each plot. $f_{01}=1/\sqrt{2}$ is the critical line that always gives a local maximum for a given $\alpha$, whereas $\alpha=0.896,0.863,0.776$ do not. The L-entropy varies sharply around its peak. All three vanish at the boundaries $\alpha=0,1$ or $f_{01}=0,1$ where the state becomes separable.}
    \label{fours}
\end{figure}

\begin{figure}[h]
    \centering
    \begin{subfigure}{0.42\textwidth}
        \centering
        \includegraphics[width=\textwidth]{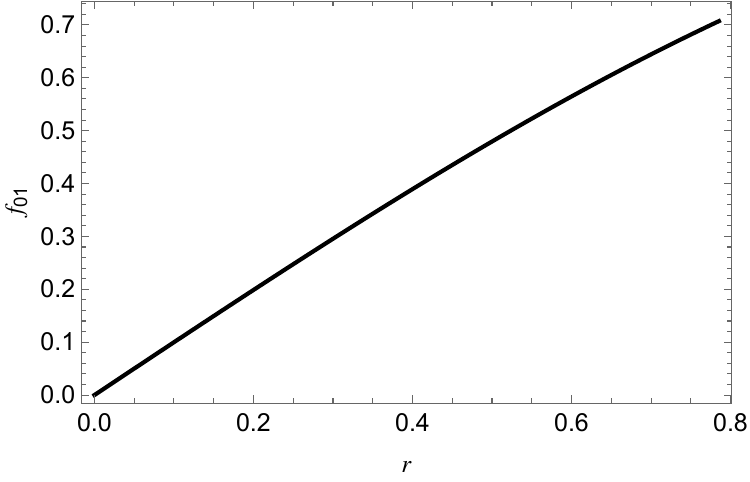}
        \caption{$f_{01}$ versus $r$ for Scenario I.}
        \label{f471}
    \end{subfigure}\hspace{0.32cm}
    \begin{subfigure}{0.42\textwidth}
        \centering
        \includegraphics[width=\textwidth]{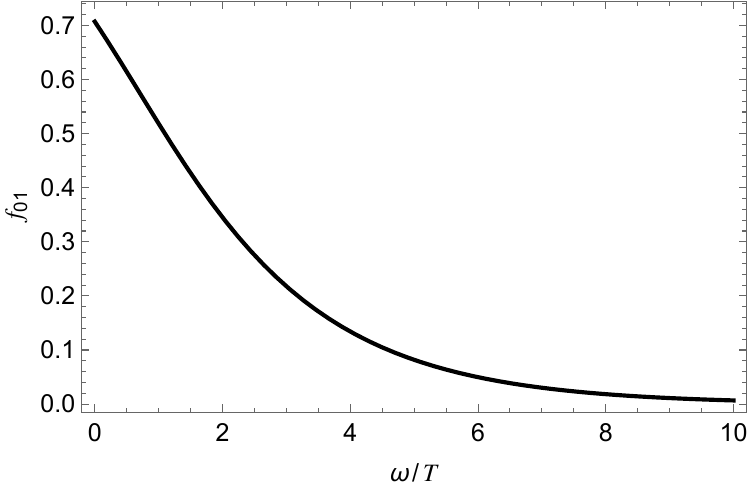}
        \caption{$f_{01}$ versus $\omega/T$ for Scenario II.}
        \label{f482}
    \end{subfigure}\vspace{0.32cm}
    \begin{subfigure}{0.42\textwidth}
        \centering
        \includegraphics[width=\textwidth]{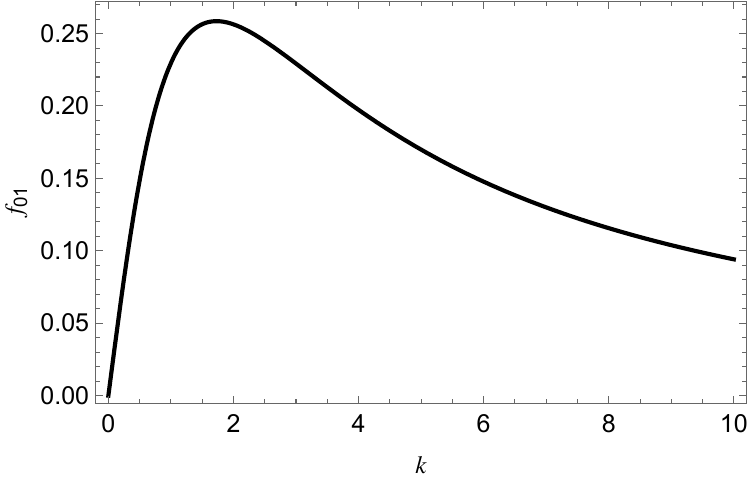}
        \caption{$f_{01}$ versus $k$ at $m=1$ for Scenario III.}
        \label{f491}
    \end{subfigure}\hspace{0.32cm}
    \begin{subfigure}{0.42\textwidth}
        \centering
        \includegraphics[width=\textwidth]{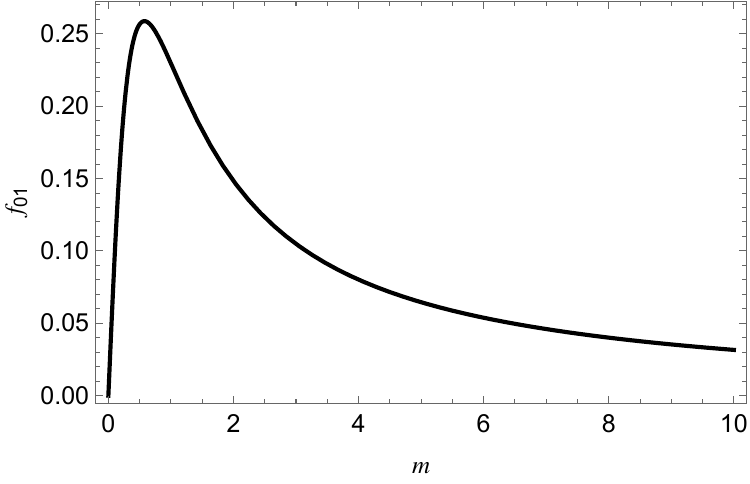}
        \caption{$f_{01}$ versus $m$ at $k=1$ for Scenario III.}
        \label{f492}
    \end{subfigure}
    \caption{The Bogoliubov coefficient $f_{01}$ with respect to the non-inertial parameters in each scenario. For Scenarios I and II, the acceleration and temperature are closely related since near the horizon their geometries are equivalent. For Scenario III, $f_{01}$ possesses a peak localized at nonzero $k$ and $m$.}
    \label{f01s}
\end{figure}

An analogous analysis can be carried out for the four-party state $\left|Bell\right\rangle_{A\bar{A}B\bar{B}}$ to characterize its genuine quadripartite entanglement structure. However, owing to the considerably more involved nature of the resulting analytic expressions, we refrain from presenting them explicitly and instead illustrate their behavior numerically in \cref{f44,f45,f46}. Furthermore, in \cref{f01s}, we depict the dependence of the 
Bogoliubov coefficient $f_{01}$ on the relevant physical parameters for Scenarios I-III, as prescribed by \cref{con0,blackhole,expandsq}. It is important to emphasize that this functional dependence is independent of the choice of the initial state in \cref{bell34} and, hence, of the corresponding entanglement profiles presented in \cref{threes,fours}. Combining these two independent functional dependences, we subsequently obtain the behavior of the various multipartite entanglement measures as functions of the physical parameters $r$, $\omega/T$, $m$, and $k$, characterizing the respective non-inertial settings.

A salient feature emerging from the analysis of both the tripartite and quadripartite configurations is the monotonic enhancement of genuine multipartite entanglement with increasing $f_{01}$ over the interval $0\leq f_{01}\leq 1/\sqrt{2}$, for fixed nontrivial values of $\alpha$. Interestingly, this qualitative behavior is shared by all the GME measures considered in the present analysis, irrespective of their distinct mathematical constructions. Since $f_{01}$ represents the probability amplitude associated with particle creation under the Bogoliubov transformation, this observation highlights the role of non-inertial mode decomposition in the generation of genuine multipartite quantum correlations. Furthermore, the independence of this observation from the specific functional dependence of $f_{01}$ on the underlying non-inertial parameters reveals a common 
qualitative feature of the multipartite entanglement structure across the various physical scenarios investigated in the subsequent sections.

\subsubsection{Scenario I}
In this section, we consider Scenario I separately where $A$ is a stationary observer and $B$ moves with uniform acceleration. For an initial generalized Bell state shared by $A$ and $B$, by choosing $f_{01}=\sin{r}$, the evolved state under acceleration of $B$ can be written as
\begin{align}
\label{RindlerBell}
\left|Bell\right\rangle_{AB\bar{B}}=\alpha\cos{r}\left|000\right\rangle+\alpha\sin{r}\left|011\right\rangle+\sqrt{1-\alpha^{2}}\left|110\right\rangle,
\end{align}
where we have used \cref{con0,gen_bell}. For $\alpha=0$ and $1$, the initial state reduces to separable states. In these cases, the non-inertial transformation generates no genuine tripartite entanglement as the L-entropy and concurrence fill remain zero for all values of the acceleration parameter $r$. We will find that this behavior persists in the corresponding black hole and expanding-universe settings. This demonstrates that an initially separable state does not develop genuine multipartite entanglement solely as a consequence of the non-inertial transformation.

\begin{figure}[http]
    \centering
    \begin{subfigure}{0.42\textwidth}
        \centering
        \includegraphics[width=\textwidth]{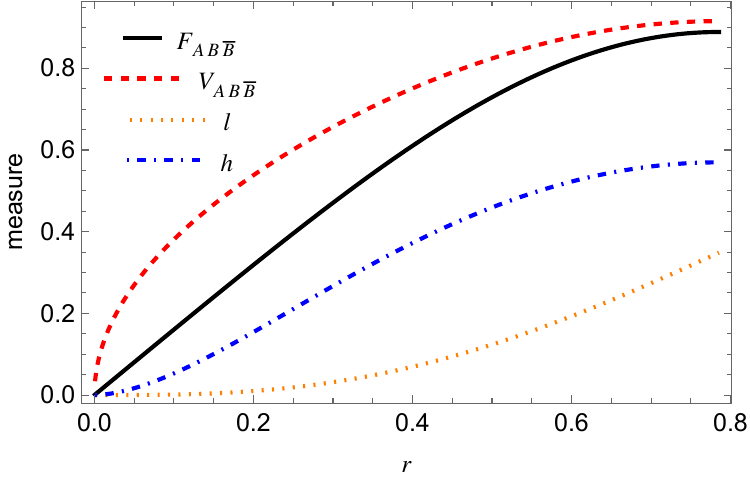}
        \caption{The measures versus $r$ for $\alpha=\sqrt{2/3}$.}
        \label{f23}
    \end{subfigure}\hspace{0.32cm}
    \begin{subfigure}{0.42\textwidth}
        \centering
        \includegraphics[width=\textwidth]{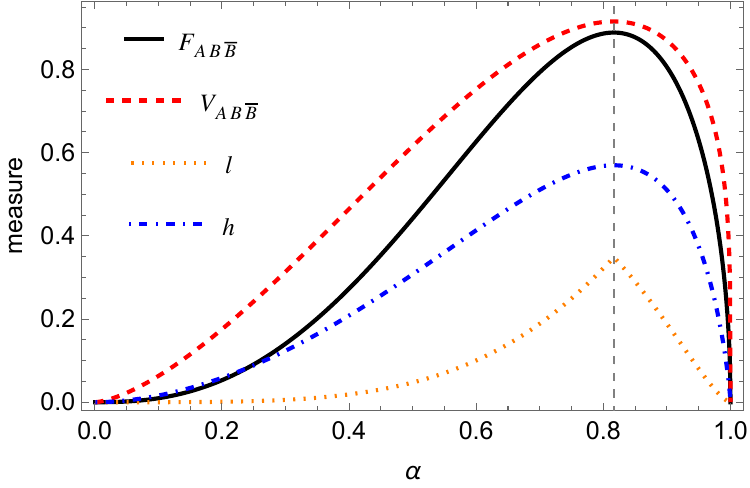}
        \caption{The measures versus $\alpha$ for $r=\pi/4$.}
        \label{f22}
    \end{subfigure}
    \caption{The comparison of measures in the parameter space $\left(\alpha,r\right)$ of the Rindler spacetime. In (a), all measures are growing monotonically with $r$. At $r=0$, the state \cref{RindlerBell} becomes separable for $\bar{B}$, giving zeros for tripartite measures. In (b), the maxima are at the same $\alpha=\sqrt{2/3}\approx0.816$ (dashed vertical line) which occurs only in the limit of infinite acceleration $r=\pi/4$.}
\end{figure}

In \cref{f23}, the measures $F_{AB\bar{B}}$, $V_{AB\bar{B}}$, $l$, and $h$ at $\alpha=\sqrt{2/3}$ increase monotonically with the acceleration parameter, with the largest multipartite entanglement attained in the infinite-acceleration limit $r=\pi/4$. Indeed, for any fixed $\alpha$, the measures vary monotonically with acceleration $r$. Evidently, for $\alpha=0$ and $1$, the measures vanish identically for all values of $r$. These two limiting cases correspond to separable initial states, demonstrating that acceleration alone cannot generate multipartite entanglement when the initial state is completely separable.\footnote{Note that for the present construction where a single initial subsystem is resolved into two mode sectors, the transformation admits a representation that is local with respect to the original partition, provided that both output sectors are grouped as one party, for example, $ABC$ and $AB\left(C\bar{C}\right)$. Tracing out the inaccessible sector then induces a local quantum channel on the remaining subsystem. However, under the $AB\left(C\bar{C}\right)$ partitioning, the three measures are unchanged, and the L-entropy changes only through its dimension-dependent normalization as
\begin{align}
F_{ABC}=F_{AB\left(C\bar{C}\right)}, \quad V_{ABC}=V_{AB\left(C\bar{C}\right)}, \quad h_{ABC}=h_{AB\left(C\bar{C}\right)}, \quad l_{ABC}=2^{1/3}l_{AB\left(C\bar{C}\right)}.
\end{align}
Furthermore, the relativistic mode decomposition is not a local operation with respect to the finer partition in which the two output sectors are treated as independent parties. The emergence of multipartite entanglement in the enlarged description therefore does not conflict with LOCC monotonicity, which refers to a fixed assignment of subsystems to parties.}

On the other hand, for fixed maximal acceleration $r=\pi/4$, \cref{f22} shows that each measure increases from $\alpha=0$, reaches a maximum at an intermediate value of $\alpha=\sqrt{2/3}$, and subsequently decreases towards $\alpha=1$. Note that the initial state with $\alpha=1/\sqrt{2}$ exhibits a comparatively smaller value of multipartite entanglement than $\alpha=\sqrt{2/3}$, although it is for a maximally entangled initial Bell state. While $F_{AB\bar{B}}$, $V_{AB\bar{B}}$, and $h$ vary smoothly with $\alpha$, the L-entropy exhibits non-smooth features arising from the minimization over entanglement entropies associated with different bipartitions. As the subsystem Hilbert-space dimensions vary, the bipartition that attains the minimum can change. Such transitions between the minimizing branches produce non-smooth behavior in L-entropy. Notably, at $r=\pi/4$, the maxima of all four measures occur at the common value $\alpha_{\rm max}=\sqrt{2/3}$. For this particular choice of parameters, $r=\pi/4$ and $\alpha=\alpha_{\rm max}$, all coefficients appearing in \cref{RindlerBell} become identical, which indicates that the state in \cref{RindlerBell} is a W state under a flip of one qubit. However, for any other value of the acceleration, the value of $\alpha_{\rm max}$ generally differs among the four measures, indicating that they do not identify a unique state as possessing maximal tripartite entanglement. The locations of these maxima can be determined directly from the corresponding analytic expressions given as 
\begin{align}
\label{Rcomposite}
F_{AB\bar{B}}&=4\left(\frac{2}{3}\right)^{1/4}\sqrt{\alpha^{5}-\alpha^{7}}\left(8-7\alpha^{2}-\alpha^{2}\cos{\left(4r\right)}\right)^{1/4}\sin{r}\cos{r},\nonumber\\
V_{AB\bar{B}}&=2\sqrt{2}\left(-\alpha^{6}\left(-1+\alpha^{2}\right)\cos^{2}{r}\left(-1+\alpha^{2}\cos^{2}{r}\right)\sin^{2}{r}\left(-1+\alpha^{2}\sin^{2}{r}\right)\right)^{1/4},
\end{align}
where the analytic forms of $h$ and $l$ are given in \cref{app_eq}. At $r=\pi/4$ and $\alpha=\alpha_{max}=\sqrt{2/3},$\footnote{Exact values such as $F_{AB\bar{B}}=8/9$ and $V_{AB\bar{B}}=(8/9)^{3/4}$ are available and can be evaluated to any precision. We omit them because some are lengthy.}
\begin{align}
\label{finite}
F_{AB\bar{B}}=0.8889, \quad V_{AB\bar{B}}=0.9155, \quad h=0.5697, \quad l=0.3486.
\end{align}

\subsubsection{Scenario II}
For the Schwarzschild black hole scenario, $B$ moves close to the horizon, whereas $A$ remains at the asymptotic region. Here, the effective state can be written by choosing $f_{01}=1/\sqrt{1+e^{\omega/T}}$ as
\begin{align}
\label{blackholebell}
\left|Bell\right\rangle_{AB_{out}B_{in}}&=\frac{\alpha}{\sqrt{1+e^{-\omega/T}}}\left|000\right\rangle+\frac{\alpha}{\sqrt{1+e^{\omega/T}}}\left|011\right\rangle+\sqrt{1-\alpha^{2}}\left|110\right\rangle.
\end{align}
Subsequently, we compute $F_{AB\bar{B}}$ and $V_{AB\bar{B}}$ for the effective tripartite state as
\begin{align}
F_{AB\bar{B}}&=\frac{2\sqrt{2}\left(-\alpha^{10}\left(-1+\alpha^{2}\right)^{2}\left(-2+\alpha^{2}+2\left(-1+\alpha^{2}\right)\cosh{\frac{\omega}{T}}\right)\text{sech}^{6}{\frac{\omega}{2T}}\right)^{1/4}}{3^{1/4}},\nonumber\\
V_{AB\bar{B}}&=\sqrt{2}\alpha^{3/2}\left(2-4\alpha^{2}+3\alpha^{4}-\alpha^{6}+2\left(-1+\alpha^{2}\right)^{2}\cosh{\frac{\omega}{T}}\right)^{1/4}\text{sech}{\frac{\omega}{2T}},
\end{align}
where, at $\alpha=\sqrt{2/3}$ and in the limit $\omega/T\to0$, the multipartite entanglement measures approach the finite maximal values the same as \cref{finite}. Note that a similar observation can be made using the expressions for $h$ and $l$ whose explicit forms are given in \cref{app_eq}. In contrast, in the opposite limit $\omega/T\to\infty$, all four measures vanish, indicating the absence of tripartite entanglement.

\begin{figure}
    \centering
    \begin{minipage}{0.42\textwidth}
        \centering
        \includegraphics[width=\textwidth]{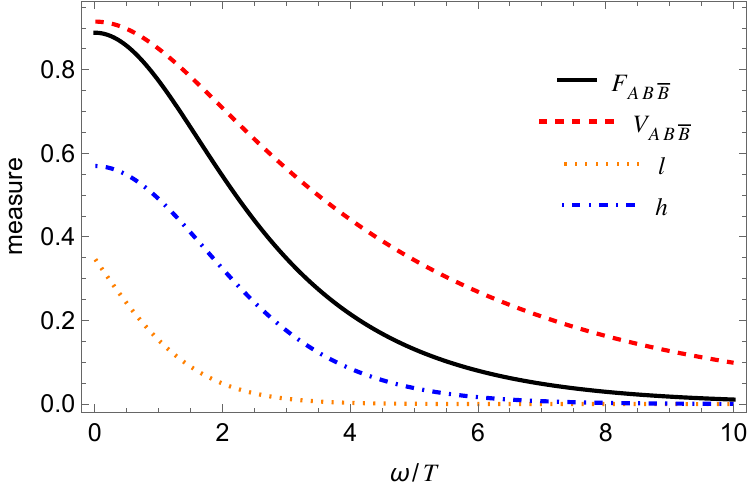}
    \end{minipage}
    \caption{The comparison of measures as functions of $\omega/T$ of the black hole spacetime at $\alpha=\sqrt{2/3}$. The low $\omega/T$ modes dominate the measures, which exhibit qualitatively similar features.}
    \label{f25e}
\end{figure}

Fixing the state parameter to $\alpha=\sqrt{2/3}$, in \cref{f25e}, we plot $F_{AB\bar{B}}$, $V_{AB\bar{B}}$, $l$, and $h$ as functions of the ratio $\omega/T$. In this case, all four measures display the same qualitative behavior: they decrease monotonically from finite initial values and eventually vanish. Since the Hawking temperature decreases with increasing black hole mass, these results imply that, for a fixed mode frequency, more massive black holes suppress the generation of tripartite entanglement across the horizon. Furthermore, varying the state parameter $\alpha$ at fixed $\omega/T$ leads to a behavior analogous to that shown in \cref{f22} for $l$, $h$, $F_{AB\bar{B}}$, and $V_{AB\bar{B}}$, although the location of the maximum generally depends on the chosen value of $\omega/T$. In the limit $\omega/T\to 0$, all four measures attain their maxima at the common value $\alpha_{\rm max}=\sqrt{2/3}$, in agreement with the corresponding result in \cref{f22}. Note that in this limit, the state in \cref{blackholebell} is related to the W state by a single-qubit flip.

\subsubsection{Scenario III}
Unlike Scenarios I and II, where only one of the two qubits is subjected to the relativistic effect while the other remains unaffected, in Scenario III both observers are taken to reside in the same expanding universe. Accordingly, both qubits undergo the same relativistic transformation as a consistent description within a common spacetime background. We use \cref{expandsq,gen_bell} to formulate the effective quadripartite states among $A$, $\bar{A}$, $B$, and $\bar{B}$ as
\begin{align}\label{scen3state}
\left|Bell\right\rangle_{A\bar{A}B\bar{B}}=\alpha f_{00}^{2}\left|0000\right\rangle+\alpha f_{01}f_{00}\left(\left|1100\right\rangle+\left|0011\right\rangle\right)+\alpha f_{01}^{2}\left|1111\right\rangle+\sqrt{1-\alpha^{2}}\left|1010\right\rangle,
\end{align}
where the coefficients in \cref{scen3state} are
\begin{align}
f_{00}=\frac{1}{\sqrt{1+\left|\gamma^{-}\left(k\right)\chi\left(k\right)\right|^{2}}}, \quad f_{01}=-\frac{\gamma^{-*}\left(k\right)\chi\left(k\right)}{\sqrt{1+\left|\gamma^{-}\left(k\right)\chi\left(k\right)\right|^{2}}}.
\label{factors}
\end{align}
The state in \cref{scen3state} can therefore be regarded as an effective quadripartite state, for which we evaluate the applicable quadripartite entanglement measures L-entropy, Markov gap, and entropic fill at $\alpha=\sqrt{2/3}$.

\begin{figure}[http]
    \centering
    \begin{subfigure}{0.42\textwidth}
        \centering
        \includegraphics[width=\textwidth]{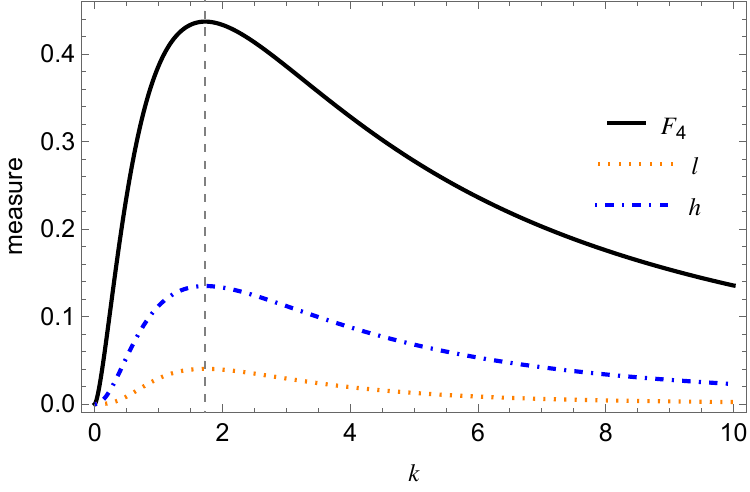}
        \caption{The measures versus $k$ for $m=1$.}
        \label{f27}
    \end{subfigure}\hspace{0.32cm}
    \begin{subfigure}{0.42\textwidth}
        \centering
        \includegraphics[width=\textwidth]{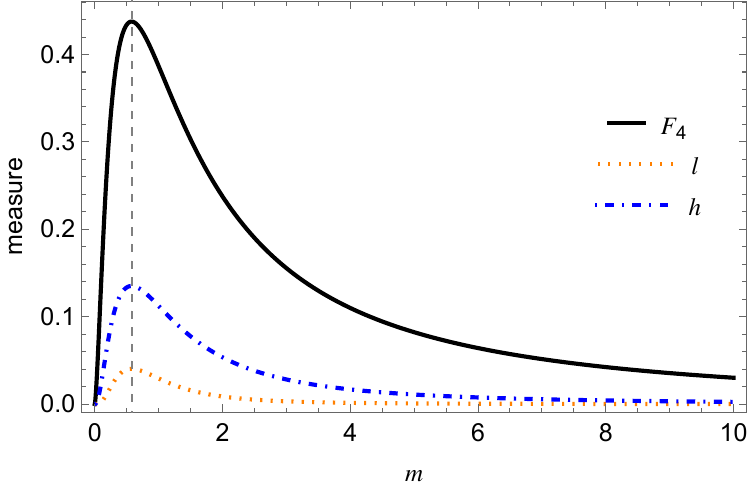}
        \caption{The measures versus $m$ for $k=1$.}
        \label{f26}
    \end{subfigure}\hspace{0.32cm}
    \caption{The comparison of measures in the parameter space $\left(m,k\right)$ of the expanding spacetime. In (a), for all the measures, the maxima are at the same $k=1.73$ (dashed vertical line). In (b), for all the measures, the maxima are at the same $m=0.577$ (dashed vertical line). All measures exhibit single optimal values with respect to increases of $m$ and $k$, where the optimal values of $m$ and $k$ match with those obtained from optimizing the coefficients in \cref{factors}.}
\end{figure}

Before turning to the multipartite entanglement measures, we first evaluated the entanglement entropy as a consistency check and recovered the same qualitative behavior reported in \cite{Fuentes:2010dt}, as expected from the structure of the coefficients given in \cref{factors}. We then consider the multipartite quantities. Since the analytic expressions for $l$, $h$, and $F_{4}$ are rather involved, we do not present them explicitly here and instead focus on their dependence on the parameters $m$ and $k$. In \cref{f26,f27}, we compare $l$, $h$, and $F_{4}$ simultaneously at varying $k$ at fixed $m$ and $m$ at fixed $k$, respectively. As expected, all three measures exhibit the same qualitative behavior: an initial increase, followed by a maximum, and a subsequent asymptotic decay towards zero. Furthermore, for a given choice of the remaining parameter, all three quantities attain their maximal values at the same value of $k$ or $m$, indicating that these measures consistently identify the maximally entangled configuration in this scenario. 

\subsection{Tripartite system}\label{tripartite}
Here, we will consider tripartite systems where each party consists of a single qubit. This three-qubit system has been studied and all possible tripartite entanglement has been classified into two classes \cite{Dur:2000zz}, the W and the GHZ class, where any state from one class cannot be transformed to a state in the other class using only LOCC. We will study the representative states from each of these classes, the W state and the GHZ state, as
\begin{align}\label{wghzstates}
\left|GHZ\right\rangle=\frac{1}{\sqrt{2}}\left(\left|000\right\rangle+\left|111\right\rangle\right), \quad \left|W\right\rangle=\frac{1}{\sqrt{3}}\left(\left|100\right\rangle+\left|010\right\rangle+\left|001\right\rangle\right).
\end{align}

These states exhibit complementary patterns of multipartite entanglement. The GHZ state possesses genuine multipartite entanglement that is highly fragile under the loss of a single party, as tracing out any one subsystem completely destroys the entanglement among the remaining parties, leaving a fully separable state. Interestingly, the strong global correlations of the GHZ state make it valuable for quantum-information protocols requiring collective multipartite correlations and security, including quantum secret sharing and multipartite quantum teleportation. In contrast, the W state exhibits remarkable robustness against the loss of a party. Tracing out any one of its subsystems leaves the remaining parties in a mixed state that retains bipartite entanglement, with the corresponding pairwise concurrence attaining its maximal value allowed within the reduced state. This robustness makes the W state particularly relevant for quantum-information tasks in which entanglement must persist despite the loss of a subsystem. Consistent with the greater utility of the GHZ state over the W state for quantum-information protocols such as quantum teleportation \cite{Joo_2003}, the stronger genuine multipartite entanglement of the GHZ state is also reflected in both the concurrence fill and the L-entropy, as in \cref{table0}.

However, for the Markov gap we observe the opposite characteristics as
\begin{align}
\label{Wcomposite2}
h^{\left|GHZ\right\rangle}=0<h^{\left|W\right\rangle}\approx0.5697.
\end{align}
Note that the vanishing Markov gap for the GHZ state implies that the Markov gap is not a GME measure.

The contrasting characteristics of the GHZ and W states provide a natural motivation for examining how relativistic effects modify distinct classes of genuine multipartite entanglement. Here we will keep $A$ and $B$ as the static observer and $C$ as the non-inertial observer. Effectively, the $ABC$ system evolves to an $ABC\bar{C}$ system where we will utilize entropic fill, L-entropy, and the Markov gap as the measures of quadripartite entanglement.

Note that it is possible to adopt the same strategy as in \cref{gendis} by first characterizing the genuine quadripartite entanglement measures in terms of the Bogoliubov coefficient $f_{01}$ and subsequently extending the analysis to the individual physical scenarios. However, since the present configuration involves only a single independent Bogoliubov coefficient, such an analysis will closely yield the characteristics obtained in \cref{gendis} without offering further qualitative insights. To avoid redundancy, we therefore present our results directly in terms of the relevant physical parameters $r$ and $\omega/T$.

\subsubsection{Scenario I}
\begin{figure}[http]
    \centering
    \begin{subfigure}{0.42\textwidth}
        \centering
        \includegraphics[width=\textwidth]{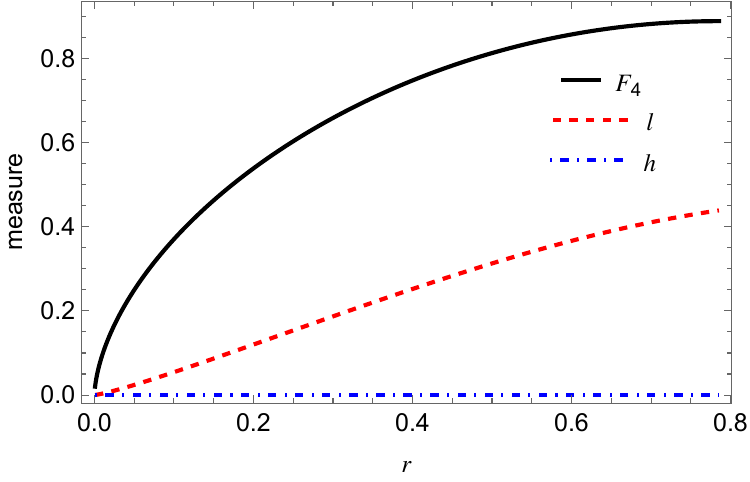}
        \caption{The measures versus $r$ for GHZ state.}
        \label{f28}
    \end{subfigure}\hspace{0.32cm}
    \begin{subfigure}{0.42\textwidth}
        \centering
        \includegraphics[width=\textwidth]{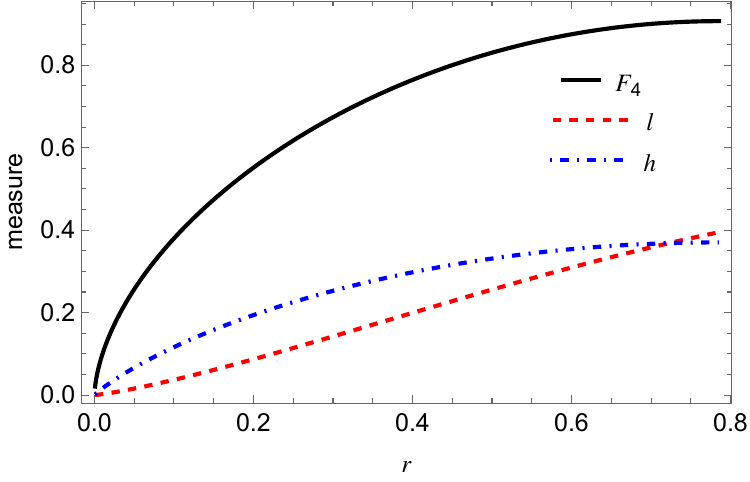}
        \caption{The measures versus $r$ for W state.}
        \label{f29}
    \end{subfigure}
    \caption{The comparison of measures for the GHZ and W states in the Rindler spacetime. In (a), for the GHZ state, measures $F_{4}$ and $l$ are monotonically increasing, while $h$ remains at $0$. In (b), for the W state, all measures are monotonically increasing.}
\end{figure}

We now consider the GHZ and W states in Scenario I, where the party $C$ undergoes uniform acceleration. As a consequence, the initially tripartite states are mapped to effective quadripartite systems. Using \cref{con0,wghzstates}, the resulting $ABC\bar{C}$ states can be written as 
\begin{align}\label{GHZWI}
\left|GHZ\right\rangle_{ABC\bar{C}}&=\frac{1}{\sqrt{2}}\left(\cos{r}\left|0000\right\rangle+\sin{r}\left|0011\right\rangle+\left|1110\right\rangle\right),\nonumber\\
\left|W\right\rangle_{ABC\bar{C}}&=\frac{1}{\sqrt{3}}\left(\cos{r}\left|1000\right\rangle+\sin{r}\left|1011\right\rangle+\cos{r}\left|0100\right\rangle+\sin{r}\left|0111\right\rangle+\left|0010\right\rangle\right).
\end{align}
For these effective quadripartite systems, we characterize the multipartite entanglement using the entropic fill $F_4$, the L-entropy $l$, and the Markov gap $h$. In \cref{f28}, we plot these three measures as functions of the acceleration parameter $r$ for the evolved GHZ state. The entropic fill and the L-entropy exhibit qualitatively similar behavior: both vanish in the inertial limit and increase monotonically with acceleration, signaling the generation of quadripartite entanglement. In sharp contrast, the Markov gap remains identically zero over the entire acceleration range. This provides another explicit example of the inability of the Markov gap to serve as a faithful measure of multipartite entanglement in the present setup.

Similarly, in \cref{f29}, we present the corresponding results for the evolved W state. In this case, all three measures, $F_4$, $l$, and $h$, increase monotonically with the acceleration parameter. In particular, unlike the GHZ case, the Markov gap becomes nonzero and grows with increasing acceleration. The comparison therefore highlights a pronounced state dependence of the Markov gap as it detects the acceleration-induced quadripartite entanglement for the W state, while remaining completely insensitive to it for the GHZ state. In addition, in \cref{table01}, the states are ranked for the L-entropy and entropic fill, which give opposite orderings at maximal mixing.

\begin{table}[http]
\begin{center}
\begin{tabular}{ |c|c|c|c|c| }
\hline
$3$-qubit state &  $h$ &  $l$ & $F_{ABC}$ & $V_{ABC}$\\
\hline
GHZ & $0$ & $1$ & $1$ &$1$\\
\hline
W & $0.5697$ & $0.3486$ & $0.8889$ & $0.9155$\\
\hline
\end{tabular}
\caption{List of measures for three-qubit states. The Markov gap for the GHZ state vanishes while giving a nonzero value for the W state.}
\label{table0}
\end{center}
\end{table}

\begin{table}[h]
\begin{center}
\begin{tabular}{ |c|c|c|c| }
\hline
evolved $4$-qubit state & max $h$ & max $l$ & max $F_{4}$\\
\hline
GHZ & $0$ & $0.4391$ & $0.8892$\\
\hline
W & $0.3704$ & $0.3950$ & $0.9072$\\
\hline
\end{tabular}
\caption{List of maximal values of measures for the evolved four-qubit states \cref{GHZWI,GHZWII}. The maximal values for Scenarios I and II are identical since $r=\pi/4$ is equivalent to $\omega/T=0$.}
\label{table01}
\end{center}
\end{table}

\subsubsection{Scenario II}
\begin{figure}[http]
    \centering
    \begin{subfigure}{0.42\textwidth}
        \centering
        \includegraphics[width=\textwidth]{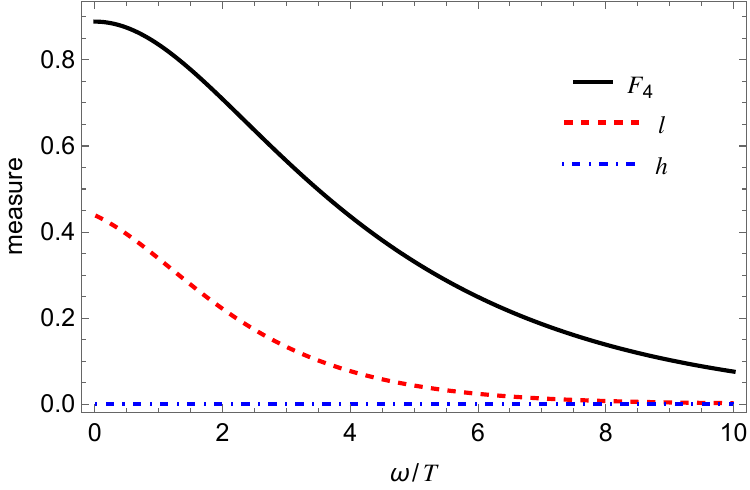}
        \caption{The measures versus $\omega/T$ for GHZ state.}
        \label{f30b}
    \end{subfigure}\hspace{0.32cm}
    \begin{subfigure}{0.42\textwidth}
        \centering
        \includegraphics[width=\textwidth]{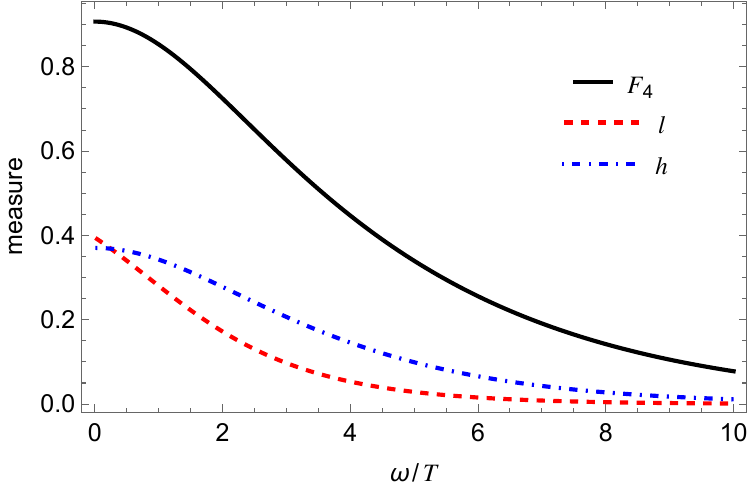}
        \caption{The measures versus $\omega/T$ for W state.}
        \label{f32b}
    \end{subfigure}
    \caption{The comparison of measures for the GHZ and W states in the black hole spacetime. The measures $F_{4}$ and $l$ decrease towards zero with increasing $\omega/T$, while $h$ vanishes for the GHZ state.}
\end{figure}

We now consider the configuration in which party $C$ moves close to the black hole horizon, while $A$ and $B$ remain at the asymptotic region. Using \cref{blackhole,wghzstates}, the corresponding effective quadripartite states can be written as
\begin{align}\label{GHZWII}
\left|GHZ\right\rangle_{ABC\bar{C}}&=\frac{1}{\sqrt{2}}\left(\frac{\left|0000\right\rangle}{\sqrt{1+e^{-\omega/T}}}+\frac{\left|0011\right\rangle}{\sqrt{1+e^{\omega/T}}}+\left|1110\right\rangle\right),\nonumber\\
\left|W\right\rangle_{ABC\bar{C}}&=\frac{1}{\sqrt{3}}\left(\frac{\left|1000\right\rangle}{\sqrt{1+e^{-\omega/T}}}+\frac{\left|1011\right\rangle}{\sqrt{1+e^{\omega/T}}}+\frac{\left|0100\right\rangle}{\sqrt{1+e^{-\omega/T}}}+\frac{\left|0111\right\rangle}{\sqrt{1+e^{\omega/T}}}+\left|0010\right\rangle\right).
\end{align}
Using these states, we compute the quadripartite entanglement measures $F_{4}$, $l$, and $h$, and investigate their dependence on the ratio of mode frequency to Hawking temperature. In \cref{f32b,f30b}, we plot these measures as functions of $\omega/T$ for the evolved $\left|GHZ\right\rangle_{ABC\bar{C}}$ and $\left|W\right\rangle_{ABC\bar{C}}$ states. Both $F_{4}$ and $l$ display qualitatively similar behavior as they saturate in the $\omega/T\rightarrow0$ limit, decrease monotonically with $\omega/T$, and eventually approach 0. In contrast, the Markov gap for $\left|GHZ\right\rangle_{ABC\bar{C}}$ state remains identically zero throughout the entire range, reproducing the behavior found for the accelerated GHZ state in Scenario I. These results indicate that the qualitative behavior of the L-entropy in non-inertial settings persists upon increasing the number of parties. However, the same conclusion does not hold for the Markov gap, which exhibits a clear state dependence and fails to detect the quadripartite entanglement generated from the GHZ state.

Note that in Scenarios I and II, the maximal values of $h$, $l$, and $F_4$ coincide, since the evolved states obtained for $r=\pi/4$ in Scenario I and in the limit $\omega/T\to 0$ in Scenario II are identical. A notable difference nevertheless appears in the behavior of $l$ and $F_4$ when the evolved GHZ and W states are compared. According to the L-entropy, the maximal quadripartite entanglement attainable by the evolved GHZ state is larger than that attainable by the evolved W state, whereas $F_4$ predicts the opposite ordering. This discrepancy therefore introduces an ambiguity in determining which of the two initial states can generate a larger maximal amount of multipartite entanglement under the relativistic evolution. In contrast, the L-entropy preserves a consistent ordering between the initial and evolved states: the GHZ state initially possesses a larger amount of tripartite entanglement than the W state, and, after the evolution, also gives rise to a larger maximal quadripartite entanglement.

\subsection{Quadripartite system}\label{quadri}
The classification of quadripartite entanglement has been studied in \cite{Verstraete:2002gqj}. Here we consider eleven quadripartite states including several related by local unitaries or permutations of the parties, which are
\begin{align}
\label{states}
\left|GHZ\right\rangle&=\frac{1}{\sqrt{2}}\left(\left|0000\right\rangle+\left|1111\right\rangle\right),\nonumber\\
\left|W\right\rangle&=\frac{1}{2}\left(\left|0001\right\rangle+\left|0010\right\rangle+\left|0100\right\rangle+\left|1000\right\rangle\right),\nonumber\\
\left|\text{C}_{1}\right\rangle&=\frac{1}{2}\left(\left|0000\right\rangle+\left|0011\right\rangle+\left|1100\right\rangle-\left|1111\right\rangle\right),\nonumber\\
\left|\text{C}_{2}\right\rangle&=\frac{1}{2}\left(\left|0000\right\rangle+\left|0110\right\rangle+\left|1001\right\rangle-\left|1111\right\rangle\right),\nonumber\\
\left|\text{C}_{3}\right\rangle&=\frac{1}{2}\left(\left|0000\right\rangle+\left|0101\right\rangle+\left|1010\right\rangle-\left|1111\right\rangle\right),\nonumber\\
\left|D_{4}\right\rangle&=\frac{1}{\sqrt{6}}\left(\left|0011\right\rangle+\left|1100\right\rangle+\Omega\left(\left|0101\right\rangle+\left|1010\right\rangle\right)+\Omega^{2}\left(\left|0110\right\rangle+\left|1001\right\rangle\right)\right), \quad \Omega=e^{2\pi i/3},\nonumber\\
\left|M\right\rangle&=\frac{i}{2\sqrt{2}}\left(\left|0000\right\rangle+\left|0011\right\rangle+\left|1100\right\rangle+\left|1111\right\rangle\right)\nonumber\\
&+\frac{1}{2\sqrt{6}}\left(\left|0000\right\rangle-\left|0011\right\rangle-\left|1100\right\rangle+\left|1111\right\rangle+2\left|0101\right\rangle+2\left|1010\right\rangle\right),\nonumber\\
\left|BSSB_{4}\right\rangle&=\frac{1}{2\sqrt{2}}\left(\left|0110\right\rangle+\left|1011\right\rangle+i\left(\left|0010\right\rangle+\left|1111\right\rangle\right)+\left(1+i\right)\left(\left|0101\right\rangle+\left|1000\right\rangle\right)\right),\nonumber\\
\left|HD\right\rangle&=\frac{1}{\sqrt{6}}\left(\left|1000\right\rangle+\left|0100\right\rangle+\left|0010\right\rangle+\left|0001\right\rangle+\sqrt{2}\left|1111\right\rangle\right),\nonumber\\
\left|YC\right\rangle&=\frac{1}{2\sqrt{2}}\left(\left|0000\right\rangle-\left|0011\right\rangle-\left|0101\right\rangle+\left|0110\right\rangle+\left|1001\right\rangle+\left|1010\right\rangle+\left|1100\right\rangle+\left|1111\right\rangle\right),\nonumber\\
\left|L\right\rangle&=\frac{1}{2\sqrt{3}}(\left(1+\zeta\right)\left(\left|0000\right\rangle+\left|1111\right\rangle\right)+\left(1-\zeta\right)\left(\left|0011\right\rangle+\left|1100\right\rangle\right)\nonumber\\
&+\zeta^{2}\left(\left|0101\right\rangle+\left|0110\right\rangle+\left|1001\right\rangle+\left|1010\right\rangle\right)), \quad \zeta=e^{2\pi i/3},
\end{align}
we compute the entropic fill, L-entropy, and Markov gap for the representative quadripartite states, as summarized in \cref{table}. Notably, several degeneracies appear in the values of these measures, indicating that different states can be assigned the same amount of multipartite entanglement.\footnote{In \cref{app_un}, it can be shown that each of the pairs $\text{C}_{2}$-YC, $\text{D}_{4}$-M, and HD-L are indeed related by local unitaries ($\left|\text{C}_{2}\right\rangle$ is related to $\left|\text{C}_{1}\right\rangle$ and $\left|\text{C}_{3}\right\rangle$ by permutations under which the L-entropy is invariant) and that they preserve four-party entanglement measures, as in \cref{table}. The difference between $\text{C}_{1,2,3}$-YC states in \cref{table2} implies that the mode decomposition and local unitaries (more precisely, operations to the party $D$, denoted as $U_{D}$) do not commute in general up to preserving the five-party L-entropy, which means
\begin{align}
l_{ABCD\bar{D}}\left(M_{D\bar{D}}U_{local}\left|\text{C}_{1,2,3}\right\rangle\right)\le l_{ABCD\bar{D}}\left(\left(U_{local}\otimes I_{\bar{D}}\right)M_{D\bar{D}}\left|\text{C}_{1,2,3}\right\rangle\right)=l_{ABCD\bar{D}}\left(M_{D\bar{D}}\left|\text{C}_{1,2,3}\right\rangle\right),
\end{align}
where $U_{local}=U_{A}\otimes U_{B}\otimes U_{C}\otimes U_{D}$ and $M_{D\bar{D}}$ denote a local unitary gate and a mode decomposition to the fourth qubit, and the equality holds under the sufficient condition that $f_{01}=0$ or $U_{D}=\text{diag}\left(e^{i\alpha},e^{i\beta}\right)$ as a phase gate with $\alpha$ and $\beta$ real.} The degeneracy structures identified by the L-entropy and the entropic fill, however, are markedly different. The L-entropy assigns identical values to the set of states $\text{C}_{1,2,3}$-YC, as well as to the pairs $\text{D}_{4}$-M and HD-L, with the $\text{C}_{1,2,3}$-YC states attaining the maximal value. The entropic fill exhibits substantially stronger degeneracy, assigning the same maximal multipartite entanglement to $\text{C}_{1,2,3}$-YC together with the five states GHZ-$\text{D}_{4}$-M-HD-L, for which the measure saturates its upper bound. Consequently, the states identified as maximally entangled by the L-entropy and the entropic fill are not identical, highlighting a clear distinction between the two measures. Interestingly, the Markov gap exhibits an even more severe limitation as it vanishes for the entangled states GHZ, YC, $\text{C}_{1,2,3}$, and $\text{BSSB}_4$. Its inability to distinguish these entangled states from separable ones demonstrates that the Markov gap does not provide a faithful measure of multipartite entanglement for the class of states considered here.

\begin{table}[http]
\begin{center}
\begin{tabular}{ |c|c|c|c| }
\hline
4-qubit state &  $h$ & $l$ &  $F_{4}$\\
\hline
GHZ & $0$ & $0.5$ & $1$\\
\hline
W & $0.5792$ & $0.2104$ & $0.8113$\\
\hline
$\text{C}_{1,2,3}$, YC & $0$ & $0.7937$ & $0.9759$\\
\hline
$\text{D}_{4}$, M & $0.2532$ & $0.7696$ & $1$\\
\hline
$\text{BSSB}_{4}$ & $0$ & $0.7880$ & $0.9972$\\
\hline
HD, L & $0.7925$ & $0.3962$ & $1$\\
\hline
\end{tabular}
\caption{List of measures for four-qubit states reproduced following \cite{Verstraete:2002gqj,Basak:2024uwc}. Definitions by \cref{markov,genlat,etetra} are adopted. $\text{C}_{1,2,3}$-YC, $\text{D}_{4}$-M, HD-L states have identical values of four-party entanglement measures, respectively. The Markov gaps for GHZ, $\text{C}_{1,2,3}$, YC, and $\text{BSSB}_{4}$ states vanish identically.}
\label{table}
\end{center}
\end{table}

In the following sections, we extend the analysis of these states to non-inertial frames by resolving qubit $D$ and investigate the resulting evolution of multipartite entanglement, with particular emphasis on the fate of the degeneracies among the different states. However, we will only utilize the L-entropy as the effective state will be a pentapartite state where other measures ($F_4$, $F_{ABC}$ and $V_{ABC}$) are not applicable.

\subsubsection{Scenario I}
\begin{figure}[http]
    \centering
    \begin{subfigure}{0.42\textwidth}
        \centering
        \includegraphics[width=\textwidth]{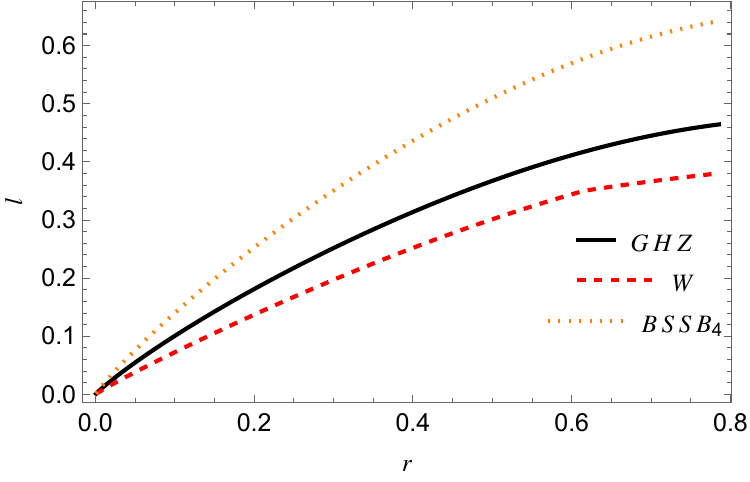}
        \caption{$l$ versus $r$ for GHZ, W, and $\text{BSSB}_{4}$ states.}
        \label{f9}
    \end{subfigure}\hspace{0.32cm}
    \begin{subfigure}{0.42\textwidth}
        \centering
        \includegraphics[width=\textwidth]{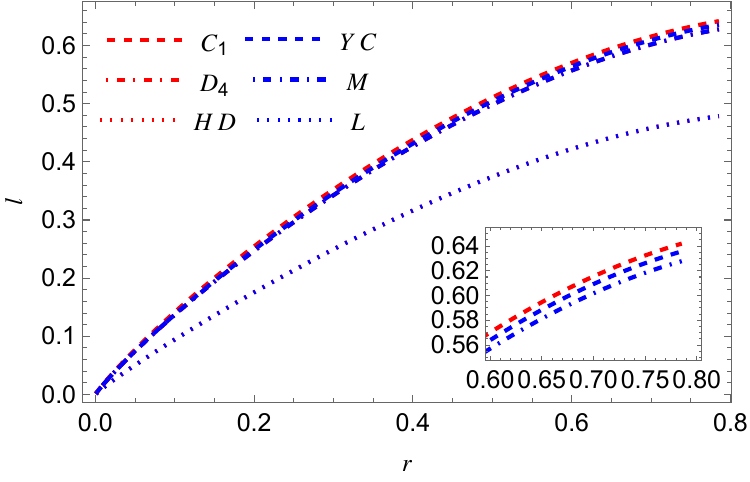}
        \caption{$l$ versus $r$ for $\text{C}_{1}$-YC, $\text{D}_{4}$-M, and HD-L states.}
        \label{f8}
    \end{subfigure}
    \caption{The comparison of L-entropy for evolved five-qubit states in the Rindler spacetime. In (b), for the $\text{C}_{1}$-YC states, the values of $l$ are close but distinct, while for the $\text{D}_{4}$-M and HD-L states, the corresponding values overlap each other, where the lines of the same type and distinct colors coincide. The plots for $\text{C}_{1,2,3}$ are the same since they are related by permutations with the party $D$ untouched, and thus this operation commutes with the mode decomposition to the party $D$, retaining the same values of four- and five-party L-entropies. For both (a) and (b), $l$ increases monotonically with $r$.}
\end{figure}

\begin{figure}[http]
    \centering
    \begin{subfigure}{0.42\textwidth}
        \centering
        \includegraphics[width=\textwidth]{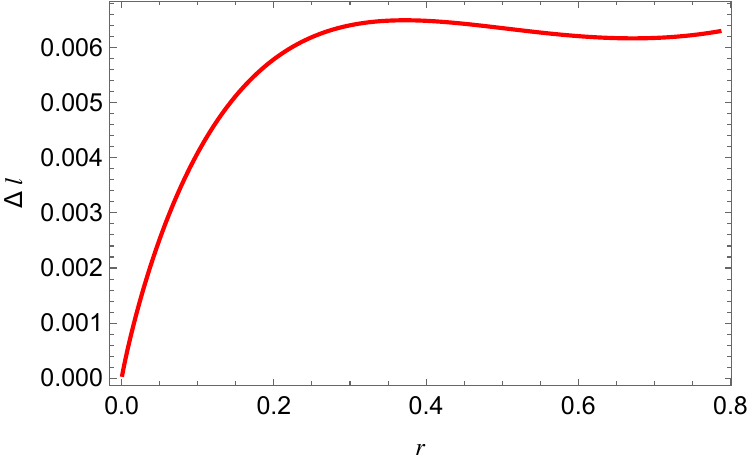}
        \caption{$\Delta l$ versus $r$.}
        \label{f7d}
    \end{subfigure}\hspace{0.32cm}
    \begin{subfigure}{0.42\textwidth}
        \centering
        \includegraphics[width=\textwidth]{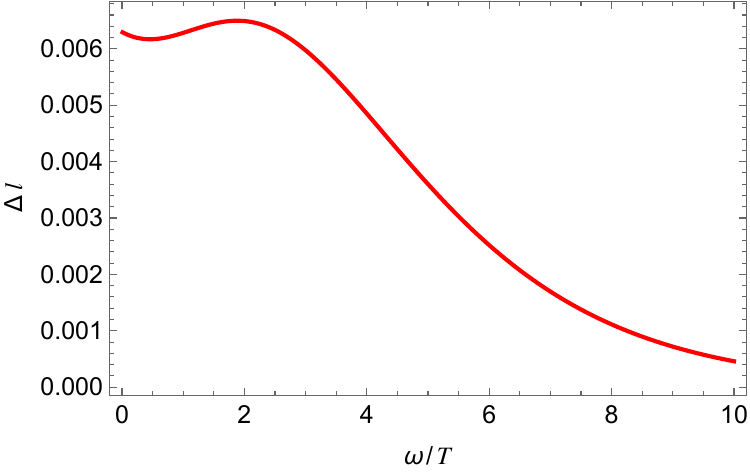}
        \caption{$\Delta l$ versus $\omega/T$.}
        \label{fff7d}
    \end{subfigure}
    \caption{The difference of L-entropy $\Delta l=l_{\text{C}_{1}}-l_{\text{YC}}$ for evolved $\text{C}_{1}$-YC states for Scenarios I and II. The differences are all positive, starting from $0$ as $r$ and $T$ increase and decaying to $0$ as $\omega$ increases. Here, the party $D$ in each state is evolved in the non-inertial frames. For all three pairs with identical L-entropy, we additionally check that the L-entropy values are the same for each pair when evolving $A$, $B$, $C$, and so the same differences occur. The degeneracy is thus lifted only for $\text{C}_{1}$-YC states.}
\end{figure}

In Scenario I, we consider the party $D$ to be uniformly accelerated. Under the transformation in \cref{con0}, each of the four-party states introduced in \cref{states} is mapped to an effective pentapartite state. In \cref{f8,f9}, we plot the corresponding pentapartite L-entropy as a function of the acceleration parameter $r$ for all the states listed in \cref{states}. For each of these effective pentapartite states, the L-entropy increases monotonically with $r$, starting from a vanishing value at $r=0$ and attaining its maximum in the infinite-acceleration limit, $r=\pi/4$. Interestingly, the degeneracy among the states is partially lifted in the non-inertial frame. In particular, the $\text{C}_{1,2,3}$-YC states, which are degenerate in the inertial setting, acquire different values of the L-entropy, whereas the degeneracies within the $\text{D}_{4}$-M and HD-L pairs remain intact. To illustrate this splitting more explicitly, in \cref{f7d} we plot the difference between the L-entropies of the $\text{C}_{1,2,3}$-YC states. The difference grows with acceleration, indicating that the lifting of the degeneracy becomes increasingly pronounced in the large-acceleration regime.

At $r=\pi/4$, the largest attainable pentapartite entanglement is exhibited by the evolved state $\text{BSSB}_{4}$. Conversely, the evolved W state attains the smallest maximal pentapartite entanglement, consistently reflecting its comparatively smaller initial quadripartite entanglement. Comparing \cref{table,table2}, the $\text{BSSB}_{4}$ state ranks below the $\text{C}_{1,2,3}$-YC states in four-party L-entropy but above them in five-party one. Similarly, the HD-L state rank below the GHZ state in four-party L-entropy but above it in five-party one. Importantly, the $\text{C}_{1,2,3}$-YC states share the same four-party measures, and the evolved $\text{C}_{1,2,3}$ states attain a larger maximal pentapartite entanglement than the evolved YC state, while the equalities within the pairs $\text{D}_{4}$-M and HD-L persist. The relativistic mode decomposition therefore leads to a finer ordering of these states at the pentapartite level.

\subsubsection{Scenario II}
\begin{figure}[http]
    \centering
    \begin{subfigure}{0.42\textwidth}
        \centering
        \includegraphics[width=\textwidth]{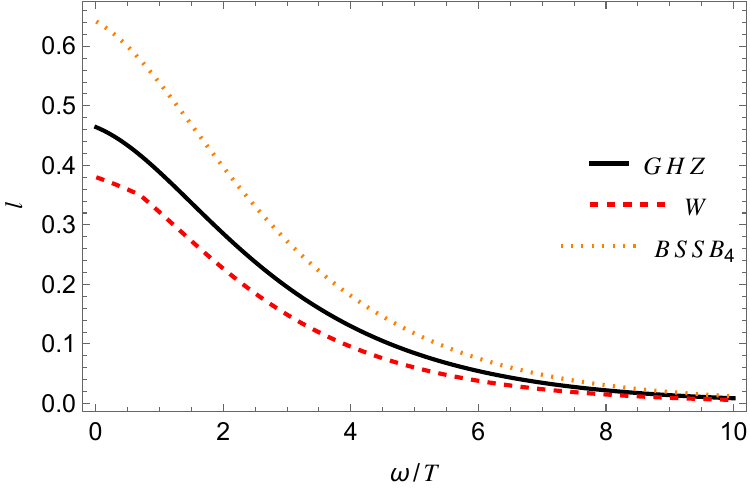}
        \caption{$l$ versus $\omega/T$ for GHZ, W, and $\text{BSSB}_{4}$ states.}
        \label{fff9}
    \end{subfigure}\hspace{0.32cm}
    \begin{subfigure}{0.42\textwidth}
        \centering
        \includegraphics[width=\textwidth]{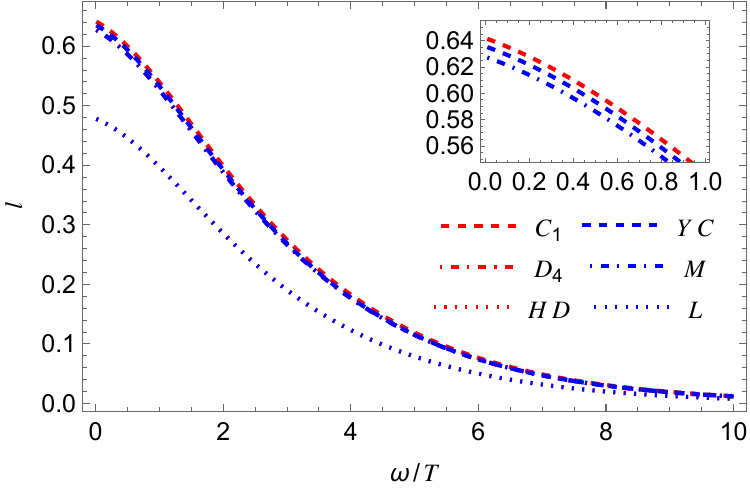}
        \caption{$l$ versus $\omega/T$ for $\text{C}_{1}$-YC, $\text{D}_{4}$-M, HD-L states.}
        \label{fff7}
    \end{subfigure}
    \caption{The L-entropy for evolved five-qubit states in the black hole spacetime. In (a), the L-entropies separate for finite $\omega/T$. In (b), for the $\text{C}_{1}$-YC states, the L-entropies are close to each other, while for the HD-L and $\text{D}_{4}$-M states, the corresponding values overlap.}
\end{figure}

In \cref{fff9,fff7}, we examine the L-entropy in the Schwarzschild black hole background for the states listed in \cref{states}. All these states exhibit the same qualitative dependence on $\omega/T$ as that discussed for the tripartite states in \cref{tripartite}. In particular, the pentapartite  entanglement of the corresponding effective states decreases with increasing $\omega/T$ and eventually vanishes. %As in Scenario I, the maximal pentapartite entanglement attained by these evolved states preserves the hierarchy of the initial states established by their quadripartite entanglement, as summarized in \cref{table2}. This behavior is directly related to the results of Scenario I, since the limit $\omega/T\to 0$ corresponds to $r\to\pi/4$.
Furthermore, the degeneracy between the $\text{C}_{1,2,3}$-YC states is lifted with decreasing $\omega/T$, as shown in \cref{fff7d}. In contrast, the degeneracies within the $\text{D}_{4}$-M and HD-L pairs remain unchanged.

We emphasize that, throughout the present \cref{quadri}, our analysis is restricted to the L-entropy, since none of the other multipartite entanglement measures considered in this work are applicable to the effective pentapartite states. Nevertheless, the qualitative behavior of the L-entropy found here is consistent with the corresponding observations in \cref{biparite,tripartite}. This consistency across bipartite, tripartite, and higher-party settings suggests that these features may represent generic properties of multipartite entanglement in systems involving qubits. They may therefore serve as useful benchmarks for assessing future constructions of multipartite entanglement measures applicable to generic quantum states.

\begin{table}[h]
\begin{center}
\begin{tabular}{ |c|c| }
\hline
evolved $5$-qubit state & max $l$\\
\hline
GHZ & $0.4645$\\
\hline
W & $0.3804$\\
\hline
YC & $0.6357$\\
\hline
$\text{C}_{1,2,3}$ & $0.6420$\\
\hline
$\text{D}_{4}$, M & $0.6278$\\
\hline
$\text{BSSB}_{4}$ & $0.6422$\\
\hline
HD, L & $0.4785$\\
\hline
\end{tabular}
\caption{List of maximal L-entropy values for evolved five-qubit states to the party $D$.}
\label{table2}
\end{center}
\end{table}

\section{Success probabilities of three-qubit teleportation}\label{section4}
To provide an operational interpretation of the entanglement measures considered above, we analyze their role in three-qubit quantum teleportation, following the protocols of \cite{PhysRevA.58.4394,SHI2002161,Joo_2003,Cunha:2019jex}. We consider three parties, $A$, $B$, and $C$, each possessing a single qubit. An unknown quantum state is initially supplied to $A$, who, assisted by $B$, aims to teleport it to $C$. Here, $A$, $B$, and $C$ are not subject to any non-inertial frames, unlike in the previous scenarios. They are introduced to be another set of parties involved in teleportation who are accessible to each other by classical communications. Using the evolved Bell states in \cref{RindlerBell,blackholebell} as the entangled resource, we derive the corresponding teleportation success probabilities for the relativistic scenarios. Depending on the measurement outcomes obtained by $A$ and $B$ and the associated classical communication, party $C$ can recover the unknown state with a certain probability of success. The unknown state is given as
\begin{align}
\label{originalstate}
\left|\phi\right\rangle=\eta\left|0\right\rangle+\theta\left|1\right\rangle,
\end{align}
where $\left|\eta\right|^{2}+\left|\theta\right|^{2}=1$. The evolved Bell state is written generically as
\begin{align}\label{Bstate}
\left|Bell\right\rangle=\alpha f_{00}\left|000\right\rangle+\alpha f_{01}\left|011\right\rangle+\beta\left|110\right\rangle,
\end{align}
where $\beta=\sqrt{1-\alpha^{2}}$, $f_{00}$ and $f_{01}$ are non-negative functions of non-inertial parameters for each scenario, satisfying $\left|f_{00}\right|^{2}+\left|f_{01}\right|^{2}=1$. The combined state involving the state to be teleported and the evolved Bell state is written as
\begin{align}
\label{combiningstate}
\left|\chi\right\rangle&=\left|\phi\right\rangle\otimes\left|Bell\right\rangle=\eta\alpha f_{00}\left|0000\right\rangle+\eta\alpha f_{01}\left|0011\right\rangle+\eta\beta\left|0110\right\rangle+\theta\alpha f_{00}\left|1000\right\rangle+\theta\alpha f_{01}\left|1011\right\rangle+\theta\beta\left|1110\right\rangle.
\end{align}
Here $A$ shares the first two qubits where the first qubit represents the unknown state and the second qubit is the original qubit $A$ possessed. Subsequently, $A$ performs the measurement in the Bell basis as
\begin{align}
\left|\Psi_{\pm}\right\rangle=\frac{1}{\sqrt{2}}\left(\left|11\right\rangle\pm\left|00\right\rangle\right), \quad \left|\Phi_{\pm}\right\rangle=\frac{1}{\sqrt{2}}\left(\left|10\right\rangle\pm\left|01\right\rangle\right).
\end{align}
$B$ then performs the measurement on the basis of the Pauli operator 
\begin{align}
\left|0_{\vartheta\varphi}\right\rangle=\cos{\frac{\vartheta}{2}}\left|0\right\rangle+e^{i\varphi}\sin{\frac{\vartheta}{2}}\left|1\right\rangle, \quad \left|1_{\vartheta\varphi}\right\rangle=-e^{-i\varphi}\sin{\frac{\vartheta}{2}}\left|0\right\rangle+\cos{\frac{\vartheta}{2}}\left|1\right\rangle,
\end{align}
along the direction in spherical coordinates $\hat{n}=\left(\sin{\vartheta}\cos{\varphi},\sin{\vartheta}\sin{\varphi},\cos{\vartheta}\right)$. Here, $\vartheta\in\left[0,\pi\right]$ and $\varphi\in\left[0,2\pi\right)$ are angular parameters which will be tuned to enable teleportation. $C$ then recovers the unknown state by unitary operations in basis $\left|0\right\rangle$ and $\left|1\right\rangle$. Therefore, the combined measurement basis is
\begin{align}
\label{basis}
\left|m_{ij}\right\rangle=
\begin{pmatrix}
\left|\Psi_{+}\right\rangle\left|0_{\vartheta\varphi}0\right\rangle & \left|\Psi_{+}\right\rangle\left|0_{\vartheta\varphi}1\right\rangle & \left|\Psi_{+}\right\rangle\left|1_{\vartheta\varphi}0\right\rangle & \left|\Psi_{+}\right\rangle\left|1_{\vartheta\varphi}1\right\rangle\\
\left|\Psi_{-}\right\rangle\left|0_{\vartheta\varphi}0\right\rangle & \left|\Psi_{-}\right\rangle\left|0_{\vartheta\varphi}1\right\rangle & \left|\Psi_{-}\right\rangle\left|1_{\vartheta\varphi}0\right\rangle & \left|\Psi_{-}\right\rangle\left|1_{\vartheta\varphi}1\right\rangle\\
\left|\Phi_{+}\right\rangle\left|0_{\vartheta\varphi}0\right\rangle & \left|\Phi_{+}\right\rangle\left|0_{\vartheta\varphi}1\right\rangle & \left|\Phi_{+}\right\rangle\left|1_{\vartheta\varphi}0\right\rangle & \left|\Phi_{+}\right\rangle\left|1_{\vartheta\varphi}1\right\rangle\\
\left|\Phi_{-}\right\rangle\left|0_{\vartheta\varphi}0\right\rangle & \left|\Phi_{-}\right\rangle\left|0_{\vartheta\varphi}1\right\rangle & \left|\Phi_{-}\right\rangle\left|1_{\vartheta\varphi}0\right\rangle & \left|\Phi_{-}\right\rangle\left|1_{\vartheta\varphi}1\right\rangle
\end{pmatrix}, \quad i,j=1,2,3,4.
\end{align}
To get $C$'s state with the announcement of $A$ and $B$'s outcomes before his unitary operation, the overlaps of the combined state \cref{combiningstate} and the basis \cref{basis} can be written as
\begin{align}
c_{ij}&=\left\langle m_{ij}|\chi\right\rangle\nonumber\\
&=\frac{1}{\sqrt{2}}
\begin{pmatrix}
+f_{00}\alpha\eta\cos{\frac{\vartheta}{2}}+e^{-i\varphi}\beta\theta\sin{\frac{\vartheta}{2}} & \hspace{5pt}
+f_{01}e^{-i\varphi}\alpha\eta\sin{\frac{\vartheta}{2}} & \hspace{5pt}
+\beta\theta\cos{\frac{\vartheta}{2}}-f_{00}e^{i\varphi}\alpha\eta\sin{\frac{\vartheta}{2}} & \hspace{5pt}
+f_{01}\alpha\eta\cos{\frac{\vartheta}{2}}\\
-f_{00}\alpha\eta\cos{\frac{\vartheta}{2}}+e^{-i\varphi}\beta\theta\sin{\frac{\vartheta}{2}} & \hspace{5pt}
-f_{01}e^{-i\varphi}\alpha\eta\sin{\frac{\vartheta}{2}} & \hspace{5pt}
+\beta\theta\cos{\frac{\vartheta}{2}}+f_{00}e^{i\varphi}\alpha\eta\sin{\frac{\vartheta}{2}} & \hspace{5pt}
-f_{01}\alpha\eta\cos{\frac{\vartheta}{2}}\\
+f_{00}\alpha\theta\cos{\frac{\vartheta}{2}}+e^{-i\varphi}\beta\eta\sin{\frac{\vartheta}{2}} & \hspace{5pt}
+f_{01}e^{-i\varphi}\alpha\theta\sin{\frac{\vartheta}{2}} & \hspace{5pt}
+\beta\eta\cos{\frac{\vartheta}{2}}-f_{00}e^{i\varphi}\alpha\theta\sin{\frac{\vartheta}{2}} & \hspace{5pt}
+f_{01}\alpha\theta\cos{\frac{\vartheta}{2}}\\
+f_{00}\alpha\theta\cos{\frac{\vartheta}{2}}-e^{-i\varphi}\beta\eta\sin{\frac{\vartheta}{2}} & \hspace{5pt}
+f_{01}e^{-i\varphi}\alpha\theta\sin{\frac{\vartheta}{2}} & \hspace{5pt}
-\beta\eta\cos{\frac{\vartheta}{2}}-f_{00}e^{i\varphi}\alpha\theta\sin{\frac{\vartheta}{2}} & \hspace{5pt}
+f_{01}\alpha\theta\cos{\frac{\vartheta}{2}}
\end{pmatrix},
\end{align}
where $c_{ij}$ satisfy
\begin{align}
\sum_{ij} \left|c_{ij}\right|^{2}=1, \quad \left|\chi\right\rangle=\sum_{ij} c_{ij}\left|m_{ij}\right\rangle.
\end{align}

Here we discuss two possibilities corresponding to different outcomes $A$ and $B$ get. Considering $A$ and $B$'s outcomes $\left|\Psi_{+}\right\rangle$ and $\left|0_{\vartheta\varphi}\right\rangle$ respectively, $C$'s state can be written as
\begin{align}
\left|C\right\rangle\propto \left\langle0_{\vartheta\varphi}\right|\left\langle\Psi_{+}\right|\chi\rangle=c_{11}\left|0\right\rangle+c_{12}\left|1\right\rangle=\frac{1}{\sqrt{2}}\left(f_{00}\alpha\eta\cos{\frac{\vartheta}{2}}+e^{-i\varphi}\beta\theta\sin{\frac{\vartheta}{2}}\right)\left|0\right\rangle+\frac{1}{\sqrt{2}}\left(f_{01}e^{-i\varphi}\alpha\eta\sin{\frac{\vartheta}{2}}\right)\left|1\right\rangle.
\end{align}
As $C$ wants to recover the original state \cref{originalstate} by a unitary operation independent of $\eta$ and $\theta$, the necessary conditions to be imposed are
\begin{align}
\label{imposition}
\cos{\frac{\vartheta}{2}}=0, \quad \beta&=f_{01}\alpha \quad \rightarrow \quad \vartheta=\pi, \quad \alpha=\frac{1}{\sqrt{1+f_{01}^{2}}},
\end{align}
which lead to
\begin{align}
\left|C\right\rangle\propto\frac{f_{01}\alpha}{\sqrt{2}}e^{-i\varphi}\left(\theta\left|0\right\rangle+\eta\left|1\right\rangle\right).
\end{align}
The unknown state \cref{originalstate} can be recovered by acting on $\left|C\right\rangle$ with the unitary operation
\begin{align}
\sigma_{x}=\left|0\right\rangle\left\langle1\right|+\left|1\right\rangle\left\langle0\right|=
\begin{pmatrix}
    0 & 1\\
    1 & 0
\end{pmatrix},
\end{align}
up to a normalization and an irrelevant global phase, where $\varphi$ can be any angle throughout. Similarly, teleportation also succeeds for other cases, simply by looking at $c_{ij}$ after imposing \cref{imposition},
\begin{align}
c_{ij}=\frac{1}{\sqrt{2\left(1+f_{01}^{2}\right)}}
\begin{pmatrix}
+f_{01}e^{-i\varphi}\theta & \hspace{5pt}
+f_{01}e^{-i\varphi}\eta & \hspace{5pt}
-f_{00}e^{i\varphi}\eta & \hspace{5pt}
0\\
+f_{01}e^{-i\varphi}\theta & \hspace{5pt}
-f_{01}e^{-i\varphi}\eta & \hspace{5pt}
+f_{00}e^{i\varphi}\eta & \hspace{5pt}
0\\
+f_{01}e^{-i\varphi}\eta & \hspace{5pt}
+f_{01}e^{-i\varphi}\theta & \hspace{5pt}
-f_{00}e^{i\varphi}\theta & \hspace{5pt}
0\\
-f_{01}e^{-i\varphi}\eta & \hspace{5pt}
+f_{01}e^{-i\varphi}\theta & \hspace{5pt}
-f_{00}e^{i\varphi}\theta & \hspace{5pt}
0
\end{pmatrix}.
\end{align}
In this case, teleportation succeeds only when $B$'s outcome is $\left|0_{\vartheta\varphi}\right\rangle$ since, for $\left|1_{\vartheta\varphi}\right\rangle$, it fails to recover the state \cref{originalstate} by unitary transformation since $\eta$ and $\theta$ are unknown to $C$. For possible cases, $C$ can be assigned to perform the following unitary operations on his qubit to recover the state \cref{originalstate} according to the outcomes of $A$ and $B$:
\begin{align}
\left|\Psi_{+}\right\rangle\left|0_{\pi\varphi}\right\rangle \rightarrow \sigma_{x}, \quad \left|\Psi_{-}\right\rangle\left|0_{\pi\varphi}\right\rangle \rightarrow \sigma_{x}\sigma_{z}, \quad \left|\Phi_{+}\right\rangle\left|0_{\pi\varphi}\right\rangle \rightarrow I, \quad \left|\Phi_{-}\right\rangle\left|0_{\pi\varphi}\right\rangle \rightarrow \sigma_{z}.
\end{align}
Therefore, the success probability of teleportation is the sum of the probabilities for $A$'s each outcome, $B$'s outcome is $\left|0_{\pi\varphi}\right\rangle$, which is
\begin{align}
\label{successpi}
P_{\vartheta=\pi}=\sum_{i=1}^{4} \sum_{j=1}^{2} \left|c_{ij}\right|^{2}=\frac{2f_{01}^{2}}{1+f_{01}^{2}}.
\end{align}
Considering the second possibility, we impose the following conditions
\begin{align}
\label{imposition2}
\sin{\frac{\vartheta}{2}}=0, \quad \beta=f_{01}\alpha \quad \rightarrow \quad \vartheta=0, \quad \alpha=\frac{1}{\sqrt{1+f_{01}^{2}}},
\end{align}
which leads to
\begin{align}
c_{ij}=\frac{1}{\sqrt{2\left(1+f_{01}^{2}\right)}}
\begin{pmatrix}
+f_{00}\eta & \hspace{5pt}
0 & \hspace{5pt}
+f_{01}\theta & \hspace{5pt}
+f_{01}\eta\\
-f_{00}\eta & \hspace{5pt}
0 & \hspace{5pt}
+f_{01}\theta & \hspace{5pt}
-f_{01}\eta\\
+f_{00}\theta & \hspace{5pt}
0 & \hspace{5pt}
+f_{01}\eta & \hspace{5pt}
+f_{01}\theta\\
+f_{00}\theta & \hspace{5pt}
0 & \hspace{5pt}
-f_{01}\eta & \hspace{5pt}
+f_{01}\theta
\end{pmatrix},
\end{align}
where $C$ can perform the unitary operations based on $A$ and $B$'s outcomes:
\begin{align}
\left|\Psi_{+}\right\rangle\left|1_{0\varphi}\right\rangle \rightarrow \sigma_{x}, \quad \left|\Psi_{-}\right\rangle\left|1_{0\varphi}\right\rangle \rightarrow \sigma_{x}\sigma_{z}, \quad \left|\Phi_{+}\right\rangle\left|1_{0\varphi}\right\rangle \rightarrow I, \quad \left|\Phi_{-}\right\rangle\left|1_{0\varphi}\right\rangle \rightarrow \sigma_{z}.
\end{align}
The success probability is the sum of the probabilities for $A$'s each outcome where $B$'s outcome is $\left|1_{0\varphi}\right\rangle$. The expression of the success probability is the same as \cref{successpi}:
\begin{align}
P_{\vartheta=0}=\sum_{i=1}^{4} \sum_{j=3}^{4} \left|c_{ij}\right|^{2}=\frac{2f_{01}^{2}}{1+f_{01}^{2}}.
\end{align}
Considering $B$ measures his qubit along the direction and prepares a sharing state that satisfies \cref{imposition} or \cref{imposition2}, the success probability is given by
\begin{align}\label{sucprob}
P=\frac{2f_{01}^{2}}{1+f_{01}^{2}}=2-2\alpha^{2}.
\end{align}
Subsequently, we will explore \cref{sucprob} in both Scenarios I and II. First, we consider Scenario I where the coefficient of \cref{Bstate} is written in terms of the non-inertial parameter as 
\begin{align}
f_{01}=\sin{r}, \quad 0\le r\le\frac{\pi}{4},
\end{align}
which is utilized to obtain
\begin{align}
\label{successI}
\alpha=\frac{1}{\sqrt{1+\sin^{2}{r}}}, \quad P_{I}=\frac{2\sin^{2}{r}}{1+\sin^{2}{r}}.
\end{align}
The Bell-state parameter $\alpha$ and the acceleration parameter $r$ are not independent in this construction. The success probability reaches its maximal value, $P_{I}=2/3$ for $r=\pi/4$ and $\alpha=\sqrt{2/3}$. At precisely these parameter values, the state coincides, up to a local single-qubit flip, with the W state. The appearance of the W state at the point of maximal success probability is therefore directly reflected in the entanglement structure. Indeed, as can be seen from \cref{finite,table0}, all the multipartite entanglement measures considered for the state in \cref{RindlerBell} attain their respective maxima at $r=\pi/4$ and $\alpha=\sqrt{2/3}$, with values identical to those of the W state. Since the two states at this point are related by a local unitary transformation, their multipartite entanglement is necessarily identical. Moreover, over the full range of allowed parameters, none of these measures exceeds the corresponding value for the W state. It is also instructive to compare this result with the GHZ case, for which the success probability can reach unity, $P_{\text{GHZ}}=1$ \cite{Joo_2003}. By contrast, at $r=0$ and $\alpha=1$, the success probability associated with \cref{RindlerBell} vanishes, $P_{I}=0$.

Considering the Bell state in Scenario II, the Bell state coefficient and the success probability are obtained as
\begin{align}
\label{successII}
\alpha=\sqrt{1-\frac{1}{2+e^{\omega/T}}}, \quad P_{II}=\frac{2}{2+e^{\omega/T}}.
\end{align}
The Bell-state parameter $\alpha$ is related to the ratio $\omega/T$ that ensures a successful teleportation. The maximum success probability $P_{II}=2/3$ occurs for $\omega/T\to 0$ and $\alpha=\sqrt{2/3}$. Similar to Scenario I, the maximum probability corresponds to the W state, whereas $P_{II}=0$ occurs for $\omega/T\to\infty$ and $\alpha=1$.

\begin{figure}[http]
    \centering
    \begin{subfigure}{0.32\textwidth}
        \centering
        \includegraphics[width=\textwidth]{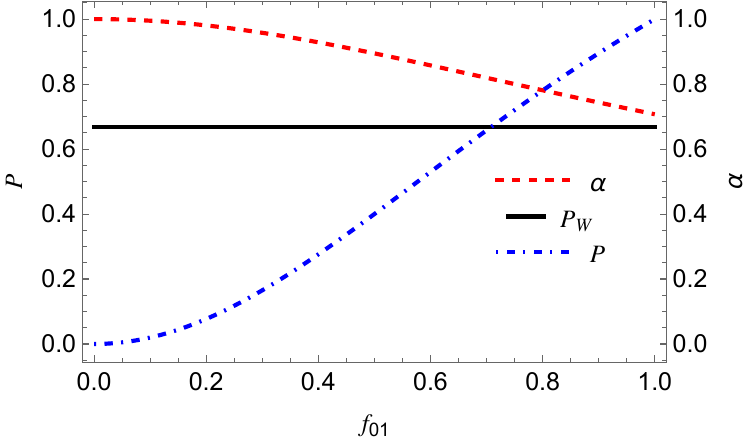}
        \caption{$P$ and $\alpha$ versus $f_{01}$.}
        \label{f395}
    \end{subfigure}
    \begin{subfigure}{0.32\textwidth}
        \centering
        \includegraphics[width=\textwidth]{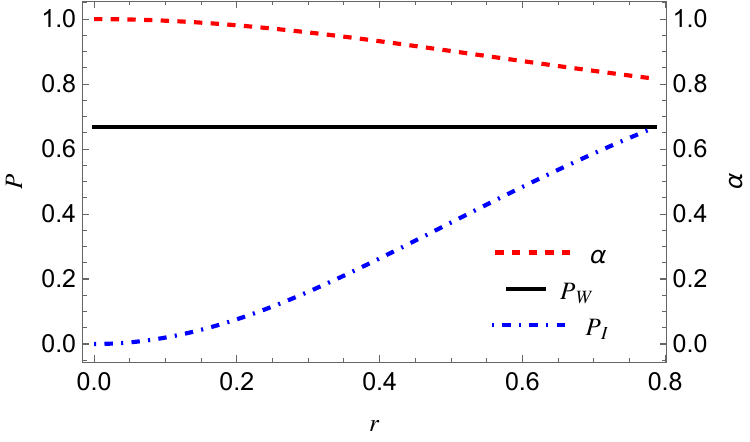}
        \caption{$P_{I}$ and $\alpha$ versus $r$.}
        \label{f38}
    \end{subfigure}
    \begin{subfigure}{0.32\textwidth}
        \centering
        \includegraphics[width=\textwidth]{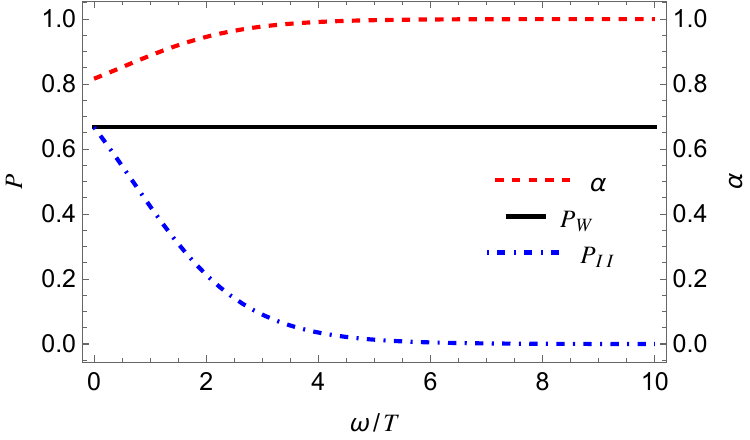}
        \caption{$P_{II}$ and $\alpha$ versus $\omega/T$.}
        \label{f39}
    \end{subfigure}
    \caption{Success probability for three-qubit teleportation and the corresponding Bell-state parameter as functions of the non-inertial parameters in Scenarios I and II. (a) For the evolved Bell state with respect to $f_{01}$, the success probability $P$ increases monotonically from $f_{01}=0$ to $1$ where $\alpha$ decreases from $1$ to $\sqrt{1/2}$. (b) For the evolved Bell state in Rindler spacetime, the success probability $P_{I}$ increases monotonically with the acceleration parameter $r$, from $P_{I}=0$ at $r=0$ to its maximal value $P_{I}=2/3=P_{W}$ at $r=\pi/4$. Over the same range, $\alpha$ decreases from $1$ to $\sqrt{2/3}$. (c) For the evolved Bell state in the Schwarzschild black hole background, $P_{II}$ decreases with increasing $\omega/T$, starting from the maximal value $P_{II}=2/3=P_{W}$ in the limit $\omega/T\to0$ and approaching $0$. Correspondingly, $\alpha$ increases from $\sqrt{2/3}$ to $1$ as $\omega/T$ increases.}
    \label{success}
    \end{figure}

In \cref{success}, we plot $\alpha$ and success probabilities following \cref{sucprob,successI,successII} with increasing $f_{01}$, $r$ and $\omega/T$. Note that when $f_{01}=1$, beyond the physical range $0\le f_{01}\le1/\sqrt{2}$, the state becomes biseparable and thus the tripartite entanglement vanishes. The reason why $P$ does not is that it is the measure of teleportation success, and it can attain a nonzero value as the state becomes biseparable but entangled for the remaining degrees of freedom, in which case $B$'s outcome is trivial in determining $C$'s operation. In this sense, we treat the success probability as a conditional probe. For Scenarios I and II, the success probabilities increase with decreasing $\alpha$, where at $\alpha=\sqrt{2/3}$, they reach a maximum $P_{max}=2/3$. The relations between $\alpha$, $r$, and $\omega/T$ are determined, restricting the domain allowed for $\alpha\in\left[\sqrt{2/3},1\right]$.

\section{Discussion}\label{section5}

In this work, we have investigated how relativistic mode decomposition modifies multipartite entanglement among fermionic field modes in three settings: uniformly accelerated observers, a Schwarzschild black hole background, and an expanding universe. Our analysis combines the parameter dependence of multipartite entanglement, a comparison of correlation measures, and a probabilistic teleportation protocol. In the configurations where a single subsystem is resolved into two sectors, the initial $n$-partite state admits an enlarged $(n+1)$-party description. Retaining both sectors allows us to characterize the redistribution of correlations within this enlarged system, complementing the entanglement degradation observed when inaccessible degrees of freedom are traced out.

The three backgrounds produce distinct, identifiable entanglement profiles. In the Rindler setting, L-entropy increases monotonically with the acceleration parameter and attains its largest value over the investigated range at $r=\pi/4$. In the Schwarzschild background, it increases with the Hawking temperature towards a limiting value, whereas increasing the mode frequency suppresses it. These complementary dependences reflect the role of the ratio $\omega/T$ in the fermionic transformation: increasing the temperature or decreasing the frequency drives the state towards the regime of stronger mode decomposition. In the expanding Robertson-Walker universe, the dependence on field mass and mode momentum is non-monotonic, with a localized maximum in the mass-momentum parameter space. The cosmological setting therefore differs from the monotonic acceleration dependence: the strongest multipartite correlations occur within a restricted parameter region rather than at a limiting value of a single deformation parameter.

The comparison of measures reveals both common trends and differences in their sensitivity. Where concurrence fill and entropic fill are applicable, their qualitative responses broadly agree with those of L-entropy, although the magnitudes and detailed parameter dependence need not coincide. The agreement identifies features of the transformed states that are captured by several measures, while the differences show that a quantitative characterization depends on the quantity employed. The Markov gap exhibits a more substantial limitation for GHZ-type states, whose genuine multipartite entanglement is not faithfully reflected by its response. Consequently, its behavior cannot be used alone to determine the presence or strength of genuine multipartite entanglement in the configurations studied. L-entropy, by contrast, remains applicable across the three backgrounds and the higher-party states considered, providing a common quantity for these comparisons.

The transformation from four to five parties also produces a selective lifting of degeneracies in the L-entropy for states represented differently relative to the accelerating mode. Among the pairs that are equivalent under local unitaries and permutations, the initially degenerate $\text{C}_{1, 2, 3}$ and YC states acquire different values after relativistic mode decomposition, whereas the $\text{D}_{4}$-M and HD-L pairs remain degenerate in the configurations examined. These two outcomes are equally relevant to the interpretation. The resolved pair demonstrates that identical initial L-entropy does not imply identical entanglement responses to the transformation. The unresolved pairs show that this additional sensitivity does not provide a complete discrimination of the initial states. Relativistic mode decomposition thus supplies a state-dependent probe of multipartite correlations whose resolving power depends on both the transformation and the entanglement measure.

These findings concern entanglement with respect to the resolved mode partition. Splitting one subsystem into two sectors changes the set of parties, so an increase in the resulting multipartite measure should not be identified with an increase across the original bipartitions. In particular, the development of correlations involving an inaccessible sector is compatible with entanglement degradation in the accessible reduced state. This distinction explains how the two behaviors can coexist and specifies the sense in which relativistic mode decomposition generates multipartite entanglement. The higher-party applicability of L-entropy is useful here because it allows the enlarged correlation structure to be followed after the transformation.

The teleportation analysis provides a complementary assessment of the transformed resources. Using the three-qubit construction employed in the comparison of W and GHZ states \cite{Joo_2003}, we find that successful teleportation with the evolved Bell-state configurations requires a relation between the initial-state parameters and the relativistic deformation parameters. Within this protocol, the success probability increases with the acceleration parameter in the Rindler setting and decreases with $\omega/T$ in the Schwarzschild setting. Under the corresponding success conditions, it is bounded by the W state benchmark used in our comparison. The relativistic parameters therefore affect both the conditions under which the protocol succeeds and its probability of success. These conclusions are specific to the protocol and its assumptions concerning subsystem access and measurement outcomes.

Several extensions would clarify the scope of these results. Allowing multiple subsystems to undergo independent relativistic transformations would make it possible to determine how their contributions combine and whether the monotonicity and degeneracy patterns found here persist. Comparing states at different values of the deformation parameters through a multipartite construction inspired by pseudo-entropy \cite{Nakata:2020luh} could provide information beyond the entanglement assigned to each state separately, subject to establishing the properties and interpretation of such a construction. Extensions to bosonic modes \cite{Mondal:2026pnm} and higher-spin fields would further test which features survive changes in statistics and local mode structure.

Taken together, our results establish a comparative account of multipartite entanglement under relativistic mode decomposition. The distinct parameter-dependent profiles, the agreements and limitations of the measures, the selective resolution of initially degenerate states, and the constraints on probabilistic teleportation characterize complementary aspects of the same transformed systems. They show that a complete interpretation requires both the multipartite structure of the enlarged state and the operational restrictions imposed on the observers.

\section*{Acknowledgment}
The authors thank Hugo A. Camargo, Sayid Mondal, Mitsuhiro Nishida, and Kuntal Pal for valuable discussions and comments on the draft.
GPT-6 Astra (OpenAI) and Claude Fable 5.2 (Anthropic) were used to check the calculations and improve the readability of the manuscript, and it was reviewed and verified by the authors who take full responsibility.
B. A. was supported by Basic Science Research Program through the National Research Foundation of Korea (NRF) funded by the Korea government (MSIT) (RS-2026-25488427).
The research work of JKB is supported by the Brain Pool program funded by the Ministry of Science and ICT through the National Research Foundation of Korea (RS-2024-00445164).
Y. P. was supported by Creation of the Quantum Information Science R\&D Ecosystem (Grant No. RS-2023-NR068116) through the National Research Foundation of Korea (NRF) funded by the Korean government (Ministry of Science and ICT).
This work was supported by the National Research Foundation of Korea(NRF) grant funded by the Korea government(MSIT)(RS-2026-25477372, RS-2025-02311201, RS-2025-02307394, RS-2024-00445164), and by the Creation of the Quantum Information Science R\&D Ecosystem (Grant No. 2022M3H3A106307411, RS-2023-NR068116). This work was also supported by GIST research fund (Future leading Specialized Research Project, 2026 and the ANCHOR program through the Gwangju ANCHOR Center, funded by the Ministry of Education(MOE) and the Jeonnam-Gwangju Special Metropolitan City, Republic of Korea.(2026-ANCHOR-05-001).
J.Y. was supported by the National Research Foundation of Korea (NRF) grant funded by the Korean government (MSIT) (RS-2022-NR069038, RS-2025-25466315). J.Y. was supported by Brain Pool program funded by the Ministry of Science and ICT through the National Research Foundation of Korea (RS-2025-25457100). This work was partly supported by the Institute of Information \& Communications Technology Planning \& Evaluation(IITP)-ITRC(Information Technology Research Center) grant funded by the Korea government(MSIT)(IITP-2026-RS-2026-25519864) and the National Research Foundation of Korea (NRF) grant funded by the Korea government (MSIT)~(RS-2025-25466315).

\appendix

\section{A derivation of the two-mode squeezed state}\label{appendix}
Here, we present a short derivation of the two-mode squeezed state \cite{Alsing:2006cj} that has been used in \cref{con0}. Consider that the two states in general satisfy the decompositions
\begin{align}
\left|0\right\rangle&=A\left|0\right\rangle_{B}\left|0\right\rangle_{\bar{B}}+B\left|0\right\rangle_{B}\left|1\right\rangle_{\bar{B}}+C\left|1\right\rangle_{B}\left|0\right\rangle_{\bar{B}}+D\left|1\right\rangle_{B}\left|1\right\rangle_{\bar{B}},\nonumber\\
\left|1\right\rangle&=E\left|0\right\rangle_{B}\left|0\right\rangle_{\bar{B}}+F\left|0\right\rangle_{B}\left|1\right\rangle_{\bar{B}}+G\left|1\right\rangle_{B}\left|0\right\rangle_{\bar{B}}+H\left|1\right\rangle_{B}\left|1\right\rangle_{\bar{B}},
\end{align}
where from $\{a,a^{\dagger}\}=1$ with others vanishing, the allowed excitations and annihilations are restricted within a two-level system,
\begin{align}
\label{con5}
a\left|0\right\rangle=0, \quad a^{\dagger}\left|1\right\rangle=0, \quad a^{\dagger}\left|0\right\rangle=\left|1\right\rangle, \quad a\left|1\right\rangle=\left|0\right\rangle,
\end{align}
and so for $a^{R}$ and $a^{L}$. The normalization conditions are \begin{align}
\label{con6}
1=\left\langle0|0\right\rangle=\left\langle1|1\right\rangle=\left\langle0|0\right\rangle_{B}=\left\langle1|1\right\rangle_{B}=\left\langle0|0\right\rangle_{\bar{B}}=\left\langle1|1\right\rangle_{\bar{B}}.
\end{align}
We first impose
\begin{align}
0&=a\left|0\right\rangle=\left(\left(\cos{r}\right)a^{R}-\left(\sin{r}\right)a^{L\dagger}\right)\left(A\left|0\right\rangle_{B}\left|0\right\rangle_{\bar{B}}+B\left|0\right\rangle_{B}\left|1\right\rangle_{\bar{B}}+C\left|1\right\rangle_{B}\left|0\right\rangle_{\bar{B}}+D\left|1\right\rangle_{B}\left|1\right\rangle_{\bar{B}}\right)\nonumber\\
&=\left(\cos{r}\right)C\left|0\right\rangle_{B}\left|0\right\rangle_{\bar{B}}+\left(\left(\cos{r}\right)D-\left(\sin{r}\right)A\right)\left|0\right\rangle_{B}\left|1\right\rangle_{\bar{B}}+\left(\sin{r}\right)C\left|1\right\rangle_{B}\left|1\right\rangle_{\bar{B}}.
\end{align}
Therefore, since the bases are orthonormal, letting each coefficient be $0$,
\begin{align}
C=0, \quad D=\left(\tan{r}\right)A,
\end{align}
which leads to
\begin{align}
\left|0\right\rangle=A\left|0\right\rangle_{B}\left|0\right\rangle_{\bar{B}}+B\left|0\right\rangle_{B}\left|1\right\rangle_{\bar{B}}+\left(\tan{r}\right)A\left|1\right\rangle_{B}\left|1\right\rangle_{\bar{B}}.
\end{align}
We then impose
\begin{align}
0&=a^{\dagger}\left|1\right\rangle=\left(\left(\cos{r}\right)a^{R\dagger}-\left(\sin{r}\right)a^{L}\right)\left(E\left|0\right\rangle_{B}\left|0\right\rangle_{\bar{B}}+F\left|0\right\rangle_{B}\left|1\right\rangle_{\bar{B}}+G\left|1\right\rangle_{B}\left|0\right\rangle_{\bar{B}}+H\left|1\right\rangle_{B}\left|1\right\rangle_{\bar{B}}\right)\nonumber\\
&=\left(\left(\cos{r}\right)E+\left(\sin{r}\right)H\right)\left|1\right\rangle_{B}\left|0\right\rangle_{\bar{B}}+\left(\cos{r}\right)F\left|1\right\rangle_{B}\left|1\right\rangle_{\bar{B}}-\left(\sin{r}\right)F\left|0\right\rangle_{B}\left|0\right\rangle_{\bar{B}}.
\end{align}
Therefore,
\begin{align}
E=\left(-\tan{r}\right)H, \quad F=0,
\end{align}
which leads to
\begin{align}
\left|1\right\rangle=\left(-\tan{r}\right)H\left|0\right\rangle_{B}\left|0\right\rangle_{\bar{B}}+G\left|1\right\rangle_{B}\left|0\right\rangle_{\bar{B}}+H\left|1\right\rangle_{B}\left|1\right\rangle_{\bar{B}}.
\end{align}
We impose $a^{\dagger}\left|0\right\rangle=\left|1\right\rangle$,
\begin{align}
&\left(\left(\cos{r}\right)a^{R\dagger}-\left(\sin{r}\right)a^{L}\right)\left(A\left|0\right\rangle_{B}\left|0\right\rangle_{\bar{B}}+B\left|0\right\rangle_{B}\left|1\right\rangle_{\bar{B}}+\left(\tan{r}\right)A\left|1\right\rangle_{B}\left|1\right\rangle_{\bar{B}}\right)\nonumber\\
&=\left(\cos{r}\right)A\left|1\right\rangle_{B}\left|0\right\rangle_{\bar{B}}+\left(\cos{r}\right)B\left|1\right\rangle_{B}\left|1\right\rangle_{\bar{B}}-\left(\sin{r}\right)B\left|0\right\rangle_{B}\left|0\right\rangle_{\bar{B}}+\left(\sin{r}\right)\left(\tan{r}\right)A\left|1\right\rangle_{B}\left|0\right\rangle_{\bar{B}}\nonumber\\
&=\left(-\tan{r}\right)H\left|0\right\rangle_{B}\left|0\right\rangle_{\bar{B}}+G\left|1\right\rangle_{B}\left|0\right\rangle_{\bar{B}}+H\left|1\right\rangle_{B}\left|1\right\rangle_{\bar{B}}.
\end{align}
Therefore,
\begin{align}
A=\left(\cos{r}\right)G, \quad \left(\cos{r}\right)B=H.
\end{align}
By normalization,
\begin{align}
\left\langle0|0\right\rangle=\left\langle1|1\right\rangle=\left|G\right|^{2}+\left|B\right|^{2}=1.
\end{align}
We use one more relation from \cref{transform}, which is
\begin{align}
b=\left(\sin{r}\right)a^{R\dagger}+\left(\cos{r}\right)a^{L}.
\end{align}
With that we impose the annihilation condition, which is
\begin{align}
0&=b\left|0\right\rangle=\left(\left(\sin{r}\right)a^{R\dagger}+\left(\cos{r}\right)a^{L}\right)\left(A\left|0\right\rangle_{B}\left|0\right\rangle_{\bar{B}}+B\left|0\right\rangle_{B}\left|1\right\rangle_{\bar{B}}+C\left|1\right\rangle_{B}\left|0\right\rangle_{\bar{B}}+D\left|1\right\rangle_{B}\left|1\right\rangle_{\bar{B}}\right)\nonumber\\
&=\left(\left(\sin{r}\right)A-\left(\cos{r}\right)D\right)\left|1\right\rangle_{B}\left|0\right\rangle_{\bar{B}}+\left(\sin{r}\right)B\left|1\right\rangle_{B}\left|1\right\rangle_{\bar{B}}+\left(\cos{r}\right)B\left|0\right\rangle_{B}\left|0\right\rangle_{\bar{B}}.
\end{align}
Therefore, the coefficients are determined up to the phase of $G$:
\begin{align}
B=C=E=F=H=0, \quad \left|G\right|=1, \quad A=\left(\cos{r}\right)G, \quad D=\left(\tan{r}\right)A.
\end{align}
We then obtain
\begin{align}
\left|0\right\rangle=A\left|0\right\rangle_{B}\left|0\right\rangle_{\bar{B}}+\left(\tan{r}\right)A\left|1\right\rangle_{B}\left|1\right\rangle_{\bar{B}}, \quad \left|1\right\rangle=G\left|1\right\rangle_{B}\left|0\right\rangle_{\bar{B}}.
\end{align}
Choosing $G$ to be real and positive, we obtain
\begin{align}
A=\cos{r}, \quad D=\sin{r}, \quad G=1.
\end{align}
Finally, we obtain for single-mode states the desired relations \cref{con0} with parameter $r$ as
\begin{align}
\left|0\right\rangle=\cos{r}\left|0\right\rangle_{B}\left|0\right\rangle_{\bar{B}}+\sin{r}\left|1\right\rangle_{B}\left|1\right\rangle_{\bar{B}}, \quad \left|1\right\rangle=\left|1\right\rangle_{B}\left|0\right\rangle_{\bar{B}}.
\end{align}

\section{Analytic expressions for the measures}\label{app_eq}
Here, we provide analytic expressions for the L-entropy and Markov gap for state $\left|Bell\right\rangle_{AB\bar{B}}$ in \cref{bell34}. To list them in a readable way, we reduce the expressions term by term, starting from the definitions:
\begin{align}
l&=\left(l_{AB}l_{A\bar{B}}l_{B\bar{B}}\right)^{1/3},\nonumber\\
h&=\left(h_{AB}h_{A\bar{B}}h_{B\bar{B}}\right)^{1/3},
\end{align}
with
\begin{align}
l_{AB}&=\text{min}\left(2S_{A},2S_{B}\right)-S_R\left(A:B\right),\nonumber\\
l_{A\bar{B}}&=\text{min}\left(2S_{A},2S_{\bar{B}}\right)-S_R\left(A:\bar{B}\right),\nonumber\\
l_{B\bar{B}}&=\text{min}\left(2S_{B},2S_{\bar{B}}\right)-S_R\left(B:\bar{B}\right),\nonumber\\
h_{AB}&=S_{R}\left(A:B\right)-I\left(A:B\right),\nonumber\\
h_{A\bar{B}}&=S_{R}\left(A:\bar{B}\right)-I\left(A:\bar{B}\right),\nonumber\\
h_{B\bar{B}}&=S_{R}\left(B:\bar{B}\right)-I\left(B:\bar{B}\right),
\end{align}
where the mutual information is
\begin{align}
I\left(A:B\right)=S_{A}+S_{B}-S_{\bar{B}}, \quad I\left(A:\bar{B}\right)=S_{A}+S_{\bar{B}}-S_{B}, \quad I\left(B:\bar{B}\right)=S_{B}+S_{\bar{B}}-S_{A}.
\end{align}
Therefore, it suffices to give the reflected entropies on the right-hand side:
\begin{align}
S_{R}\left(A:B\right)&=\frac{2\left(-1+f_{01}^{2}\right)\alpha^{2}\left(-1+\alpha^{2}\right)\log{\left(-\frac{\left(-1+f_{01}^{2}\right)\alpha^{2}\left(-1+\alpha^{2}\right)}{-1+f_{01}^{2}\alpha^{2}}\right)}}{\left(-1+f_{01}^{2}\alpha^{2}\right)\log{2}}\nonumber\\
&+\frac{1}{\left(-1+f_{01}^{2}\alpha^{2}\right)^{2}\log{4}}\bigg(-1+2\alpha^{2}+\left(-2+f_{01}^{4}\right)\alpha^{4}-2f_{01}^{2}\left(-1+f_{01}^{2}\right)\alpha^{6}\nonumber\\
&+\sqrt{\left(-1+f_{01}^{2}\alpha^{2}\right)^{3}\left(-1+\left(4-3f_{01}^{2}\right)\alpha^{2}+4\left(-1+f_{01}^{2}\right)\alpha^{4}\right)}\bigg)\nonumber\\
&\times\log\Bigg(-\frac{1}{2\left(-1+f_{01}^{2}\alpha^{2}\right)^{2}}\bigg(-1+2\alpha^{2}+\left(-2+f_{01}^{4}\right)\alpha^{4}-2f_{01}^{2}\left(-1+f_{01}^{2}\right)\alpha^{6}\nonumber\\
&+\sqrt{\left(-1+f_{01}^{2}\alpha^{2}\right)^{3}\left(-1+\left(4-3f_{01}^{2}\right)\alpha^{2}+4\left(-1+f_{01}^{2}\right)\alpha^{4}\right)}\bigg)\Bigg)\nonumber\\
&-\frac{1}{\left(-1+f_{01}^{2}\alpha^{2}\right)^{2}\log{4}}\big(1-2\alpha^{2}-\left(-2+f_{01}^{4}\right)\alpha^{4}+2f_{01}^{2}\left(-1+f_{01}^{2}\right)\alpha^{6}\nonumber\\
&+\sqrt{\left(-1+f_{01}^{2}\alpha^{2}\right)^{3}\left(-1+\left(4-3f_{01}^{2}\right)\alpha^{2}+4\left(-1+f_{01}^{2}\right)\alpha^{4}\right)}\big)\nonumber\\
&\times\log\Bigg(\frac{1}{2\left(-1+f_{01}^{2}\alpha^{2}\right)^{2}}\bigg(1-2\alpha^{2}-\left(-2+f_{01}^{4}\right)\alpha^{4}+2f_{01}^{2}\left(-1+f_{01}^{2}\right)\alpha^{6}\nonumber\\
&+\sqrt{\left(-1+f_{01}^{2}\alpha^{2}\right)^{3}\left(-1+\left(4-3f_{01}^{2}\right)\alpha^{2}+4\left(-1+f_{01}^{2}\right)\alpha^{4}\right)}\bigg)\Bigg),\nonumber
\end{align}
\begin{align}
S_{R}\left(A:\bar{B}\right)&=\frac{2f_{01}^{2}\alpha^{2}\left(-1+\alpha^{2}\right)\log{\left(-\frac{f_{01}^{2}\alpha^{2}\left(-1+\alpha^{2}\right)}{1+\left(-1+f_{01}^{2}\right)\alpha^{2}}\right)}}{\left(1+\left(-1+f_{01}^{2}\right)\alpha^{2}\right)\log{2}}+\frac{1}{\left(1+\left(-1+f_{01}^{2}\right)\alpha^{2}\right)\log{4}}\nonumber\\
&\times\Bigg(\left(-1+\left(1+f_{01}^{2}\right)\alpha^{2}-2f_{01}^{2}\alpha^{4}+\sqrt{\left(1+\left(-1+f_{01}^{2}\right)\alpha^{2}\right)\left(1+\alpha^{2}\left(-1+f_{01}^{2}\left(-3+4\alpha^{2}\right)\right)\right)}\right)\nonumber\\
&\times\log{\left(\frac{1-\left(1+f_{01}^{2}\right)\alpha^{2}+2f_{01}^{2}\alpha^{4}-\sqrt{\left(1+\left(-1+f_{01}^{2}\right)\alpha^{2}\right)\left(1+\alpha^{2}\left(-1+f_{01}^{2}\left(-3+4\alpha^{2}\right)\right)\right)}}{2+2\left(-1+f_{01}^{2}\right)\alpha^{2}}\right)}\nonumber\\
&-\left(1-\left(1+f_{01}^{2}\right)\alpha^{2}+2f_{01}^{2}\alpha^{4}+\sqrt{\left(1+\left(-1+f_{01}^{2}\right)\alpha^{2}\right)\left(1+\alpha^{2}\left(-1+f_{01}^{2}\left(-3+4\alpha^{2}\right)\right)\right)}\right)\nonumber\\
&\times\log{\left(\frac{1-\left(1+f_{01}^{2}\right)\alpha^{2}+2f_{01}^{2}\alpha^{4}+\sqrt{\left(1+\left(-1+f_{01}^{2}\right)\alpha^{2}\right)\left(1+\alpha^{2}\left(-1+f_{01}^{2}\left(-3+4\alpha^{2}\right)\right)\right)}}{2+2\left(-1+f_{01}^{2}\right)\alpha^{2}}\right)}\Bigg),\nonumber\\
S_{R}\left(B:\bar{B}\right)&=\frac{2f_{01}^{2}\left(-1+f_{01}^{2}\right)\alpha^{2}\log{\left(-f_{01}^{2}\left(-1+f_{01}^{2}\right)\alpha^{2}\right)}}{\log{2}}\nonumber\\
&-\frac{1}{\log{4}}\left(-1-2f_{01}^{2}\left(-1+f_{01}^{2}\right)\alpha^{2}+\sqrt{1+4f_{01}^{2}\left(-1+f_{01}^{2}\right)\alpha^{2}}\right)\nonumber\\
&\times\log{\left(\frac{2}{1+2f_{01}^{2}\left(-1+f_{01}^{2}\right)\alpha^{2}-\sqrt{1+4f_{01}^{2}\left(-1+f_{01}^{2}\right)\alpha^{2}}}\right)}\nonumber\\
&-\frac{1}{\log{4}}\left(1+2f_{01}^{2}\left(-1+f_{01}^{2}\right)\alpha^{2}+\sqrt{1+4f_{01}^{2}\left(-1+f_{01}^{2}\right)\alpha^{2}}\right)\nonumber\\
&\times\log{\left(\frac{1+2f_{01}^{2}\left(-1+f_{01}^{2}\right)\alpha^{2}+\sqrt{1+4f_{01}^{2}\left(-1+f_{01}^{2}\right)\alpha^{2}}}{2}\right)}.
\end{align}
For Scenarios I and II with \cref{RindlerBell,blackholebell}, the expressions can be obtained by the replacements $f_{01}\rightarrow\sin{r}$ and $f_{01}\rightarrow{1/\sqrt{1+e^{\omega/T}}}$ where $\omega/T=0$ and $r=\pi/4$ correspond to $f_{01}=1/\sqrt{2}$.

\section{Local unitary operations for degenerate four-qubit states}\label{app_un}
Here, we provide local unitary operations connecting the pairs $\text{C}_{2}$-YC, $\text{D}_{4}$-M, and HD-L. For $\text{D}_4$-M states,
\begin{align}
\left|M\right\rangle=I_{2}\otimes\sigma_{y}\otimes\sigma_{y}\otimes I_{2}\left|D_{4}\right\rangle.
\end{align}
For $\text{C}_{2}$-YC states,
\begin{align}
\left|YC\right\rangle=\frac{1}{2}\begin{pmatrix}
1+i & 1-i\\
1-i & 1+i
\end{pmatrix}\otimes
\frac{1}{\sqrt{2}}\begin{pmatrix}
1 & 1\\
1 & -1
\end{pmatrix}\otimes
\frac{1}{\sqrt{2}}\begin{pmatrix}
1 & -i\\
1 & i
\end{pmatrix}\otimes
\frac{1}{\sqrt{2}}\begin{pmatrix}
1 & 1\\
i & -i
\end{pmatrix}\left|C_{2}\right\rangle.
\end{align}
For HD-L states,
\begin{align}
\left|L\right\rangle=e^{-\frac{i\pi}{6}}\begin{pmatrix}
c & -s\\
e^{-\frac{i\pi}{4}}s & e^{-\frac{i\pi}{4}}c
\end{pmatrix}\otimes
\begin{pmatrix}
c & -s\\
e^{-\frac{i\pi}{4}}s & e^{-\frac{i\pi}{4}}c
\end{pmatrix}\otimes
\sigma_{y}\begin{pmatrix}
c & -s\\
e^{-\frac{i\pi}{4}}s & e^{-\frac{i\pi}{4}}c
\end{pmatrix}\otimes
\sigma_{y}\begin{pmatrix}
c & -s\\
e^{-\frac{i\pi}{4}}s & e^{-\frac{i\pi}{4}}c
\end{pmatrix}\left|HD\right\rangle,
\end{align}
where
\begin{align}
c=\sqrt{\frac{3+\sqrt{3}}{6}}, \quad s=\sqrt{\frac{3-\sqrt{3}}{6}}.
\end{align}

\bibliographystyle{JHEP}

\bibliography{gme_noninertial}

\end{document}

%% file: no-revtex.tex
\newcommand{\preprint}[1]{\begin{table}[t]  %%
             \begin{flushright}               %%
             {#1}                             %%
             \end{flushright}                 %%
             \end{table}}                     %%
\renewcommand{\title}[1]{\vbox{\center\LARGE{#1}}\vspace{5mm}}
\renewcommand{\author}[1]{\vbox{\center#1}\vspace{5mm}}
\newcommand{\address}[1]{\vbox{\center\em#1}}
\newcommand{\email}[1]{\vbox{\center\tt#1}\vspace{5mm}}

\renewcommand{\date}[1]{\vbox{\center#1}}

%% file: jm-tex-macros-public.tex
\usepackage{amssymb}
\usepackage{amsmath,bm}
\usepackage{amssymb}
\usepackage{graphicx}
\usepackage{amsfonts}         
\usepackage{fancybox}   

\usepackage{enumitem}

\usepackage{slashed}

\usepackage{epstopdf}
\usepackage[usenames,dvipsnames]{xcolor}%http://en.wikibooks.org/wiki/LaTeX/Colors
\usepackage[pagebackref, bookmarks={false}, pdfauthor={JD}, pdftitle={Loke_Boluk_Na_Boluk_Tumi_Jano}]{hyperref}
\hypersetup{colorlinks=true, linkcolor=darkblue, citecolor=red, filecolor=OliveGreen, urlcolor=blue, filebordercolor={.8 .8 1}, urlbordercolor={.8 .8 0}}%http://en.wikibooks.org/wiki/LaTeX/Hyperlinks
\usepackage{soul}%strike through text \st{} .  not in math mode.
\setstcolor{Red}

\usepackage{wrapfig}
\definecolor{jazzberryjam}{rgb}{0.65, 0.04, 0.37}
\definecolor{lust}{rgb}{0.9, 0.13, 0.13}
\definecolor{sandybrown}{rgb}{0.96, 0.64, 0.38}
\definecolor{mountainmeadow}{rgb}{0.19, 0.73, 0.56}
\definecolor{glaucous}{rgb}{0.38, 0.51, 0.71}
\definecolor{chromeyellow}{rgb}{1.0, 0.65, 0.0}
\definecolor{emerald}{rgb}{0.31, 0.78, 0.47}
\definecolor{deepsaffron}{rgb}{1.0, 0.6, 0.2}
\definecolor{darkgreen}{rgb}{0,0.4,0}
\definecolor{darkred}{rgb}{0.4,0,0}
\definecolor{darkblue}{rgb}{0,0,0.4}
\definecolor{lightblue}{rgb}{.6,.6,0.9}

\definecolor{uglybrown}{rgb}{0.8,  0.7,  0.5}

\definecolor{palatinatepurple}{rgb}{0.41, 0.16, 0.38}
\definecolor{celebrationcolor}{rgb}{0.75,  0.0,  0.9}

 \usepackage{mdframed}

\usepackage{framed}
\definecolor{shadecolor}{rgb}{0.90,0.90,0.90}

\usepackage{tkz-euclide}
\usepackage{makeidx}
\usepackage{cite}
\usepackage{bm}
\usepackage{geometry}
\usepackage{braket}
\usepackage[margin=20pt,small]{caption}

\usepackage[toc]{appendix}

\usepackage{tikz}
\usetikzlibrary{calc,decorations.markings,arrows.meta,shapes.misc,decorations.pathmorphing,calc,bending}

\usetikzlibrary{arrows.meta,shapes.misc,decorations.pathmorphing,calc,bending}

\tikzset{
  branch point/.style={cross out,draw=black,fill=none,minimum size=2*(#1-\pgflinewidth),inner sep=0pt,outer sep=0pt}, 
  branch point/.default=5
}
\tikzset{
  branch cut/.style={
    decorate,decoration=snake,
    to path={
      (\tikztostart) -- (\tikztotarget) \tikztonodes
    },
    }
  }

\input epsf

\newlength{\extraspace}
\newlength{\extraspaces}
\def\be{\begin{equation}}
\def\ee{\end{equation}}

\newcommand{\bea}{\begin{eqnarray}}
\newcommand{\eea}{\end{eqnarray}}

\def\II{\relax{I\kern-.10em I}}

\def\IB{\relax{\rm I\kern-.18em B}}

\def\ID{\relax{\rm I\kern-.18em D}}
\def\IE{\relax{\rm I\kern-.18em E}}
\def\IF{\relax{\rm I\kern-.18em F}}
\def\IG{\relax\hbox{$\inbar\kern-.3em{\rm G}$}}
\def\IGa{\relax\hbox{${\rm I}\kern-.18em\Gamma$}}
\def\IH{\relax{\rm I\kern-.18em H}}
\def\II{\relax{\rm I\kern-.18em I}}
\def\IK{\relax{\rm I\kern-.18em K}}
\def\inbar{\,\vrule height1.5ex width.4pt depth0pt}

\def\IR{\mathbb{R}}

\def\lp10{\ell_p^{10}}
\def\lp11{\ell_p^{11}}
\def\R11{R_{11}}

\def\frac#1#2{{#1 \over #2}}

\newdimen\tableauside\tableauside=1.0ex
\newdimen\tableaurule\tableaurule=0.4pt
\newdimen\tableaustep
\def\phantomhrule#1{\hbox{\vbox to0pt{\hrule height\tableaurule width#1\vss}}}
\def\phantomvrule#1{\vbox{\hbox to0pt{\vrule width\tableaurule height#1\hss}}}
\def\sqr{\vbox{%
  \phantomhrule\tableaustep
  \hbox{\phantomvrule\tableaustep\kern\tableaustep\phantomvrule\tableaustep}%
  \hbox{\vbox{\phantomhrule\tableauside}\kern-\tableaurule}}}
\def\squares#1{\hbox{\count0=#1\noindent\loop\sqr
  \advance\count0 by-1 \ifnum\count0>0\repeat}}
\def\tableau#1{\vcenter{\offinterlineskip
  \tableaustep=\tableauside\advance\tableaustep by-\tableaurule
  \kern\normallineskip\hbox
    {\kern\normallineskip\vbox
      {\gettableau#1 0 }%
     \kern\normallineskip\kern\tableaurule}%
  \kern\normallineskip\kern\tableaurule}}
\def\gettableau#1 {\ifnum#1=0\let\next=\null\else
  \squares{#1}\let\next=\gettableau\fi\next}

 \def\eqnn#1{\xdef #1{(\secsym\the\meqno)}\writedef{#1\leftbracket#1}%
 \global\advance\meqno by1\wrlabeL#1}
 \def\eqna#1{\xdef #1##1{\hbox{$(\secsym\the\meqno##1)$}}
 \writedef{#1\numbersign1\leftbracket#1{\numbersign1}}%
 \global\advance\meqno by1\wrlabeL{#1$\{\}$}}
 \def\eqn#1#2{\xdef #1{(\secsym\the\meqno)}\writedef{#1\leftbracket#1}%
 \global\advance\meqno by1$$#2\eqno#1\eqlabeL#1$$}

\global\newcount\itemno \global\itemno=0

\def\itemaut#1{\global\advance\itemno by1\noindent\item{\the\itemno.}#1}

\def\({\left(}
\def\){\right)}

\def\lsim{\mathrel{\mathstrut\smash{\ooalign{\raise2.5pt\hbox{$<$}\cr\lower2.5pt\hbox{$\sim$}}}}}
\def\gsim{\mathrel{\mathstrut\smash{\ooalign{\raise2.5pt\hbox{$>$}\cr\lower2.5pt\hbox{$\sim$}}}}}

\def\overleftrightarrow#1{\vbox{\ialign{##\crcr
     $\leftrightarrow$\crcr\noalign{\kern-0pt\nointerlineskip}
     $\hfil\displaystyle{#1}\hfil$\crcr}}}
     
     \def\overleftarrow#1{\vbox{\ialign{##\crcr
     $\leftarrow$\crcr\noalign{\kern-0pt\nointerlineskip}
     $\hfil\displaystyle{#1}\hfil$\crcr}}}

\usepackage[yyyymmdd,hhmmss]{datetime}
\newif{\ifeq}           % defines a new condition @eq tested by the conditional \ifeq
\eqtrue                 % if uncommented, declares @eq to be true
\newcounter{lecturecounter}